\documentclass[11pt,a4paper]{article}

\usepackage{graphicx}
\usepackage{amssymb}
\usepackage{amsmath}
\usepackage{amsfonts}
\usepackage{dsfont}
\usepackage{mathtools}
\usepackage{array}
\usepackage{mathrsfs}
\usepackage{comment}
\usepackage[dvipsnames]{xcolor}
\usepackage{rotating}
\usepackage{bbold,amsfonts}
\allowdisplaybreaks
\usepackage{tikz}
\usetikzlibrary{
    arrows.meta,
    calc,
    angles,
    quotes,
    decorations.pathmorphing,
    decorations.markings
}
\usepackage[utf8]{inputenc}
\usepackage{bm}
\usepackage{xcolor}
\usepackage{float}
\usepackage{braket}
\usepackage{placeins}
\usepackage[height=8.8in,width=6.45in]{geometry}
\usepackage[font=small,labelfont=bf]{caption}
\usepackage[hidelinks]{hyperref}
\usepackage{booktabs,float,slashed}
\usepackage{standalone}
\usepackage{caption}
\usepackage{subcaption}
\usepackage{makecell}
\usepackage[normalem]{ulem}

\usepackage[maxbibnames=99,sorting=none,giveninits=true,backend=biber,style=numeric-comp,sortcites,doi=false,hyperref=true]{biblatex}
\renewbibmacro{in:}{}
\usepackage{hyperref}
\DeclareFieldFormat{doilink}{\iffieldundef{doi}{#1}{\href{https://doi.org/\thefield{doi}}{#1}}}
\DeclareFieldFormat[article,periodical]{volume}{\mkbibbold{#1}}
\DeclareFieldFormat[article,periodical]{journaltitle}{#1}
\DeclareFieldFormat[article,periodical]{pages}{#1}

\usepackage{xpatch}
\xpatchbibdriver{article}
  {\usebibmacro{journal+issuetitle}%
   \newunit
   \usebibmacro{byeditor+others}%
   \newunit
   \usebibmacro{note+pages}}
  {\printtext[doilink]{%
     \usebibmacro{journal+issuetitle}%
     \newunit
     \usebibmacro{byeditor+others}%
     \newunit
     \usebibmacro{note+pages}}}
  {}{}

\numberwithin{equation}{section}
\usepackage{lipsum}

\newcommand{\beq}{\begin{equation}}
\newcommand{\eeq}{\end{equation}}

\newcommand{\p}{\pi}

\newcommand{\ii}{\mathrm{i}}

\makeatletter
\newcommand*{\letterdef@}{}
\newcommand*{\letterdef}[3]{%
	\def\letterdef@##1{\expandafter\newcommand\csname #1\endcsname{#2{##1}}}%
	\@tfor\@tempa :=#3\do{\expandafter\letterdef@\expandafter{\@tempa}}}
\makeatother
\letterdef{c#1} {\mathcal}{ABCDEFGHIJKLMNOPQRSTUVWXYZ} 
\letterdef{rm#1}{\mathrm} {dDeimM} 

\newdimen\tableauside\tableauside=1.0ex
\newdimen\tableaurule\tableaurule=0.4pt
\newdimen\tableaustep
\def\phantomhrule#1{\hbox{\vbox to0pt{\hrule height\tableaurule
			width#1\vss}}}
\def\phantomvrule#1{\vbox{\hbox to0pt{\vrule width\tableaurule
			height#1\hss}}}
\def\sqr{\vbox{%
		\phantomhrule\tableaustep
		\hbox{\phantomvrule\tableaustep\kern\tableaustep\phantomvrule\tableaustep}%
		\hbox{\vbox{\phantomhrule\tableauside}\kern-\tableaurule}}}
\def\squares#1{\hbox{\count0=#1\noindent\loop\sqr
		\advance\count0 by-1 \ifnum\count0>0\repeat}}
\def\tableau#1{\vcenter{\offinterlineskip
		\tableaustep=\tableauside\advance\tableaustep by-\tableaurule
		\kern\normallineskip\hbox
		{\kern\normallineskip\vbox
			{\gettableau#1 0 }%
			\kern\normallineskip\kern\tableaurule}%
		\kern\normallineskip\kern\tableaurule}}
\def\gettableau#1 {\ifnum#1=0\let\next=\null\else
	\squares{#1}\let\next=\gettableau\fi\next}
\makeatletter
\newsavebox{\@brx}

\begin{document}

\begin{titlepage}

\begin{flushright}
\small
\texttt{}
\end{flushright}

\vspace*{3mm}
\begin{center}
{\LARGE \bf Integrated correlators of twisted Wilson lines:\\ 
\vspace{0.2cm}
an analytic approach to strong coupling}

\vspace*{10mm}

{\Large Lorenzo De Lillo${}^{a,b}$ and Alessandro Pini}

\vspace*{8mm}

${}^a$ Dipartimento di Fisica, Universit\`a di Torino,
			Via P. Giuria 1, I-10125 Torino, Italy
			\vskip 0.3cm
			
${}^b$   I.N.F.N. - sezione di Torino,
			Via P. Giuria 1, I-10125 Torino, Italy 
			\vskip 0.3cm
            
\vskip 0.8cm
	{\small
		E-mail:
		\,\,\texttt{lorenzo.delillo@unito.it;\,alepini88@gmail.com}
	}

\vspace*{0.8cm}
\end{center}

\begin{abstract}
We study integrated correlators in the four-dimensional $\mathcal{N}=2$ superconformal quiver gauge theory arising as $\mathbb{Z}_M$ orbifold of $\mathcal{N}=4$ super Yang-Mills theory. Specifically, we consider correlators of two moment map operators of conformal dimension two in the presence of $n$ coincident twisted half-BPS Wilson lines. Exploiting supersymmetric localization, we derive exact expressions for these observables in the planar limit, valid for arbitrary values of the 't Hooft coupling, and show that their determination requires only integrated correlators involving two or three Wilson lines, together with ordinary Wilson-loop correlators. By introducing an auxiliary deformation of the underlying matrix model and establishing a set of exact differential relations, we develop a systematic analytic method that allows us to determine their strong-coupling expansions to arbitrary order. Our approach extends the scope of analytic techniques developed in the context of Fredholm determinants and may find applications beyond the class of observables investigated in this work.
\end{abstract}

\vspace*{0.8cm}

\vskip 0.5cm
	{Keywords: {$\mathcal{N}=2$ SCFTs, localization, integrated correlators, strong coupling, Wilson loop, matrix model.}
	}
\end{titlepage}
\setcounter{tocdepth}{2}
\tableofcontents

\section{Introduction}
\label{sec:intro}
Obtaining exact results in interacting four-dimensional gauge 
theories, particularly in the strong-coupling regime, represents 
one of the major challenges in quantum field theory. In this 
respect, superconformal field theories (SCFTs) provide a privileged 
setting in which to address this problem. A prominent example 
is $\mathcal{N}=4$ super Yang--Mills (SYM), the maximal supersymmetric theory in four dimensions, whose 
properties have allowed for substantial progress in understanding 
the non-perturbative regime of gauge theories, largely thanks 
to the AdS/CFT correspondence 
\cite{Maldacena:1997re}, 
integrability \cite{Beisert:2010jr} and supersymmetric 
localization \cite{Pestun:2007rz}. Remarkably, supersymmetric localization also applies to four-dimensional $\mathcal{N}=2$ SCFTs, where finite-dimensional matrix integrals provide access to exact results for a wide class of local and non-local supersymmetric observables, well beyond the reach of conventional perturbation theory.

Among these observables, integrated correlation functions have attracted considerable attention in recent years. While conformal symmetry completely fixes the space-time dependence of two- and three-point functions, it constrains that of four-point functions only up to a non-trivial function of two conformal cross-ratios \cite{Dolan:2000ut}. Although four-point functions themselves are not directly accessible through localization, certain integrals thereof, with integration measures dictated by superconformal symmetry, can be computed exactly. This possibility was first explored in $\mathcal{N}=4$ SYM considering the $\mathcal{N}=2^\star$ theory on a sphere $S^4$, obtained by giving a mass to the $\mathcal{N}=2$ hypermultiplet. Superconformal Ward identities relate specific integrated four-point functions of scalar operators in the stress-tensor multiplet to derivatives of the mass-deformed $S^4$ partition function evaluated at vanishing mass \cite{Binder:2019jwn}. Despite the loss of information inherent in the integration, exact results for these observables provide valuable constraints on the corresponding unintegrated correlators.
In particular, when combined with conformal bootstrap 
techniques, these constraints allow one to extract 
non-trivial information on the spectrum and OPE coefficients 
of the theory \cite{Chester:2021aun, Caron-Huot:2024tzr}. Moreover, in the context of the AdS/CFT 
correspondence, integrated correlators have proven to be 
particularly useful in investigating stringy corrections 
to the supergravity approximation  \cite{Binder:2019jwn,Chester:2019jas,Chester:2020dja,Alday:2021vfb}. While extensively studied 
in $\mathcal{N}=4$ SYM \cite{Dorigoni:2021bvj,Dorigoni:2021guq,Dorigoni:2022zcr,Paul:2022piq,Wen:2022oky,Alday:2023pet}, integrated correlators of local 
operators have also been investigated in theories with 
$\mathcal{N}=2$ supersymmetry \cite{Chester:2022sqb,Behan:2023fqq,Fiol:2023cml,Billo:2023kak,Pini:2024uia,Billo:2024ftq,DeLillo:2025stg,Billo:2026zwz}.

More recently, the study of integrated correlators has been extended to include superconformal defects \cite{Pufu:2023vwo,Billo:2023ncz}. This extension is particularly interesting in the context of the defect conformal bootstrap, where exact results for integrated correlators provide valuable constraints on the corresponding unintegrated correlators \cite{Barrat:2022psm,Bianchi:2022ppi}. In $\mathcal{N}=4$ SYM, $SL(2,\mathbb{Z})$ duality further provides a powerful tool for relating integrated correlators in the presence of Wilson, 't Hooft and, more generally, dyonic line defects \cite{Dorigoni:2024vrb,Dorigoni:2024csx}. From a holographic perspective, these observables also provide access to amplitudes for the scattering of closed strings off extended $(p,q)$-strings \cite{Pufu:2023vwo}.

Of particular interest in $\mathcal{N}=4$ SYM is the integrated correlator of two scalar operators of conformal dimension two, transforming in the $\mathbf{20'}$ representation of the R-symmetry group $SU(4)_R$, in the presence of a half-BPS Wilson line in the fundamental representation. This observable has subsequently been generalized to $\mathcal{N}=2$ SCFTs \cite{Pini:2024zwi,DeLillo:2025hal,DeSmet:2025mbc,DeLillo:2026gyy}, where the scalar insertions are moment map operators associated with a flavor symmetry and corresponding to the superconformal primary of the short multiplet $\hat{\mathcal{B}}_1$ of the $\mathfrak{su}(2,2|2)$ superconformal algebra. Their correlator in the presence of the Wilson line is integrated with a measure entirely fixed by superconformal symmetry \cite{Billo:2023ncz,Billo:2024kri,Dempsey:2024vkf}. The resulting observable can be related to the expectation value of a circular half-BPS Wilson loop on $S^4$ upon introducing a mass deformation associated with the corresponding flavor symmetry. Denoting by $m$ the mass parameter, one has
\begin{equation}
\mathscr{C} =
\partial_m^2 \log \langle W \rangle
\Big|_{m=0}, 
\label{eq:intro-integrated-correlator}
\end{equation}
where $\langle W \rangle$ denotes the Wilson loop expectation value in the mass-deformed theory. A natural generalization of the observable defined in \eqref{eq:intro-integrated-correlator} is obtained by considering the simultaneous insertion of an arbitrary number of coincident half-BPS Wilson loops. As long as these defects preserve the same supercharges, their simultaneous insertion does not alter the residual superconformal symmetry, and the same integration measure can therefore be retained. This class of integrated correlators was first investigated in \cite{DeLillo:2025eqg} in both $\mathcal{N}=4$ SYM and the $\mathcal{N}=2$ quiver gauge theory obtained as a $\mathbb{Z}_2$ orbifold thereof. In the latter theory, the decomposition of Wilson loops into twisted and untwisted sectors according to their transformation properties under the $\mathbb{Z}_2$ symmetry gives rise to distinct classes of integrated correlators. In that work, exact expressions for these observables were derived in the large-$N$ limit and their strong-coupling behaviour was investigated.

Building on these results, we extend the analysis to the more general class of $\mathcal{N}=2$ quiver gauge theories arising as $\mathbb{Z}_M$ orbifolds of $\mathcal{N}=4$ SYM. These theories have gauge group $SU(N)^M$, with hypermultiplets in the bifundamental representations connecting adjacent nodes. We work at the orbifold point, where all gauge couplings are equal and the theory admits a holographic description in terms of type IIB string theory on $\mathrm{AdS}_5\times S^5/\mathbb{Z}_M$ \cite{Kachru:1998ys,Gukov:1998kk}. As in the $\mathbb{Z}_2$ case, it is convenient to organize Wilson loops according to their transformation properties under the orbifold symmetry. Denoting by $W^{(I)}$ the half-BPS Wilson loop in the fundamental representation associated with the $I$-th node of the quiver, we introduce the linear combinations
\begin{equation}
W_\alpha = \frac{1}{\sqrt{M}}
\sum_{I=0}^{M-1}\rho^{I\alpha}W^{(I)},
\qquad
\rho = \mathrm{e}^{\frac{2\pi\mathrm{i}}{M}},
\qquad
\alpha=0,\ldots,M-1,
\label{eq:intro-twisted-wilson-loops}
\end{equation}
where $\alpha=0$ corresponds to the untwisted sector, while $\alpha=1,\ldots,M-1$ label the twisted sectors. The presence of multiple twisted sectors considerably enriches the structure of the integrated correlators compared to the $\mathbb{Z}_2$ case, making observables involving exclusively twisted Wilson loops particularly interesting, both from a physical and a methodological perspective. By contrast, correlators involving both twisted and untwisted Wilson loops, as well as those involving only untwisted ones, can be addressed by extending the techniques already developed in \cite{DeLillo:2025eqg}. We therefore defer a brief discussion of these cases to the Conclusions and focus here on integrated correlators of two moment map operators in the presence of $n$ coincident twisted Wilson loops carrying twist charges $\alpha_1,\ldots,\alpha_n$. The natural generalization of \eqref{eq:intro-integrated-correlator} then reads
\begin{equation}
\mathscr{C}^{(n)}_{\alpha_1,\ldots,\alpha_{n-1}}
=
\left.
\partial_{m_I}^2
\log\left\langle
\prod_{i=1}^{n}W_{\alpha_i}
\right\rangle
\right|_{m_J=0},
\label{eq:intro-general-integrated-correlator}
\end{equation}
where $m_I$ denotes the mass of the $I$-th hypermultiplet, the expectation value is evaluated in the mass-deformed theory, and all masses are set to zero after differentiation.\footnote{Only $n-1$ twist charges are explicitly displayed in our notation, since the remaining one is fixed by the $\mathbb{Z}_M$ selection rule $\sum_{i=1}^{n}\alpha_i=0\ \mathrm{mod}\ M$. We also omit the node index $I$, as the integrated correlator is independent of its choice.}

The possibility of obtaining exact expressions for these integrated correlators in the large-$N$ limit relies on the peculiar structure of the matrix model describing the $\mathbb{Z}_M$ quiver gauge theory. Unlike its $\mathcal{N}=4$ SYM counterpart, this matrix model is genuinely interacting even in the absence of mass deformations \cite{Pini:2017ouj,Galvagno:2020cgq}. Nevertheless, when expressed in a suitable basis of single-trace operators organized according to their twist charges, the interaction action takes a remarkably simple quadratic form, with its entire dependence on the 't Hooft coupling $\lambda$ encoded in a semi-infinite matrix $\textsf{X}$, whose entries are given by integrals of products of Bessel functions. This formulation, originally introduced in the context of $\mathcal{N}=2$ SCFTs with a single gauge group \cite{Beccaria:2020hgy} and subsequently extended to the quiver gauge theories considered here \cite{Billo:2021rdb}, has been successfully exploited to derive exact planar expressions for correlation functions of both local operators and Wilson loops, valid for arbitrary values of $\lambda$ \cite{Galvagno:2021bbj,Billo:2022gmq,Billo:2022fnb,Beccaria:2022ypy,Pini:2023lyo,Beccaria:2023kbl,Beccaria:2023qnu}. It also provides the starting point for our analysis of integrated correlators.

Despite these simplifications, extracting the strong-coupling behaviour of the resulting expressions remains a non-trivial task. Substantial progress in this direction has been made by recognizing that many observables involving the matrix $\textsf{X}$ admit a representation in terms of Fredholm determinants of Bessel operators, thereby allowing one to exploit powerful asymptotic methods to systematically derive strong-coupling expansions. Originally developed in the context of correlation functions of heavy half-BPS operators in $\mathcal{N}=4$ SYM \cite{Belitsky:2020qir}, these techniques have subsequently found applications to a variety of observables in $\mathcal{N}=2$ SCFTs \cite{Beccaria:2022ypy,Bajnok:2024ymr,Bajnok:2024epf,Bajnok:2024bqr}. In quiver gauge theories, in particular, exact relations between two- and three-point functions of chiral primary operators have further extended the scope of these methods, enabling the analytical determination of planar three-point functions at strong coupling \cite{Billo:2022lrv,Korchemsky:2025eyc,Ferrando:2025qkr,lePlat:2025eod}, with holographic studies both corroborating these results \cite{Skrzypek:2023fkr,Martinez:2025jjq} and providing further insights into the twisted sectors of these theories \cite{BarredoMartinez:2026wzn,BarredoMartinez:2026ksr}. For the integrated correlators considered here, however, the available results on the asymptotic behaviour of Fredholm determinants do not directly provide access to their strong-coupling expansions. Similar difficulties were encountered in previous studies of integrated correlators in $\mathcal{N}=2$ SCFTs, where the strong-coupling analysis relied on a combination of analytical and numerical methods \cite{Pini:2024zwi,DeSmet:2025mbc,DeLillo:2025eqg}. Developing a more efficient and fully analytical framework to overcome this limitation is therefore one of the main objectives of the present work. The key ingredient of our approach is an auxiliary deformation of the matrix $\textsf{X}$, parametrized by $\epsilon$, which allows us to establish a set of exact differential relations and reduce the problem to the determination of two functions, $V_0^{(\alpha)}(\lambda;\epsilon)$ and $V_1^{(\alpha)}(\lambda;\epsilon)$. By relating these functions to a suitably deformed version of an auxiliary function previously introduced in \cite{Beccaria:2023kbl}, we obtain a differential equation that, once the overall normalization is fixed, determines their strong-coupling expansions recursively. This construction provides a systematic analytical framework for determining the strong-coupling expansions of the integrated correlators to arbitrary order in inverse powers of $\sqrt{\lambda}$, thereby reproducing and extending the results of \cite{DeSmet:2025mbc,DeLillo:2025eqg}. More broadly, our approach extends the scope of the analytical techniques developed in the context of Fredholm determinants and may open the way to the strong-coupling analysis of a wider class of observables in $\mathcal{N}=2$ SCFTs.

Turning to the results for the integrated correlators, we derive exact expressions for their planar contribution, valid for arbitrary values of the 't Hooft coupling and for an arbitrary number of coincident twisted Wilson loops, subject to the appropriate constraints on their twist charges. Remarkably, despite the increasing complexity of the underlying matrix-model correlators as the number of Wilson loops grows, the final expressions exhibit a rather simple structure: integrated correlators involving an even number of Wilson loops reduce to weighted sums of integrated correlators involving only two Wilson loops, whereas in the odd case additional contributions from integrated correlators involving three Wilson loops are required. The corresponding weights are determined by ordinary two-point functions of twisted Wilson loops in the even case and by both two- and three-point functions in the odd case. The strong-coupling analysis of these fundamental building blocks, carried out using the analytical framework developed here, thus gives access to the asymptotic behaviour of the entire class of integrated correlators under consideration.

The paper is organized as follows. In Section \ref{sec:matrixmodel}, we introduce the matrix model associated with the $\mathbb{Z}_M$ quiver gauge theory and review the formalism underlying our large-$N$ analysis. In Section \ref{sec:Cplanar}, we derive exact expressions for the planar integrated correlators, treating separately the cases of an even and an odd number of coincident twisted Wilson loops. In Section \ref{sec: diff-relations}, we establish a set of exact differential relations that considerably simplify the structure of these expressions and provide the basis for the strong-coupling analysis carried out in Section \ref{sec:StrongCoupling}, where we develop a systematic analytical procedure to determine the corresponding asymptotic expansions to arbitrary order. Finally, in Section \ref{sec:conclusions}, we summarize our findings and discuss possible extensions of our results. The derivation of the planar connected four-point function and the analytical determination of the overall normalization entering the strong-coupling expansions are presented in Appendices \ref{app:four-point} and \ref{app:deformed-prefactor}, respectively.

\section{Matrix-model formulation}
\label{sec:matrixmodel}
\begin{figure}
    \centering
    \includegraphics[width=0.75\linewidth]{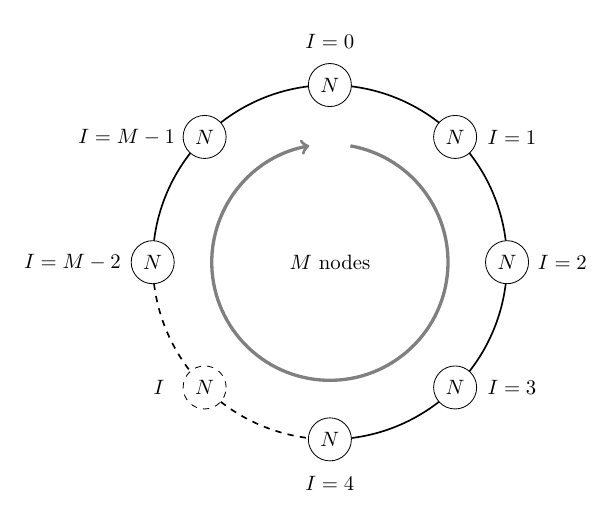}
    \caption{Graphical representation of the $4d$ $\mathcal{N}=2$ $\mathbb{Z}_M$ quiver gauge theory. Throughout this paper, the node index $I$ is understood modulo $M$, namely $I+M\sim I$.}
    \label{fig:quiver}
\end{figure}

As discussed in the Introduction, we consider the $\mathcal{N}=2$ quiver gauge theory arising as a $\mathbb{Z}_M$ orbifold of $\mathcal{N}=4$ SYM with gauge group $SU(MN)$. The matter content of this theory can be represented with the quiver diagram reported in Figure \ref{fig:quiver}, where each node represents an $SU(N)$ gauge group and each line corresponds to an $\mathcal{N}=2$ hypermultiplet in the bifundamental representation. This matter content ensures the vanishing of the $\beta$ functions, making the theory conformal. In particular, throughout this work,  we concentrate on the so-called ``orbifold fixed point", where the coupling constants associated with the $M$ nodes are set to a common value, namely $g_I=g$, with $I=0,...,M-1$.\\

To compute the integrated correlators defined in \eqref{eq:intro-general-integrated-correlator} we introduce the mass deformation of the $\mathbb{Z}_M$ quiver gauge theory, assigning mass $m_I$ to the $I$-th hypermultiplet, with $I=0,...,M-1$. Then, placing this theory on the sphere $S^4$, we exploit supersymmetric localization \cite{Pestun:2007rz} to write the mass-deformed partition function as 
\begin{align}
    \mathcal{Z}(m_I)= \left(\frac{8\pi^2N}{\lambda}\right)^{\frac{M(N^2-1)}{2}}\; \int\prod_{I=0}^{M-1} da_I\;\;\mathrm{e}^{-\frac{8\pi^2N}{\lambda}\operatorname{tr}a_I^2} \bigg|Z_{1-\text{loop}}(a_I,m_I)Z_{\text{inst}}(a_I,m_I)\bigg|^2\;,
    \label{eq:massdeformedpartitionfunction1}
\end{align}
where $\lambda = g^2N$ is the 't Hooft coupling and $a_I$ denotes matrices belonging to the $\mathfrak{su}(N)$ Lie algebra\footnote{The matrices $a_I$ and the corresponding integration measure can be expressed in terms of the generators $T^b$ of the $\mathfrak{su}(N)$ Lie algebra as 
\begin{align}
    a_I= \sum_{b=1}^{N^2-1} a_{I,b}T^b\;, \quad \quad da_I=\prod_{b=1}^{N^2-1}\frac{da_{I,b}}{\sqrt{2\pi}}
\end{align}
}. $Z_{1-\text{loop}}$ represents the $1$-loop contribution and it is given by
\begin{equation}
\Big|Z_{1-\text{loop}}(a_I,m_I)\Big|^2 =     \prod\limits_{I=0}^{M-1} \frac{\prod\limits_{i<j}^N H^2 (a_{I,i}-a_{I,j})}{\prod\limits_{i,j=1}^N H(a_{I,i}-a_{I+1,j}+m_I)^{\frac{1}{2}}\;H(a_{I,i}-a_{I+1,j}-m_I)^{\frac{1}{2}}}\;,
\label{eq:Z1loop_Squared}
\end{equation}
with
\begin{align}
    H(x)=\mathrm{e}^{-(1+\gamma)x^2}G(1+\ii x)G(1-\ii x)
\end{align}
where $G$ denotes the Barnes-G function and $\gamma$ is the Euler-Mascheroni constant.
Finally, $Z_{\text{inst}}$ is the instanton contribution that is exponentially suppressed in the large-$N$ limit at fixed $\lambda$, so from now on we set it to $1$. We then expand \eqref{eq:Z1loop_Squared} in the hypermultiplet masses up to quadratic order. We observe that this expansion contains no mixed terms of the form $m_I m_J$ with $I\neq J$, but only contributions proportional to $m_I^2$. We thus recover the same structure previously observed in the $M=2$ case studied in \cite{Pini:2024uia}. After performing the rescaling 
\begin{align}
    a_I\longrightarrow \sqrt{\frac{\lambda}{8\pi^2N}}a_I\;,
    \label{eq:rescaling}
\end{align}
we rewrite the small mass expansion of \eqref{eq:massdeformedpartitionfunction1} as 
\begin{align}
    \mathcal{Z}(m_I)= \int \prod_{I=0}^{M-1}da_I\; \exp\big[ -\operatorname{tr}a_I^2-S_0(a_I)+m_I^2\,\mathcal{M}_I+ O(m_I^4)\big]
\end{align}
where $S_0$ denotes the massless interaction action, previously considered in \cite{Pini:2017ouj,Galvagno:2020cgq}, while $\mathcal{M}_I$ encodes the quadratic mass deformation associated with the $I$-th hypermultiplet. Their explicit expressions are given by 
\begin{align}
&S_0(a_I)= \sum_{m=2}^\infty \sum_{k=2}^{2m}(-1)^{m+k}\;\bigg(\frac{\lambda}{8\pi^2N} \bigg)^{m} \binom{2m}{k} \frac{\zeta_{2m-1}}{2m} \big(\operatorname{tr}a_I^{2m-k}-\operatorname{tr}a_{I+1}^{2m-k} \big)\big(\operatorname{tr}a_I^{k}-\operatorname{tr}a_{I+1}^{k} \big)
\label{eq:S0}\\[0.5em]
&\mathcal{M}_I= \sum_{n=1}^\infty \sum_{\ell=0}^{2n}(-1)^{n+\ell+1}\;\frac{(2n+1)!\zeta_{2n+1}}{(2n-\ell)! \ell!}\bigg(\frac{\lambda}{8\pi^2N} \bigg)^n \;\operatorname{tr}a_I^{2n -\ell}\;\operatorname{tr}a_{I+1}^{\ell}
\label{eq:MI}
\end{align}
with $\zeta_n$ denoting the value of the Riemann zeta function $\zeta(n)$.

In the rescaled matrix model, the half-BPS Wilson loop $W^{(I)}$ associated with the $I$-th node of the quiver admits the representation \cite{Pestun:2007rz}
\begin{align}
    W^{(I)}= \frac{1}{N}\sum_{k=0}^\infty \frac{1}{k!} \left(\frac{\lambda}{2N} \right)^{\frac{k}{2}} \;\operatorname{tr}a_I^{k} \; \, .
    \label{eq:Wilson loop}
\end{align}
Using this expression, the Wilson loops $W_\alpha$ introduced in \eqref{eq:intro-twisted-wilson-loops} can be written as
\begin{align}
    W_{\alpha}= \frac{1}{N} \sum_{k=0}^\infty\frac{1}{k!}\left(\frac{\lambda}{2N} \right)^{\frac{k}{2}}\;A_{\alpha,k}\;,
    \label{eq:twisted Wilon loop}
\end{align}
where we have introduced the single-trace operators
\begin{align}
     A_{\alpha,k}= \frac{1}{\sqrt{M}}\sum_{I=0}^{M-1}\rho^{I\alpha}\;\operatorname{tr}a_I^{k} \, \ .
     \label{eq: A basis}
\end{align}
These operators are organized into twisted and untwisted sectors in complete analogy with the Wilson loops $W_\alpha$.

We are now ready to express the integrated correlators defined in \eqref{eq:intro-general-integrated-correlator} in terms of matrix-model expectation values. To this end, we first consider 
the small mass expansion of the vacuum expectation value of $n$ coincident twisted Wilson loops in the mass deformed theory, which takes the form 
\begin{align}
\mathcal{W}^{(n)}_{\alpha_1...\alpha_{n}}(m_I)= \frac{1}{\mathcal{Z}(m_I)} \int \prod_{I=0}^{M-1}da_I\;\bigg(\prod_{i=1}^n W_{\alpha_i} \bigg)\;\exp\big\{ -\operatorname{tr}a_I^2-S_0(a_I)+m_I^2\,\mathcal{M}_I+ O(m_I^4)\big\}\;.
\end{align}
As anticipated in the Introduction, we restrict our analysis to Wilson loops carrying nonzero twist charges, $\alpha_i\neq 0$ for $i=1,\ldots,n$, and satisfying the $\mathbb{Z}_M$ selection rule $\sum_{i=1}^{n}\alpha_i=0\ \mathrm{mod}\ M$. Taking the mass derivative prescribed by \eqref{eq:intro-general-integrated-correlator}, we obtain\footnote{To avoid confusion with the integrals $\mathcal{I}_n$ defined in \eqref{eq:V-deformed-symbol-integrals}, we adopt a different notation for integrated correlators involving coincident Wilson loops than in our previous work \cite{DeLillo:2025eqg}.}
\begin{align}
    \mathscr C^{(n)}_{\alpha_1,\ldots,\alpha_{n-1}}
    &=2\,\frac{
    \left\langle
    \left(\prod\limits_{i=1}^n W_{\alpha_i}\right)\mathcal M_I
    \right\rangle
    -\left\langle\prod\limits_{i=1}^n W_{\alpha_i}\right\rangle
     \langle\mathcal M_I\rangle}
    {\left\langle\prod\limits_{i=1}^n W_{\alpha_i}\right\rangle}\, .
    \label{eq: integrated correlator}
\end{align}
The denominator of (2.13) was analyzed in detail in \cite{Pini:2023lyo}. All expectation values entering this expression are computed in the massless matrix model of the $\mathbb{Z}_M$ quiver gauge theory. For an arbitrary function $f(a_I)$, we have
\begin{align}
    \langle f(a_I)\rangle =  \frac{\langle f(a_I) \;\mathrm{e}^{-S_0(a_I)} \rangle_0}{\langle \mathrm{e}^{-S_0(a_I)} \rangle_0}\;,
    \label{eq:vevMassless}
\end{align}
with $S_0$ defined in \eqref{eq:S0} and $\langle \cdot \rangle_0$ denoting the v.e.v. in the Gaussian matrix model. The latter can, in principle, be computed by exploiting the fission/fusion relations \cite{Billo:2017glv}, together with the identities satisfied by the vacuum expectation values of multi-traces correlators 
\cite{Beccaria:2020hgy}
\begin{align}
    t_{p_1,..,p_q}= \langle\operatorname{tr}a^{p_1}...\operatorname{tr}a^{p_q}\rangle_0\,.
\end{align}
In the next subsection we recall an alternative approach to computing expectation values in the interacting matrix model in the large-$N$ limit.
\subsection{\texorpdfstring{Computations in the  large-$N$ limit}{}}
As anticipated in the Introduction, the large-$N$ analysis of the $\mathbb{Z}_M$ quiver gauge theory can be efficiently carried out by introducing a basis of operators $\mathcal{P}_{\alpha,k}$, orthonormal with respect to the Gaussian matrix model. These are related to the operators $A_{\alpha,k}$ defined in \eqref{eq: A basis} through the following change of basis \cite{Billo:2022fnb,Billo:2021rdb}
\begin{align}
    A_{\alpha,k}=\bigg( \frac{N}{2}\bigg)^{\frac{k}{2}} \sum_{i=0}^{\lfloor \frac{k-1}{2} \rfloor} \sqrt{k - 2i} \binom{k}{i} \mathcal{P}_{\alpha, k-2i}+ \langle A_{\alpha,k} \rangle.
    \label{eq:P basis}
\end{align}
The main advantage of this change of basis is that the interaction action $S_0$, reported in \eqref{eq:S0}, takes a remarkably simple quadratic form \cite{Billo:2022fnb}
\begin{align}
    S_0= -\frac{1}{2}\sum_{\alpha=0}^{M-1} s_{\alpha} \sum_{k,\ell=2}^\infty \mathcal{P}_{M-\alpha,k}\; \textsf{X}_{k,\ell}\;\mathcal{P}_{\alpha,\ell}
    \label{eq:S0 P basis}
\end{align}
where
\begin{align}
s_\alpha \equiv \sin\left(\frac{\pi \alpha}{M}\right)^2 , 
\end{align}
and $\textsf{X}$ is a semi-infinite symmetric matrix, whose entries with opposite parity vanish
\begin{equation}
\textsf{X}_{2k, 2\ell+1} \equiv 0 , 
\end{equation}
while its non-trivial elements read
\begin{align}
\textsf{X}_{k,\ell} \equiv -8 (-1)^{\frac{k+\ell+2k\ell}{2}} \sqrt{k\ell} \int_0^\infty \frac{dt}{t} \frac{\text{e}^t}{(\text{e}^t - 1)^2} J_k\left(\frac{t\sqrt{\lambda}}{2\pi}\right) J_\ell\left(\frac{t\sqrt{\lambda}}{2\pi}\right) ,
\label{eq: X matrix}
\end{align}
where $k, \ell \geq 2$. It is worth noting that in \eqref{eq:S0 P basis} all the dependence on $\lambda$ has been resummed in terms of Bessel functions of the first kind. Many observables in the large-$N$ limit admit exact expressions in terms of the $\textsf{X}$-matrix. The quadratic form of the interaction action in \eqref{eq:S0 P basis} allows us to express the partition function and the corresponding free energy in the large-$N$ limit as \cite{Billo:2021rdb}
\begin{equation}
\mathcal Z \simeq
\prod_{\alpha=1}^{M-1}
\left[\det\left(1-s_\alpha\mathsf X\right)\right]^{-\frac{1}{2}}, \,
\qquad
\mathcal F \simeq
\frac{1}{2}\sum_{\alpha=1}^{M-1}
\operatorname{tr}\log\left(1-s_\alpha\mathsf X\right).
\end{equation}
Let us now analyze the properties of correlation functions of the $\mathcal{P}_{\alpha,k}$ operators in the massless interacting theory. We begin by observing that, from the definition \eqref{eq:P basis}, the 1-point functions vanish trivially, namely $\langle \mathcal{P}_{\alpha,k} \rangle = 0$. The planar term of the 2-point functions was derived in \cite{Billo:2022fnb} and is given by
\begin{align}
\langle \mathcal{P}_{\alpha,k} \;\mathcal{P}_{\beta,\ell} \rangle \simeq \delta_{\alpha+ \beta,0 \;\text{mod}\; M}\;\textsf{D}^{(\alpha)}_{k,\ell} , 
\label{eq: 2 point}
\end{align}
where
\begin{align}
\textsf{D}^{(\alpha)}_{k,\ell} = \delta_{k,\ell} + s_{\alpha}\textsf{X}_{k,\ell} + s_{\alpha}^2(\textsf{X}^2)_{k,\ell} +s_\alpha^3 (\textsf{X}^3)_{k,\ell} + \cdots \,. 
\label{eq: D}
\end{align}
Similarly, the planar term of the non-trivial 3-point functions is given by \cite{Billo:2022fnb}
\begin{align}
\langle \mathcal{P}_{\alpha,k} \mathcal{P}_{\beta,\ell} \mathcal{P}_{\gamma, q} \rangle \simeq \delta_{\alpha+\beta+\gamma, 0\;\text{mod}\;M}\; \delta_{\text{mod}(k+\ell+q,2),0} \;\frac{\textsf{d}_k^{(\alpha)}\;\textsf{d}_{\ell}^{(\beta)}\;\textsf{d}_q^{(\gamma)}}{M \sqrt{N}}
\label{eq: 3 point}
\end{align}
where
\begin{align}
\textsf{d}_k^{(\alpha)} = \sum_{\ell=2}^\infty \sqrt{\ell}\, \textsf{D}^{(\alpha)}_{k,\ell} .
\label{eq: d}
\end{align}
Moreover, the planar contribution to higher-point functions can then be computed using Wick’s theorem. Specifically, a correlation function of $2n$ $\mathcal{P}_{\alpha,k}$ operators can be decomposed into the sum over all possible Wick contractions among 2-point functions \eqref{eq: 2 point}. On the other hand, a correlator of $(2n + 1)$ $\mathcal{P}_{\alpha,k}$ operators can be written as the sum over all possible Wick contractions of a single 3-point function \eqref{eq: 3 point} and $(n - 1)$ 2-point functions. Finally, our analysis will also require the leading large-$N$ contribution to the connected four-point function $
\left\langle
\mathcal P_{\alpha_1,k_1}
\mathcal P_{\alpha_2,k_2}
\mathcal P_{\alpha_3,k_3}
\mathcal P_{\alpha_4,k_4}
\right\rangle_{\mathrm{conn}}\, ,
$
whose explicit derivation is presented in Appendix~\ref{app:four-point}.

For the subsequent analysis, it is convenient to express the operator $\mathcal{M}_I$ defined in \eqref{eq:MI} in terms of the $\mathcal{P}$ basis, generalizing the results obtained for the $M=2$ case in \cite{Pini:2024uia}. We find
\begin{align}
    \mathcal{M}_I=\mathcal{M}_I^{(0)}+ \mathcal{M}_I^{(1)} + \mathcal{M}_I^{(2)} \;,
    \label{eq:decomposition M}
\end{align}
where $\mathcal{M}_I^{(r)}$ denotes the contribution involving $r$ operators $\mathcal{P}_{\alpha,k}$, with $r=0,1,2$. Since $\mathcal{M}_I^{(0)}$ is independent of the $\mathcal{P}_{\alpha,k}$ operators, its contribution cancels in the definition of the integrated correlator \eqref{eq: integrated correlator}. We can therefore disregard this term and focus on the remaining two contributions, whose leading large-$N$ expressions read
\begin{subequations}
\begin{align}
    \mathcal{M}_I^{(1)}
    &\simeq\frac{N}{\sqrt M}
    \sum_{\alpha=0}^{M-1}\sum_{k=1}^{\infty}
    \textsf{M}_{0,2k}\,
    \rho^{-I\alpha}(1+\rho^{-\alpha})\,
    \mathcal{P}_{\alpha,2k}\,,
    \label{eq:M1}
    \\[0.5em]
    \mathcal{M}_I^{(2)}
    &=\frac1M\sum_{\alpha,\beta=0}^{M-1}
    \rho^{-I(\alpha+\beta)-\beta}
    \sum_{p,q=1}^{\infty}
    \Big[
    \textsf{M}_{2p,2q}\,
    \mathcal{P}_{\alpha,2p}\mathcal{P}_{\beta,2q}
+\textsf{M}_{2p+1,2q+1}\,
    \mathcal{P}_{\alpha,2p+1}\mathcal{P}_{\beta,2q+1}
    \Big]\,,
    \label{eq:M2}
\end{align}
\end{subequations}
with 
\begin{subequations}
\begin{align}
    &\textsf{M}_{0,n}= (-1)^{\frac{n}{2}+1}\sqrt{n}\int_0^{\infty}\frac{dt}{t}\;\frac{\mathrm{e}^t\;t^2}{(\mathrm{e}^t-1)^2}\left(\frac{4\pi}{t\sqrt{\lambda}} \right)\;J_1 \left(\frac{t\sqrt{\lambda}}{2\pi} \right)J_n\left(\frac{t\sqrt{\lambda}}{2\pi} \right) \\[0.5em]
    &\textsf{M}_{n,m}= (-1)^{\frac{n+m+2nm}{2}+1}\sqrt{n\;m}\int_0^{\infty}\frac{dt}{t}\;\frac{\mathrm{e}^t\;t^2}{(\mathrm{e}^t-1)^2}\;J_n \left(\frac{t\sqrt{\lambda}}{2\pi} \right)J_m\left(\frac{t\sqrt{\lambda}}{2\pi} \right)
    \label{eq:Mnm}
\end{align}
\end{subequations}

Finally, substituting the change of basis \eqref{eq:P basis} into the expression for the twisted ($\alpha \neq 0$) Wilson loop \eqref{eq:twisted Wilon loop} and resumming the resulting series, we obtain
\begin{equation}
    W_\alpha\simeq\frac1N\sum_{k=2}^{\infty}
    \sqrt{k}\,I_k(\sqrt\lambda)\,\mathcal P_{\alpha,k}\,,
    \qquad \alpha=1,\ldots,M-1\,,
    \label{eq:twisted-Wilson-loop-P-basis}
\end{equation}
where $I_k$ denotes the modified Bessel function of the first kind. We observe that
the constant contribution vanishes because
$\langle W_\alpha\rangle=0$ for nonzero twists. This representation allows us to express twisted Wilson-loop correlators directly in terms of correlation functions of the $\mathcal{P}_{\alpha,k}$ operators.

Before proceeding, it is worth noting that 
the decomposition \eqref{eq:decomposition M} allows us to rewrite
the integrated correlator \eqref{eq: integrated correlator} as
\begin{equation}
 \mathscr C^{(n)}_{\alpha_1,\ldots,\alpha_{n-1}}
    =
    2\,\frac{
    \mathcal K^{(1)}_{\alpha_1,\ldots,\alpha_{n-1}}
    +\mathcal K^{(2)}_{\alpha_1,\ldots,\alpha_{n-1}}
    }{\left\langle\prod\limits_{j=1}^{n}W_{\alpha_j}\right\rangle
    }\,,
    \label{eq:integrated-correlator-K}
\end{equation}
where
\begin{align}
    \mathcal K^{(i)}_{\alpha_1,\ldots,\alpha_{n-1}}
    &\equiv
    \left\langle
    \left(\prod_{j=1}^{n}W_{\alpha_j}\right)
    \mathcal M_I^{(i)}
    \right\rangle
    -
    \left\langle\prod_{j=1}^{n}W_{\alpha_j}\right\rangle
    \left\langle\mathcal M_I^{(i)}\right\rangle\,,
    \qquad i=1,2\,.
    \label{eq:K-definition}
\end{align}
We are now in a position to evaluate the integrated correlator \eqref{eq: integrated correlator} in the large-$N$ limit. This will be the focus of the next section.

\section{\texorpdfstring{The planar term of the integrated correlator $\mathscr{C}^{(n)}_{\alpha_1,\cdots,\alpha_{n-1}}$}{}}
\label{sec:Cplanar}
In this section, we compute the planar contribution to the
integrated correlator $\mathscr C^{(n)}_{\alpha_1,\ldots,\alpha_{n-1}}$
involving $n$ twisted Wilson loops.
Due to the different factorization properties of correlation
functions of $\mathcal{P}_{\alpha,k}$ operators, we treat separately the
cases of an even ($2n$) and an odd ($2n+1$) number of Wilson loops.
In each case, we first identify and compute the fundamental
building blocks, namely $\mathscr C^{(2)}_{\alpha}$ and
$\mathscr C^{(3)}_{\alpha,\beta}$, respectively, and subsequently extend our analysis to an arbitrary number of Wilson loops.
The resulting expressions are valid for arbitrary values of the 't Hooft coupling and provide the starting point for the strong-coupling analysis presented in the following sections.\footnote{We would like to point out that we restrict our analysis to configurations for which 
the planar contribution to the denominator is non-vanishing 
upon Wick factorization. Configurations for which this 
contribution vanishes would require extending the analysis 
to subleading orders in the large-$N$ expansion. 
An example is provided by the configuration with twist 
labels $(1,1,1,1)$ for $M=4$: although compatible with 
the $\mathbb{Z}_M$ selection rule, all pairwise contractions 
vanish, and this configuration is therefore excluded 
from our analysis.}

\subsection{\texorpdfstring{The even case: the integrated correlator $\mathscr{C}^{(2n)}_{\alpha_1,\cdots,\alpha_{2n-1}}$}{}}
Before turning to the general case of $2n$ coincident twisted Wilson loops, we first consider the simplest integrated correlator $\mathscr C^{(2)}_\alpha$, involving two twisted Wilson loops $W_\alpha$ and $W_\beta$. We therefore specialize \eqref{eq:integrated-correlator-K} to the case $n=2$. The $\mathbb{Z}_M$ symmetry requires their twist parameters to satisfy $\beta=-\alpha\mod M$.

The planar contribution to the denominator of this correlator was first computed in \cite{Pini:2023lyo} and takes the form
\begin{equation}
N^2\langle W_\alpha W_{-\alpha}\rangle
\simeq \mathcal Q^{(\alpha)}(\lambda)
\equiv \mathcal Q^{(\alpha)}_0(\lambda) + \mathcal Q^{(\alpha)}_1(\lambda)\, ,
\label{eq:two-Wilson-loop-denominator}
\end{equation}
where
\begin{subequations}
\begin{align}
    \mathcal Q^{(\alpha)}_0(\lambda)
    &=
    \sum_{q_1,q_2=1}^\infty
    \sqrt{(2q_1)(2q_2)}\,I_{2q_1}(\sqrt\lambda)I_{2q_2}(\sqrt\lambda)\,
    \textsf D^{(\alpha)}_{2q_1,2q_2}, \label{eq: C-even}\\[0.5em]
    \mathcal Q^{(\alpha)}_1(\lambda)
    &=
    \sum_{q_1,q_2=1}^{\infty}
    \sqrt{(2q_1+1)(2q_2+1)}\,I_{2q_1+1}(\sqrt\lambda)I_{2q_2+1}(\sqrt\lambda)\,
    \textsf D^{(\alpha)}_{2q_1+1,2q_2+1}\, .
    \label{eq: C-odd}
\end{align}
\label{eq: C}
\end{subequations}
These expressions are valid for arbitrary values of the 't Hooft coupling $\lambda$. We now turn to the numerator, focusing on the two contributions $\mathcal K_\alpha^{(1)}$ and $\mathcal K_\alpha^{(2)}$, whose general expressions are given in \eqref{eq:K-definition}. We evaluate these contributions separately, starting with $\mathcal K_\alpha^{(1)}$. Since the one-point functions of the $\mathcal{P}_{\alpha,k}$ operators vanish, by using \eqref{eq:M1} we have $\langle\mathcal M_I^{(1)}\rangle=0$. Using \eqref{eq:twisted-Wilson-loop-P-basis}, we then obtain
\begin{align}
    N^2\mathcal K_\alpha^{(1)}
    &\simeq\frac{N}{\sqrt M}
    \sum_{q_1,q_2=2}^{\infty}\sqrt{q_1q_2}\,
    I_{q_1}(\sqrt\lambda)I_{q_2}(\sqrt\lambda)
    \sum_{\gamma=0}^{M-1}\sum_{k=1}^{\infty}
    \textsf M_{0,2k}\,
    \rho^{-I\gamma}(1+\rho^{-\gamma})
\langle\mathcal P_{\alpha,q_1}
    \mathcal P_{-\alpha,q_2}\mathcal P_{\gamma,2k}\rangle\,.
    \label{eq:K1-expanded}
\end{align}
The selection rule encoded in \eqref{eq: 3 point} implies that only the $\gamma=0$ term contributes to the sum. We thus find
\begin{equation}
    N^2\mathcal K_\alpha^{(1)}
    \simeq\frac2M
\left(\sum_{k=1}^{\infty}\sqrt{2k}\,\textsf M_{0,2k}\right)
    \left[
    \big(V_{0}^{(\alpha)}\big)^2
    +\big(V_{1}^{(\alpha)}\big)^2
    \right],
    \label{K1_summed}
\end{equation}
where we have introduced
\begin{subequations}
\begin{align}
    V_{0}^{(\alpha)}
    &= \sum_{q=1}^{\infty}
    \sqrt{2q}\,I_{2q}(\sqrt\lambda)\,
    \textsf d_{2q}^{(\alpha)}\,,
    \label{eq:V-even}\\
    V_{1}^{(\alpha)}
    &= \sum_{q=1}^{\infty}
    \sqrt{2q+1}\,I_{2q+1}(\sqrt\lambda)\,
    \textsf d_{2q+1}^{(\alpha)}\,.
    \label{eq:V-odd}
\end{align}
\end{subequations}
The remaining sum over $k$ can be performed as
\begin{equation}
    \sum_{k=1}^{\infty}\sqrt{2k}\,\textsf M_{0,2k}
    =-\textsf M_{1,1}\,,
    \label{eq: sum-of-M02k}
\end{equation}
which follows from the Bessel identity
\begin{align}
\sum_{k=1}^\infty(-1)^k(2k)J_{2k}(x)=-\frac{x}{2}J_1(x).
\end{align}
We thus finally obtain
\begin{equation}
    N^2\mathcal K_\alpha^{(1)}
    \simeq-\frac{2\textsf M_{1,1}}M
    \left[
    \big(V_{0}^{(\alpha)}\big)^2
    +\big(V_{1}^{(\alpha)}\big)^2
    \right].
    \label{eq:K1-result}
\end{equation}
We now turn to the second contribution, $\mathcal K_\alpha^{(2)}$. Substituting \eqref{eq:M2} and \eqref{eq:twisted-Wilson-loop-P-basis} into \eqref{eq:K-definition}, we obtain
\begin{align}
    N^2\mathcal K_\alpha^{(2)}
    &\simeq\frac1M
    \sum_{q_1,q_2=2}^{\infty}\sqrt{q_1q_2}\,
    I_{q_1}(\sqrt\lambda)I_{q_2}(\sqrt\lambda)
    \sum_{\gamma,\delta=0}^{M-1}
    \rho^{-I(\gamma+\delta)-\delta}
    \sum_{\substack{p,q\ge2\\p+q\ \mathrm{even}}}
    \textsf M_{p,q}
    \nonumber\\
    &\quad\times\Big[
    \langle\mathcal P_{\alpha,q_1}\mathcal P_{-\alpha,q_2}
    \mathcal P_{\gamma,p}\mathcal P_{\delta,q}\rangle
    -\langle\mathcal P_{\alpha,q_1}\mathcal P_{-\alpha,q_2}\rangle
     \langle\mathcal P_{\gamma,p}\mathcal P_{\delta,q}\rangle
    \Big].
    \label{eq:K2-expanded}
\end{align}
At leading order in the large-$N$ expansion, the four-point function factorizes into products of two-point functions. The first disconnected contribution cancels against the subtraction in \eqref{eq:K2-expanded}, leaving only the two cross-contractions. Using \eqref{eq: 2 point}, we thus obtain
\begin{equation}
    N^2\mathcal K_\alpha^{(2)}
    \simeq\frac2M\cos\left(\frac{2\pi\alpha}{M}\right)
    \left[
    \widetilde{\mathcal{Q}}_{0}^{(\alpha)}
    +\widetilde{\mathcal{Q}}_{1}^{(\alpha)}
    \right],
    \label{eq:K2-result}
\end{equation}
where
\begin{subequations}
\begin{align}
    \widetilde{\mathcal{Q}}_{0}^{(\alpha)}
    &=
    \sum_{q_1,q_2,p,q=1}^{\infty}
    \sqrt{(2q_1)(2q_2)}\,
    I_{2q_1}(\sqrt\lambda)I_{2q_2}(\sqrt\lambda)
    \nonumber\\
    &\hspace{12mm}\times
    \textsf D_{2q_1,2p}^{(\alpha)}
    \textsf M_{2p,2q}
    \textsf D_{2q,2q_2}^{(\alpha)}\,,
    \label{eq:Q-even}\\[0.5em]
    \widetilde{\mathcal{Q}}_{1}^{(\alpha)}
    &=
    \sum_{q_1,q_2,p,q=1}^{\infty}
    \sqrt{(2q_1+1)(2q_2+1)}\,
    I_{2q_1+1}(\sqrt\lambda)I_{2q_2+1}(\sqrt\lambda)
    \nonumber\\
    &\hspace{12mm}\times
    \textsf D_{2q_1+1,2p+1}^{(\alpha)}
    \textsf M_{2p+1,2q+1}
    \textsf D_{2q+1,2q_2+1}^{(\alpha)}\,.
    \label{eq:Q-odd}
\end{align}
\label{eq:Q}
\end{subequations}

Finally, combining \eqref{eq:K1-result} and \eqref{eq:K2-result} with \eqref{eq:two-Wilson-loop-denominator}, we obtain the planar contribution to the integrated correlator for $n=2$
\begin{align}
    \mathscr C^{(2)}_\alpha
    \simeq\frac{4}{M\,\mathcal{Q}^{(\alpha)}(\lambda)}
    \Bigg\{&
    -\textsf M_{1,1}
    \left[
    \big(V_{0}^{(\alpha)}\big)^2
    +\big(V_{1}^{(\alpha)}\big)^2
    \right]+\cos\left(\frac{2\pi\alpha}{M}\right)
    \left[
    \widetilde{\mathcal{Q}}_{0}^{(\alpha)}
    +\widetilde{\mathcal{Q}}_{1}^{(\alpha)}
    \right]
    \Bigg\}.
    \label{eq:I2-result}
\end{align}
This expression is valid for arbitrary values of the 't Hooft
coupling $\lambda$.

We now turn to the integrated correlator involving $2n$ coincident twisted Wilson loops. Using the expansion  \eqref{eq:twisted-Wilson-loop-P-basis} and the leading-order Wick factorization of correlators of $\mathcal{P}_{\alpha,k}$ operators, we recover the expression for the denominator of the integrated correlator $\mathscr C^{(2n)}$ previously derived in \cite{Pini:2023lyo}, namely
\begin{align}  \left\langle\prod_{i=1}^{2n}W_{\alpha_i}\right\rangle
    &\simeq
    \frac{1}{2^n n!}
    \sum_{\sigma\,\in \, \mathcal{S}_{2n}}
    \prod_{j=1}^{n}
    \langle
    W_{\alpha_{\sigma(2j-1)}}
    W_{\alpha_{\sigma(2j)}}
    \rangle
    \nonumber\\
    &\simeq
    \frac{1}{2^n n!\,N^{2n}}
    \sum_{\sigma\,\in \, \mathcal{S}_{2n}}
    \prod_{j=1}^{n}
    \left[
    \delta_{\operatorname{Mod}
    (\alpha_{\sigma(2j-1)}+\alpha_{\sigma(2j)},M),0}\,
    \mathcal Q^{(\alpha_{\sigma(2j-1)})}(\lambda)
    \right].
    \label{eq:even-Wilson-denominator}
\end{align}
Here, $\sigma$ denotes a permutation belonging to the symmetric group $\mathcal{S}_{2n}$. We observe that the combinatorial factor $1/(2^n n!)$ compensates for the overcounting in the sum over permutations: the factor $2^n$ accounts for the exchanges of the two operators within each of the $n$ pairs, while $n!$ accounts for the permutations of the pairs themselves. Consequently, the sum includes each of the $(2n-1)!!$ distinct Wick pairings exactly once.

We now turn to the numerator of $\mathscr C^{(2n)}$, starting with the contribution involving $\mathcal M_I^{(1)}$. Expanding the Wilson loops in the $\mathcal P$-basis yields a $(2n+1)$-point correlator.
Twist conservation restricts the contribution to the untwisted component of $\mathcal M_I^{(1)}$, corresponding to $\alpha=0$ in \eqref{eq:M1}. At leading order, Wick factorization then reduces the correlator to a product of one three-point function and $(n-1)$ two-point functions. Using \eqref{eq: 3 point} and \eqref{eq: 2 point}, we obtain
\begin{equation}
    \mathcal K^{(1)}_{\alpha_1,\ldots,\alpha_{2n-1}}
    \simeq
    \frac{1}{2^n(n-1)!}
    \sum_{\sigma \, \in \, \mathcal{S}_{2n}}
    \delta_{\operatorname{Mod}
    (\alpha_{\sigma(1)}+\alpha_{\sigma(2)},M),0}\,
    \mathcal K_{\alpha_{\sigma(1)}}^{(1)}
    \prod_{j=2}^{n}
    \langle
    W_{\alpha_{\sigma(2j-1)}}
    W_{\alpha_{\sigma(2j)}}
    \rangle\, ,
    \label{eq:even-K1-factorization}
\end{equation}
where $\mathcal K_\alpha^{(1)}$ is given in \eqref{eq:K1-result}.
The contribution involving $\mathcal M_I^{(2)}$ can be treated
similarly. Expanding the Wilson loops in the $\mathcal P$-basis yields a $(2n+2)$-point correlator of $\mathcal P$ operators, which factorizes at leading order into a product of $(n+1)$ two-point functions. Using \eqref{eq: 2 point}, we get
\begin{equation}
    \mathcal K^{(2)}_{\alpha_1,\ldots,\alpha_{2n-1}}
    \simeq
    \frac{1}{2^n(n-1)!}
    \sum_{\sigma \, \in \, \mathcal{S}_{2n}}
    \delta_{\operatorname{Mod}
    (\alpha_{\sigma(1)}+\alpha_{\sigma(2)},M),0}\,
    \mathcal K_{\alpha_{\sigma(1)}}^{(2)}
    \prod_{j=2}^{n}
    \langle
    W_{\alpha_{\sigma(2j-1)}}
    W_{\alpha_{\sigma(2j)}}
    \rangle\, ,
    \label{eq:even-K2-factorization}
\end{equation}
where $\mathcal K_\alpha^{(2)}$ is given by \eqref{eq:K2-result}.
Combining \eqref{eq:even-K1-factorization} and
\eqref{eq:even-K2-factorization} with
\eqref{eq:even-Wilson-denominator}, we finally obtain
\begin{equation}
    \mathscr C^{(2n)}_{\alpha_1,\ldots,\alpha_{2n-1}}
    \simeq
    \frac{
        \displaystyle\sum_{\sigma\in\mathcal S_{2n}}
        \left[
        \prod_{j=1}^{n}
        \big\langle
        W_{\alpha_{\sigma(2j-1)}}W_{\alpha_{\sigma(2j)}}
        \big\rangle
        \right]
        \left[
        \sum_{j=1}^{n}\mathscr C^{(2)}_{\alpha_{\sigma(2j-1)}}
        \right]
    }{
        \displaystyle\sum_{\sigma\in\mathcal S_{2n}}
        \prod_{j=1}^{n}
        \big\langle
        W_{\alpha_{\sigma(2j-1)}}W_{\alpha_{\sigma(2j)}}
        \big\rangle
    }.
    \label{eq:even-integrated-result}
\end{equation}
Thus, at leading order in the large-$N$ expansion, the integrated correlator involving $2n$ coincident twisted Wilson loops reduces to a weighted sum of integrated correlators with two Wilson loops, where the weights are determined by the ordinary two-point functions of twisted Wilson loops.
This result provides the final expression for $\mathscr{C}^{(2n)}$, valid for arbitrary values of the 't Hooft coupling, and will be used in the following to investigate its strong-coupling limit.

\subsection{\texorpdfstring{The odd case: the integrated correlator $\mathscr{C}^{(2n+1)}_{\alpha_1,\cdots,\alpha_{2n}}$}{}}
We now move to consider the integrated correlator involving an odd number
of coincident twisted Wilson loops. As in the previous subsection,
we begin with the simplest case, involving three Wilson loops, which
provides the building block needed for the general $(2n+1)$ computation. In this case the integrated correlator depends on two independent twist labels,
$\alpha$ and $\beta$, while the third is fixed, namely
\begin{equation}
    \gamma\equiv-\alpha-\beta\pmod M\,.
\end{equation}
Setting $n=3$ in \eqref{eq:integrated-correlator-K}, we recall that the denominator of $\mathscr C^{(3)}$ was previously evaluated in \cite{Pini:2023lyo} and is given by
\begin{align}
    \langle W_\alpha W_\beta W_\gamma\rangle
    \simeq\frac1{\sqrt M\,N^4}\Big[
    &V_{0}^{(\alpha)}
     V_{0}^{(\beta)}
     V_{0}^{(\gamma)}
+V_{0}^{(\alpha)}
      V_{1}^{(\beta)}
      V_{1}^{(\gamma)}
    \nonumber\\
    &+V_{1}^{(\alpha)}
      V_{0}^{(\beta)}
      V_{1}^{(\gamma)}
+V_{1}^{(\alpha)}
      V_{1}^{(\beta)}
      V_{0}^{(\gamma)}
    \Big]\,,
    \label{eq:three-Wilson-loop-denominator}
\end{align}
where $V^{(\alpha)}_{0}$ and $V^{(\alpha)}_{1}$ are defined in \eqref{eq:V-even} and \eqref{eq:V-odd}, respectively. Then, to evaluate the connected correlator $\mathcal K_{\alpha,\beta}^{(1)}$, defined in \eqref{eq:K-definition}, we use \eqref{eq:M1} together with the expansion \eqref{eq:twisted-Wilson-loop-P-basis}. Twist conservation selects only the untwisted component of $\mathcal M_I^{(1)}$, leading to
\begin{align}
    N^3\mathcal K_{\alpha,\beta}^{(1)}
    \simeq{}&\frac{2N}{\sqrt M}
    \sum_{q_1,q_2,q_3=2}^{\infty}\sqrt{q_1q_2q_3}\,
    I_{q_1}(\sqrt\lambda)I_{q_2}(\sqrt\lambda)I_{q_3}(\sqrt\lambda)
    \sum_{k=1}^{\infty}\textsf M_{0,2k}
    \langle
    \mathcal P_{\alpha,q_1}\mathcal P_{\beta,q_2}
    \mathcal P_{\gamma,q_3}\mathcal P_{0,2k}
    \rangle\,.
    \label{eq:K3-1-expanded}
\end{align}
We observe that the four-point function of $\mathcal{P}_{\alpha,k}$ operators coincides with its connected part $\langle
\mathcal P_{\alpha,q_1}\mathcal P_{\beta,q_2}
    \mathcal P_{\gamma,q_3}\mathcal P_{0,2k}
    \rangle_c$. Indeed, all disconnected contributions involve either a two-point
function between a twisted operator and the untwisted operator
$\mathcal P_{0,2k}$, which vanishes by twist conservation, or a
vanishing one-point function.
Recasting the correlator \eqref{eq:K3-1-expanded} in terms of
connected four-point functions is particularly convenient for
the analysis of its large-$N$ behavior.
As shown in Appendix \ref{app:four-point}, the planar contribution
to the connected four-point function takes the form
\begin{align}
    &\langle
    \mathcal P_{\alpha,q_1}\mathcal P_{\beta,q_2}
    \mathcal P_{\gamma,q_3}\mathcal P_{0,2k}
    \rangle_c
    \nonumber\\
    &\quad\simeq
    \sqrt{k}\,
    \langle
    \mathcal P_{\alpha,q_1}\mathcal P_{\beta,q_2}
    \mathcal P_{\gamma,q_3}\mathcal P_{0,2}
    \rangle_c
    +\delta_{\operatorname{Mod}(q_1+q_2+q_3,2),0}\,\frac{\sqrt{2k}(k^2-1)}{MN^2}
    \textsf d_{q_1}^{(\alpha)}
    \textsf d_{q_2}^{(\beta)}
    \textsf d_{q_3}^{(\gamma)}\,.
    \label{eq:P-four-point-k-reduction}
\end{align}
The term containing $\mathcal P_{0,2}$
can be evaluated using the identity\footnote{We refer to Section \ref{sec:C-from-V}
for its derivation.}
\begin{equation}
    \langle W_\alpha W_\beta W_\gamma\mathcal P_{0,2}\rangle_c
    =\frac{\sqrt2}{N\sqrt M}\,
    \lambda\partial_\lambda
    \langle W_\alpha W_\beta W_\gamma\rangle\, .
    \label{eq:WWW-P2-coupling}
\end{equation}
As for the term proportional to the product of three $\textsf d_{q_i}^{(\alpha_i)}$ in \eqref{eq:P-four-point-k-reduction}
, the sums over their indices $q_i$ reconstruct the three-point function
of twisted Wilson loops,  according to \eqref{eq: 3 point}. Combining these results, we obtain 
\begin{equation}
    \mathcal K_{\alpha,\beta}^{(1)}
    \simeq\frac2M
    \sum_{k=1}^{\infty}\sqrt{2k}\,\textsf M_{0,2k}
    \left[\lambda\partial_\lambda+k^2-1\right]
    \langle W_\alpha W_\beta W_\gamma\rangle\,.
    \label{eq:K3-1-mass-sum}
\end{equation}
Here the derivative acts only on the Wilson-loops
expectation value. The sum over $k$ can then be performed analytically by exploiting \eqref{eq: sum-of-M02k} together with the identity
\begin{align}
\sum_{k=1}^{\infty}\sqrt{2k}(k^2-1)\,\textsf M_{0,2k}
    &=\frac12\left(
    \textsf M_{1,1}
    -\lambda\partial_\lambda\textsf M_{1,1}
    \right),
\label{eq:three-line-mass-sums}
\end{align}
we thus arrive at the following final expression for $\mathcal K_{\alpha,\beta}^{(1)}$
\begin{align}
    \mathcal K_{\alpha,\beta}^{(1)}
    \simeq\frac2M\Bigg[
    &
   +\frac12\Big(
    \textsf M_{1,1}
    -\lambda\partial_\lambda(\textsf{M}_{1,1})
    \Big)
    \langle W_\alpha W_\beta W_\gamma\rangle -\textsf M_{1,1}\,
    \lambda\partial_\lambda
    \langle W_\alpha W_\beta W_\gamma\rangle
    \Bigg].
    \label{eq:K3-1-result}
\end{align}
We next turn to the second connected correlator,
$\mathcal K_{\alpha,\beta}^{(2)}$.
Expanding the Wilson loops in the $\mathcal P$-basis and
using the explicit expression for $\mathcal M_I^{(2)}$,
we obtain a five-point function of $\mathcal P$ operators,
whose leading contribution in the large-$N$ limit factorizes
into the product of a two-point and a three-point function.
The possible contractions pair one external operator from the Wilson loops
with one $\mathcal{P}$ operator from $\mathcal M_I^{(2)}$, leaving the other
three operators in a three-point function. The contribution in which the two $\mathcal P$
operators entering $\mathcal M_I^{(2)}$ are contracted
with each other need not be considered, since they cancel
against the disconnected term in the definition
\eqref{eq:K-definition} of $\mathcal{K}^{(2)}_{\alpha,\beta}$.

Using \eqref{eq: 2 point} and \eqref{eq: 3 point}, we obtain
\begin{align}
    \mathcal K_{\alpha,\beta}^{(2)}
    \simeq{}&
    \frac{2}{M\sqrt M\,N^4}
    \sum_{\mathrm{cyc}(\alpha,\beta,\gamma)}
    \cos\left(\frac{2\pi\alpha}{M}\right)
    \Bigg[
    \widetilde{ V}_{0}^{(\alpha)}
    \left(
    V_{0}^{(\beta)}
    V_{0}^{(\gamma)}
    +V_{1}^{(\beta)}
    V_{1}^{(\gamma)}
    \right)
    \nonumber\\
    &\hspace{35mm}
    +\widetilde{ V}_{1}^{(\alpha)}
    \left(
    V_{0}^{(\beta)}
    V_{1}^{(\gamma)}
    +V_{1}^{(\beta)}
    V_{0}^{(\gamma)}
    \right)
    \Bigg],
    \label{eq:K3-2-result}
\end{align}
where the sum runs over the three cyclic permutations of
the fixed twist charges $(\alpha,\beta,\gamma)$.
More explicitly, for any function $f(\alpha,\beta,\gamma)$,
we define
\begin{equation}
    \sum_{\mathrm{cyc}(\alpha,\beta,\gamma)}
    f(\alpha,\beta,\gamma)
    =
    f(\alpha,\beta,\gamma)
    +f(\beta,\gamma,\alpha)
    +f(\gamma,\alpha,\beta)\, .
    \label{eq:cycle-sum}
\end{equation}
Furthermore, in \eqref{eq:K3-2-result} we have introduced
the quantities
\begin{subequations}
\begin{align}
    \widetilde{ V}_{0}^{(\alpha)}
    &:=
    \sum_{q_1,q_2,q_3=1}^{\infty}
    \sqrt{2q_1}\,I_{2q_1}(\sqrt\lambda)\,
    \textsf D_{2q_1,2q_2}^{(\alpha)}
    \textsf M_{2q_2,2q_3}
    \textsf d_{2q_3}^{(\alpha)}\,,
    \label{eq:Qtilde-even}\\
    \widetilde{V}_{1}^{(\alpha)}
    &:=
    \sum_{q_1,q_2,q_3=1}^{\infty}
    \sqrt{2q_1+1}\,I_{2q_1+1}(\sqrt\lambda)\,
    \textsf D_{2q_1+1,2q_2+1}^{(\alpha)}
    \textsf M_{2q_2+1,2q_3+1}
    \textsf d_{2q_3+1}^{(\alpha)}\,,
    \label{eq:Qtilde-odd}
\end{align}
\label{eq:Qtilde}
\end{subequations}

Finally, by combining \eqref{eq:K3-1-result} and \eqref{eq:K3-2-result},
we obtain the planar integrated correlator
\begin{align}
    \mathscr C^{(3)}_{\alpha,\beta}
    \simeq{}&
    -\frac{4}{M}\textsf M_{1,1}\,\lambda\partial_\lambda
    \log\langle W_\alpha W_\beta W_\gamma\rangle
    +\frac{2}{M}\left(\textsf M_{1,1}
    -\lambda\partial_\lambda\textsf M_{1,1}\right)
    \nonumber\\
    &+\frac{4}{M\sqrt M\,N^4\langle W_\alpha W_\beta W_\gamma\rangle}
    \sum_{\mathrm{cyc}(\alpha,\beta,\gamma)}
    \cos\left(\frac{2\pi\alpha}{M}\right)
    \Big[
    \widetilde{V}_{0}^{(\alpha)}
    \left(V_{0}^{(\beta)}V_{0}^{(\gamma)}
    +V_{1}^{(\beta)}V_{1}^{(\gamma)}\right)
    \nonumber\\
    &\hspace{30mm}
    +\widetilde{ V}_{1}^{(\alpha)}
    \left(V_{0}^{(\beta)}V_{1}^{(\gamma)}
    +V_{1}^{(\beta)}V_{0}^{(\gamma)}\right)
    \Big],
    \label{eq:I3-result}
\end{align}
with $\gamma\equiv-\alpha-\beta\pmod M$.

We now consider the integrated correlator involving $2n+1$
coincident twisted Wilson lines. Its denominator was computed in \cite{Pini:2023lyo} by
exploiting the factorization of the leading large-$N$
contribution to the $(2n+1)$-point functions of $\mathcal P_{\alpha,k}$
operators into products of one three-point function and
$n-1$ two-point functions. The resulting expression reads
\begin{equation}
\left\langle\prod_{i=1}^{2n+1}W_{\alpha_i}\right\rangle
    \, \simeq \,
    \frac{1}{3!\,2^{n-1}(n-1)!}
    \sum_{\sigma\,\in \, \mathcal{S}_{2n+1}}
    \langle
    W_{\alpha_{\sigma(1)}}
    W_{\alpha_{\sigma(2)}}
    W_{\alpha_{\sigma(3)}}
    \rangle \,
    \prod_{j=2}^{n}
    \langle
    W_{\alpha_{\sigma(2j)}}
    W_{\alpha_{\sigma(2j+1)}}
    \rangle\, ,
    \label{eq:odd-Wilson-denominator}
\end{equation}
where $\sigma$ denotes a permutation belonging to the symmetric group $\mathcal{S}_{2n+1}$. We observe that the overall combinatorial factor appearing in the expression above can be understood as follows. First we notice that
there are $\binom{2n+1}{3}$ possible ways of selecting the
three operators entering the three-point function.
Then, the remaining $2n-2$ operators can be grouped into
$n-1$ pairs in $(2n-2)!/[2^{n-1}(n-1)!]$ distinct ways,
where the factor $2^{n-1}$ accounts for the exchanges of
the two operators within each pair, while $(n-1)!$ accounts
for the permutations of the pairs themselves.
The total number of distinct factorizations is thus
\begin{equation}
    \binom{2n+1}{3}
    \frac{(2n-2)!}{2^{n-1}(n-1)!}
    =
    \frac{(2n+1)!}{3!\,2^{n-1}(n-1)!}\,.
\end{equation}
Finally, recalling that the sum over $\mathcal S_{2n+1}$
contains $(2n+1)!$ terms, we find 
\begin{equation}
    \frac{1}{3!\,2^{n-1}(n-1)!}\,.
 \label{eq:NumericOverall}   
\end{equation}

We now turn to the numerator of the integrated correlator
$\mathscr{C}^{(2n+1)}$ and analyze separately the contributions
arising from $\mathcal M_I^{(1)}$ and $\mathcal M_I^{(2)}$,
starting with the former. As before, twist-charge conservation requires us to retain only the untwisted contribution inside $\mathcal M_I^{(1)}$, i.e. to set $\alpha=0$ in \eqref{eq:M1}. Upon expanding the Wilson loops in the $\mathcal P$-basis, we are thus led to consider a $(2n+2)$-point function of
$\mathcal P$ operators, involving one untwisted operator $\mathcal P_{0,k}$ and $2n+1$ twisted operators. Since any two-point function between $\mathcal P_{0,k}$ and a twisted operator $\mathcal P_{\alpha\neq 0,q}$
vanishes by twist conservation, the untwisted operator cannot enter any of the two-point functions arising from the factorization of the correlator. At leading order in the large-$N$ expansion, we therefore identify two distinct factorization structures, both contributing at the same order in the $1/N$ expansion.
The first consists of a connected four-point function involving the untwisted operator $\mathcal P_{0,k}$ and three twisted operators, multiplied by $n-1$ two-point functions involving only twisted operators. The second, which arises only for $n\geq 2$, consists of the product of two three-point functions and $n-2$ two-point functions, with the untwisted operator $\mathcal P_{0,k}$ entering one of the two three-point functions. The key observation is that both contributions can be
evaluated by making use of the results derived
previously. Specifically, the contribution in which the untwisted operator $\mathcal{P}_{0,k}$ enters the connected four-point function can be evaluated using
\eqref{eq:K3-1-result}, while the one in which it enters
a three-point function can be evaluated using
\eqref{eq:K1-result}.

We now turn to the insertion of the operator
$\mathcal M_I^{(2)}$. In this case, we are led to consider
a $(2n+3)$-point function of $\mathcal P_{\alpha,k}$
operators, whose leading contribution in the large-$N$
expansion factorizes into the product of one three-point
function and $n$ two-point functions.
According to the definition \eqref{eq:K-definition},
we must discard the contributions in which the two
$\mathcal P_{\alpha,k}$ operators entering $\mathcal M_I^{(2)}$
are contracted with each other.
The remaining terms give the connected correlator
$\mathcal K^{(2)}$ for the case under consideration.
Its evaluation can be carried out analytically by making
use of the results derived previously, depending on how
the two $\mathcal P_{\alpha,k}$ operators entering $\mathcal M_I^{(2)}$
are distributed among the correlators in the factorized
expression. Specifically, when one of the two $\mathcal P$
operators enters the three-point function, we can make
use of \eqref{eq:K3-2-result}, whereas when the two
operators enter two distinct two-point functions, we can
exploit \eqref{eq:K2-result}. We thus obtain analytic expressions for the planar
contributions to both connected correlators defined in
\eqref{eq:K-definition}, corresponding to $i=1,2$.
These can be expressed in terms of two- and
three-point functions of twisted Wilson loops and read 
\begin{align}
    \mathcal K^{(i)}_{\alpha_1,\ldots,\alpha_{2n}}
    &\simeq
    \frac{1}{3!\,2^{n-1}(n-1)!}
    \sum_{\sigma \, \in \, \mathcal{S}_{2n+1}}
    \Bigg[
    \mathcal K^{(i)}_{\alpha_{\sigma(1)},\alpha_{\sigma(2)}}
    \prod_{j=2}^{n}
    \langle W_{\alpha_{\sigma(2j)}}
            W_{\alpha_{\sigma(2j+1)}}\rangle
    \nonumber\\
    &\quad+
    \langle W_{\alpha_{\sigma(1)}}W_{\alpha_{\sigma(2)}}
            W_{\alpha_{\sigma(3)}}\rangle
    \sum_{j=2}^{n}
    \delta_{\operatorname{Mod}
    (\alpha_{\sigma(2j)}+\alpha_{\sigma(2j+1)},M),0}\,
    \mathcal K^{(i)}_{\alpha_{\sigma(2j)}}
    \prod_{\substack{h=2\\h\ne j}}^{n}
    \langle W_{\alpha_{\sigma(2h)}}
            W_{\alpha_{\sigma(2h+1)}}\rangle
    \Bigg]\, \ ,
    \label{eq:odd-K-factorization}
\end{align}
where the sum over the permutations $\sigma$ of the symmetric group $\mathcal{S}_{2n+1}$
is understood to be restricted to those satisfying
$\alpha_{\sigma(1)}+\alpha_{\sigma(2)}+\alpha_{\sigma(3)}
=0\mod M$, as required by twist-charge conservation.
Since this condition fixes $\alpha_{\sigma(3)}$ in terms of
the other two twist charges, the third index of
$\mathcal K^{(i)}$ in the first line of
\eqref{eq:odd-K-factorization} has been suppressed. We also observe that, for both $i=1$ and $i=2$, the two
lines in \eqref{eq:odd-K-factorization} originate from
the distinct factorization structures discussed above.  The overall numerical factor coincides with \eqref{eq:NumericOverall}.
Hence, combining
\eqref{eq:odd-K-factorization} with
\eqref{eq:odd-Wilson-denominator}, we obtain
\begin{equation}
\label{eq:odd-integrated-result}
\mathscr C^{(2n+1)}_{\alpha_1,\ldots,\alpha_{2n}}
\simeq
\frac{
\displaystyle\sum_{\sigma\in\mathcal S_{2n+1}}
    \big\langle W_{\alpha_{\sigma(1)}}W_{\alpha_{\sigma(2)}}
                W_{\alpha_{\sigma(3)}}\big\rangle
    \prod_{j=2}^{n}
    \big\langle W_{\alpha_{\sigma(2j)}}W_{\alpha_{\sigma(2j+1)}}
    \big\rangle
    \left[
        \mathscr C^{(3)}_{\alpha_{\sigma(1)},\alpha_{\sigma(2)}}
        +\sum_{j=2}^{n}\mathscr C^{(2)}_{\alpha_{\sigma(2j)}}
    \right]
}{
\displaystyle\sum_{\sigma\in\mathcal S_{2n+1}}
    \big\langle W_{\alpha_{\sigma(1)}}W_{\alpha_{\sigma(2)}}
                W_{\alpha_{\sigma(3)}}\big\rangle
    \prod_{j=2}^{n}
    \big\langle W_{\alpha_{\sigma(2j)}}W_{\alpha_{\sigma(2j+1)}}
    \big\rangle
},
\end{equation}
where the sum over the permutations takes into account the constraint
$\alpha_{\sigma(1)}+\alpha_{\sigma(2)}+\alpha_{\sigma(3)}
\equiv 0 \pmod M$, while the two-point functions enforce twist
neutrality for each pair.  For each permutation, the square bracket
collects the integrated correlator involving three Wilson lines \eqref{eq:I3-result} and one
integrated correlator involving two-twisted Wilson lines \eqref{eq:I2-result} for each of the $n-1$ pairs.

\section{\texorpdfstring{Reduction to $V_{\ell}^{(\alpha)}$ via exact differential relations}{}}
\label{sec: diff-relations}
In the previous section, we computed the leading contribution in the large-$N$ expansion of the integrated correlator \eqref{eq: integrated correlator}, which can be expressed in terms of the building blocks $V^{(\alpha)}_\ell$, $\widetilde{  V}^{(\alpha)}_\ell$, $\mathcal Q^{(\alpha)}$ and $\widetilde{\mathcal Q}^{(\alpha)}_\ell$, with $\ell=0,1$.
Remarkably, as we show in this section, the last quantities can be related to $V^{(\alpha)}_\ell$ through exact differential relations, thereby allowing us to derive their strong-coupling expansions directly from those of $V^{(\alpha)}_0$ and $V^{(\alpha)}_1$.
\subsection{An exact differential relation between \texorpdfstring{$\mathcal Q^{(\alpha)}$}{} and \texorpdfstring{$V^{(\alpha)}_\ell$}{}}
\label{sec:C-from-V}

We begin by relating the two-point function of twisted Wilson loop operators, $\mathcal Q^{(\alpha)}(\lambda)$, defined in \eqref{eq:two-Wilson-loop-denominator}, to the quantities $V_{0}^{(\alpha)}$ and $V_{1}^{(\alpha)}$ introduced in \eqref{eq:V-even} and \eqref{eq:V-odd}, respectively.
To this end, let us consider the expectation value of an operator $\mathcal O(a)$ in the massless matrix model with interaction action \eqref{eq:S0}, prior to performing the rescaling \eqref{eq:rescaling}.
We further assume that $\mathcal O(a)$ has no explicit dependence on $\lambda$.
Since the overall normalization factor of the partition function \eqref{eq:massdeformedpartitionfunction1}, evaluated at $m_I=0$, cancels between the numerator and the denominator in the definition \eqref{eq:vevMassless} of $\langle\mathcal O\rangle$, the only explicit dependence on $\lambda$ resides in the Gaussian exponent.
Differentiating $\langle\mathcal O\rangle$ with respect to $\lambda$ and subsequently performing the rescaling \eqref{eq:rescaling}, which absorbs the overall  coupling dependence into the eigenvalues, we obtain
\begin{equation}
    \lambda\partial_\lambda\langle\mathcal O\rangle
    =
    \left[
    \left\langle\mathcal O
    \sum_{I=0}^{M-1}\operatorname{tr}a_I^2\right\rangle
    -\langle\mathcal O\rangle
     \left\langle\sum_{I=0}^{M-1}\operatorname{tr}a_I^2\right\rangle
    \right].
    \label{eq: diff1}
\end{equation}
Passing first to the basis of the $A$ operators \eqref{eq: A basis} and then to that of $\mathcal{P}$'s
\eqref{eq:P basis}, we have
\begin{equation}
    \sum_{I=0}^{M-1}\operatorname{tr}a_I^2
    =\sqrt M\,A_{0,2}
    =N\sqrt{\frac M2}\,\mathcal P_{0,2}
     +\sqrt M\,\langle A_{0,2}\rangle.
\end{equation}
Substituting the previous expression in \eqref{eq: diff1}, the last term
cancels in the difference. Thus
\begin{equation}
    \lambda\partial_\lambda\langle\mathcal O\rangle
    =
    N\sqrt{\frac M2}
    \left[
    \langle\mathcal O\,\mathcal P_{0,2}\rangle
    -\langle\mathcal O\rangle\langle\mathcal P_{0,2}\rangle
    \right].
    \label{eq:coupling-insertion}
\end{equation}
We now specialize to the case $\mathcal O=W_\alpha W_{-\alpha}$. Using \eqref{eq:two-Wilson-loop-denominator}, the left-hand side of the above identity reads, at leading order in the large-$N$ expansion,
\begin{equation}
\lambda\partial_\lambda\langle W_\alpha W_{-\alpha}\rangle
    \simeq \frac{1}{N^2}\lambda\partial_\lambda \mathcal Q^{(\alpha)}(\lambda).
\end{equation}
On the other hand, the expression on the right-hand side of \eqref{eq:coupling-insertion} reduces to the connected three-point function $\langle W_\alpha W_{-\alpha}\mathcal P_{0,2}\rangle_c$, since the one-point functions of the twisted Wilson loops vanish.
By expressing the twisted Wilson loop operators in the $\mathcal P$-basis using \eqref{eq:twisted-Wilson-loop-P-basis} and evaluating the resulting three-point functions of $\mathcal P$ operators by means of \eqref{eq: 3 point}, we obtain
\begin{align}
    \langle W_\alpha W_{-\alpha}\mathcal P_{0,2}\rangle_c
    \simeq\frac{\sqrt{2}}{\sqrt M\,N^3}
    \left[
    \big(V_{0}^{(\alpha)}\big)^2
    +\big(V_{1}^{(\alpha)}\big)^2
    \right].
\end{align}
Combining the above results for the left- and right-hand sides of \eqref{eq:coupling-insertion}, we arrive at the exact relation
\begin{equation}
    \lambda\partial_\lambda \mathcal Q^{(\alpha)}(\lambda)
    =
    \left(V_{0}^{(\alpha)}(\lambda)\right)^2
    +\left(V_{1}^{(\alpha)}(\lambda)\right)^2.
    \label{eq:C-V-relation}
\end{equation}
Finally, taking into account that $\mathcal Q^{(\alpha)}(0)=0$ for $\alpha\neq0$, we can integrate \eqref{eq:C-V-relation} to obtain
\begin{equation}
    \mathcal Q^{(\alpha)}(\lambda)
    =
    \int_0^\lambda\frac{d\lambda'}{\lambda'}
    \left[
    \big(V_{0}^{(\alpha)}(\lambda')\big)^2
    +\big(V_{1}^{(\alpha)}(\lambda')\big)^2
    \right].
    \label{eq:C-from-V-integral}
\end{equation}
This relation holds for arbitrary values of the coupling.
In Section \ref{sec:StrongCoupling}, we will exploit it to derive the
strong-coupling expansion of $\mathcal{Q}^{(\alpha)}$, building on the
strong-coupling behavior of
$V_{0}^{(\alpha)}$ and
$V_{1}^{(\alpha)}$.
\subsection{Exact differential relations for \texorpdfstring{$\widetilde{\mathcal Q}^{(\alpha)}_\ell$}{} and
\texorpdfstring{$\widetilde{V}^{(\alpha)}_\ell$}{}}
\label{sec:Q-from-V}
We begin by observing that, as is manifest from their defining expressions \eqref{eq:Q} and \eqref{eq:Qtilde}, the four
quantities $\widetilde{\mathcal{Q}}_{\ell}^{(\alpha)}$,
and
$\widetilde{V}_{\ell}^{(\alpha)}$, with $\ell=0,1$,  all contain the term
$\textsf D^{(\alpha)}\textsf M\textsf D^{(\alpha)}$. To evaluate this contribution, it is convenient to introduce an auxiliary parameter $\epsilon$ and consider a suitable
deformation of the matrix model. Specifically, for a fixed
nonzero twist index $\alpha$, we define
\begin{equation}
    \textsf X_\epsilon
    =\textsf X+\frac{\epsilon}{s_\alpha}\,\textsf M ,
    \label{eq:X-epsilon}
\end{equation}
where $\textsf{X}$ and $\textsf{M}$ are given in \eqref{eq: X matrix} and \eqref{eq:Mnm} respectively. Replacing $\textsf X$ with $\textsf X_\epsilon$ in
\eqref{eq: D} then yields the deformed resolvent
\begin{equation}
    \textsf D_\epsilon^{(\alpha)}
    =\bigl(\mathbf 1-s_\alpha\textsf X-\epsilon\textsf M\bigr)^{-1}.
    \label{eq:De}
\end{equation}
Differentiating the deformed resolvent with respect to $\epsilon$ and setting
$\epsilon=0$ amounts to inserting the matrix $\textsf M$ between two undeformed resolvents, namely
\begin{equation}
    \left.\partial_\epsilon\textsf D_\epsilon^{(\alpha)}
    \right|_{\epsilon=0}
    =\textsf D^{(\alpha)}\textsf M\textsf D^{(\alpha)}.
    \label{eq:deformed-resolvent-response}
\end{equation}

Let us now denote by $ \mathcal Q^{(\alpha)}(\lambda;\epsilon)$ the
planar coefficient of the two-point function of twisted
Wilson loops in the $\epsilon$-deformed matrix model.
Its expression is obtained from
\eqref{eq:two-Wilson-loop-denominator} by replacing
the undeformed resolvent $\textsf D^{(\alpha)}$ with
its deformed counterpart $\textsf D_\epsilon^{(\alpha)}$
given in \eqref{eq:De}. We thus have
\begin{equation}
    \mathcal Q^{(\alpha)}(\lambda;\epsilon)
    =\mathcal Q^{(\alpha)}_0(\lambda;\epsilon)
     +\mathcal Q^{(\alpha)}_1(\lambda;\epsilon),
\end{equation}
where
\begin{subequations}
\begin{align}
    \mathcal Q^{(\alpha)}_0(\lambda;\epsilon)
    &=
    \sum_{q_1,q_2=1}^\infty
    \sqrt{(2q_1)(2q_2)}\,I_{2q_1}(\sqrt\lambda)I_{2q_2}(\sqrt\lambda)\,
    \left(\textsf D_\epsilon^{(\alpha)}\right)_{2q_1,2q_2}, \label{eq: C-eps-even}\\[0.5em]
    \mathcal Q^{(\alpha)}_1(\lambda;\epsilon)
    &=
    \sum_{q_1,q_2=1}^{\infty}
    \sqrt{(2q_1+1)(2q_2+1)}\,I_{2q_1+1}(\sqrt\lambda)I_{2q_2+1}(\sqrt\lambda)\,
    \left(\textsf D_\epsilon^{(\alpha)}\right)_{2q_1+1,2q_2+1}.
    \label{eq: C-eps-odd}
\end{align}
\label{eq: C-eps}
\end{subequations}
The absence of mixed even-odd contributions follows from
the fact that the deformed resolvent
$\textsf D_\epsilon^{(\alpha)}$ preserves parity.
Furthermore, setting $\epsilon=0$ recovers the undeformed
coefficient, $\mathcal Q^{(\alpha)}(\lambda;0)=\mathcal Q^{(\alpha)}(\lambda)$. 
Similarly, by performing the same replacement in \eqref{eq:V-even} and \eqref{eq:V-odd}, we introduce
the corresponding deformed quantities
\begin{subequations}
\begin{align}
    V_{0}^{(\alpha)}(\lambda;\epsilon)
    &=
    \sum_{q_1,q_2=1}^\infty
    \sqrt{(2q_1)(2q_2)}\,I_{2q_1}(\sqrt\lambda)\,
    \left(\textsf D_\epsilon^{(\alpha)}\right)_{2q_1,2q_2}, \label{eq:V-eps-even}\\[0.5em]
    V_{1}^{(\alpha)}(\lambda;\epsilon)
    &=
    \sum_{q_1,q_2=1}^{\infty}
    \sqrt{(2q_1+1)(2q_2+1)}\,I_{2q_1+1}(\sqrt\lambda)\,
    \left(\textsf D_\epsilon^{(\alpha)}\right)_{2q_1+1,2q_2+1}.
    \label{eq:V-eps-odd}
\end{align}
\label{eq:V-eps}
\end{subequations}
It is worth noting that the identity \eqref{eq:C-V-relation}
continues to hold in the $\epsilon$-deformed matrix model, namely
\begin{align}
    \lambda\partial_\lambda \mathcal Q^{(\alpha)}_\ell(\lambda;\epsilon)
    &=\bigl[V_{\ell}^{(\alpha)}(\lambda;\epsilon)\bigr]^2,
     \quad \quad \quad \ell=0,1\;.
    \label{eq:C-V-deformed-relation}
\end{align}
At fixed $\lambda$, the dependence on $\epsilon$ in
\eqref{eq: C-eps} and \eqref{eq:V-eps}
enters exclusively through the deformed resolvent
$\textsf D_\epsilon^{(\alpha)}$.
Differentiating with respect to $\epsilon$ and evaluating
at $\epsilon=0$, we thus obtain, upon using
\eqref{eq:deformed-resolvent-response},
\begin{equation}
    \left.\partial_\epsilon \mathcal Q_{\ell}^{(\alpha)}(\lambda;\epsilon)\right|_{\epsilon=0}
    = \widetilde{\mathcal Q}_{\ell}^{(\alpha)}(\lambda),
    \qquad\qquad
    \left.\partial_\epsilon V_{\ell}^{(\alpha)}(\lambda;\epsilon)\right|_{\epsilon=0}
    = \widetilde{V}_{\ell}^{(\alpha)}(\lambda)\;.
    \label{eq:Q-source-derivatives}
\end{equation}
where $\ell=0,1$. We now differentiate \eqref{eq:C-V-deformed-relation} with
respect to $\epsilon$ and set $\epsilon=0$. On the left-hand
side, the $\epsilon$ derivative commutes with
$\lambda\partial_\lambda$, so \eqref{eq:Q-source-derivatives}
gives the coupling derivative of $\widetilde{\mathcal Q}^{(\alpha)}$. On the
right-hand side, differentiating the square gives twice the
product of the undeformed $V^{(\alpha)}$ and its
$\epsilon$ derivative. Using \eqref{eq:Q-source-derivatives}
again, we obtain
\begin{align}
    \lambda\partial_\lambda \widetilde{\mathcal Q}_{\ell}^{(\alpha)}(\lambda)
    &=
    2V_{\ell}^{(\alpha)}(\lambda)\,
    \widetilde{ V}_{\ell}^{(\alpha)}(\lambda)\; \quad \quad \ell=0,1.
    \label{eq:Q-Qtilde-V-relation}
\end{align}
To summarize, the relations derived above hold for arbitrary
values of the coupling and allow us to determine
$\mathcal Q^{(\alpha)}$, $\widetilde{\mathcal{Q}}_{\ell}^{(\alpha)}$ and
$\widetilde{ V}_{\ell}^{(\alpha)}$, with $\ell=0,1$, 
from the knowledge of the deformed quantities
$V_{0}^{(\alpha)}(\lambda;\epsilon)$ and
$V_{1}^{(\alpha)}(\lambda;\epsilon)$. In the next Section, we will exploit these relations to
investigate the strong-coupling behaviour of these quantities.
\section{Strong-coupling analysis}
\label{sec:StrongCoupling}
In this section, we investigate the strong-coupling behavior
of the integrated correlators \eqref{eq: integrated correlator} involving twisted Wilson loops.
Our starting point is the derivation of a differential equation
for the function $V_\ell^{(\alpha)}(L;\epsilon)$, valid for
arbitrary values of the coupling, which we then solve
asymptotically in the regime $L\gg 1$.
Making use of the relations established in the previous section,
we exploit this solution to systematically construct the
strong-coupling expansions of the integrated correlators. 

\subsection{\texorpdfstring{Strong-coupling expansion of $V^{(\alpha)}_\ell$}{}}
As argued in the previous section, to determine the strong-coupling expansions of
$\widetilde{ \mathcal Q}_{0}^{(\alpha)}$ and
$\widetilde{\mathcal Q}_{1}^{(\alpha)}$, it suffices to study the
$\epsilon$-deformed functions defined in \eqref{eq:V-eps-even}
and \eqref{eq:V-eps-odd}. For notational convenience, we set $L=\sqrt{\lambda}$ and denote these functions collectively by
$V_\ell^{(\alpha)}$. Our starting point is to establish a relation between  $V_\ell^{(\alpha)}(L;\epsilon)$ and the $\epsilon$-deformed counterpart of the function $Q_0$ introduced in equation $(4.10)$ of \cite{Beccaria:2023kbl}, which we define as
\begin{equation}
Q_{0,\epsilon}^{(\ell)}(u,L,s_\alpha)
    =
    \left\langle u\left|
        (1-s_\alpha K_{\ell,\epsilon})^{-1}    \right|J_{\ell+1}\right\rangle,
    \label{eq:Q0-deformed-definition}
\end{equation}
where $\langle u|J_\ell\rangle=J_\ell(\sqrt u)$. Following \cite{Beccaria:2023kbl}, we define
the operator $K_{\ell,\epsilon}$ through its action on a test function $f$ as 
\begin{equation}
    (K_{\ell,\epsilon}f)(u)
    =
    \int_0^\infty \mathrm dv\,
    \mathcal K_{\ell+1}(u,v)\,
    \chi_\epsilon\!\left(\frac{2\pi\sqrt v}{L}\right)f(v),
    \label{eq:Kell-deformed-action}
\end{equation}
with the deformed symbol
\begin{equation}
    \chi_\epsilon(t)
    =
    -\frac{1}{\sinh^2(t/2)}
    \left(1+\frac{\epsilon\, t^2}{8s_\alpha}\right)\, .
    \label{eq:V-deformed-symbol}
\end{equation}
The Bessel kernel $\mathcal K_{\ell}$ appearing in \eqref{eq:Kell-deformed-action} admits the representation
\begin{equation}
    \mathcal K_\ell(u,v)
    =
    \sum_{n=\ell+1,\ell+3,\ldots}\psi_n(u)\psi_n(v).
    \label{eq:Kell-Bessel-basis}
\end{equation}
in terms of the orthonormal basis $\psi_n$ \cite{Beccaria:2023kbl}, 
\begin{equation}
    \psi_n(u)
    =(-1)^{n(n-1)/2}\sqrt n\,
      \frac{J_n(\sqrt u)}{\sqrt u},
    \qquad n=\ell+2,\,\ell+4,\ldots .
\end{equation}
The function $J_{\ell+1}(\sqrt u)$ can likewise be expanded in the same
basis. Using the Bessel recurrence relation
\begin{align}
\frac{2n}{x}J_n(x)=J_{n-1}(x)+J_{n+1}(x),
\end{align}
after some algebra, one obtains
\begin{equation}
    |J_{\ell+1}\rangle
    =-2\sum_{m=\ell+2,\ell+4,\ldots}
      \sqrt m\,|\psi_m\rangle.
    \label{eq:Jell-Bessel-expansion}
\end{equation}
To determine the action of the resolvent $(1-s_\alpha K_{\ell,\epsilon})^{-1}$ on $|J_{\ell+1}\rangle$, we first consider the action of $K_{\ell,\epsilon}$ on the basis elements $|\psi_m\rangle$.  Inserting the representation \eqref{eq:Kell-Bessel-basis} of the Bessel kernel into \eqref{eq:Kell-deformed-action} with $f=\psi_m$, we recognize the resulting integral as the matrix elements of the $\epsilon$-deformed matrix  $\textsf X_\epsilon$ defined in \eqref{eq:X-epsilon}. We thus obtain 
\begin{equation}
    K_{\ell, \epsilon}|\psi_m\rangle
    =
    \sum_{n=\ell+2,\ell+4,\ldots}
    |\psi_n\rangle\,\textsf (\textsf{X}_{\epsilon})_{n,m}.
    \label{eq: K-deformed-on-psi }
\end{equation}
Thus, expanding the resolvent in \eqref{eq:Q0-deformed-definition} in powers of $K_{\ell,\epsilon}$ and using several times \eqref{eq: K-deformed-on-psi }, we get 
\begin{equation}
    Q_{0,\epsilon}^{(\ell)}(u,L,s_\alpha)
    =
    -2\sum_{n,m=\ell+2,\ell+4,\ldots}
      \psi_n(u)\,
      \bigl(\textsf D_\epsilon^{(\alpha)}\bigr)_{n,m}
      \sqrt m.
    \label{eq:Q0-in-P-basis}
\end{equation}
The connection with $V_\ell^{(\alpha)}(L;\epsilon)$ becomes manifest upon evaluating this expression at $u=-L^2$. Indeed, using the relation
$J_n(\ii L)=\ii^nI_n(L)$, we find
\begin{equation}
    \psi_n(-L^2)
    =-\frac{\ii^{\ell+1}}{L}\sqrt n\,I_n(L),
    \qquad n=\ell+2,\,\ell+4,\,\ldots .
\end{equation}
Substituting this expression into \eqref{eq:Q0-in-P-basis} and comparing the resulting double sums with
\eqref{eq:V-eps-even} and
\eqref{eq:V-eps-odd} we finally obtain the desired relation
\begin{equation}
    Q_{0,\epsilon}^{(\ell)}(-L^2,L,s_\alpha)
    =\frac{2\ii^{\ell+1}}{L}\,V_\ell^{(\alpha)}(L;\epsilon).
    \label{eq:V-deformed-Q0}
\end{equation}

Having established the relation \eqref{eq:V-deformed-Q0},
we now turn to the strong-coupling behavior of
$V_\ell^{(\alpha)}(L;\epsilon)$.
To this end, following the approach of
\cite{Beccaria:2023kbl}, we derive the differential
equation satisfied by the function $Q_{0,\epsilon}^{(\ell)}$, which, in terms of the variable $L$,
takes the form
\begin{equation}
    \left[
        (L\partial_L+2u\partial_u)^2+u-(\ell+1)^2
        +\big[(1-L\partial_L)w_{0,0}^{(\ell)}\big]
    \right]Q_{0,\epsilon}^{(\ell)}(u,L,s_\alpha)=0,
    \label{eq:Q0-differential-equation}
\end{equation}
where we have introduced the coefficient
\begin{equation}
    w_{0,0}^{(\ell)}(L,s_\alpha;\epsilon)
    =
    \left\langle J_{\ell+1}\left|
        s_\alpha K_{\ell,\epsilon}
        \bigl(1-s_\alpha K_{\ell,\epsilon}\bigr)^{-1}
    \right|J_{\ell+1}\right\rangle.
    \label{eq:w00-definition}
\end{equation}
Restricting \eqref{eq:Q0-differential-equation} to $u=-L^2$
and making use of \eqref{eq:V-deformed-Q0}, we obtain the
differential equation governing $V_\ell^{(\alpha)}(L;\epsilon)$, namely
\begin{equation}
    \left[
        \left(L\frac{\mathrm d}{\mathrm dL}-1\right)^2
        -L^2-(\ell+1)^2
        +\big[(1-L\partial_L)w_{0,0}^{(\ell)}\big]
    \right]V_\ell^{(\alpha)}(L;\epsilon)=0,
    \label{eq:V-strong-coupling-ode}
\end{equation}
We are interested in solving this equation in the
strong-coupling regime, $L\gg 1$.
Guided by the leading strong-coupling behaviour of the
undeformed functions established in
\cite{Pini:2023lyo,DeSmet:2025mbc}, we adopt the following
asymptotic ansatz
\begin{equation}
    V_\ell^{(\alpha)}(L;\epsilon)
    \underset{L \to \infty}{\sim}
    \frac{r_\alpha(\epsilon)\text{e}^L\sqrt L}{2\sqrt{2\pi}}\,
    F_\ell(L;\epsilon),
    \label{eq:V-strong-coupling-ansatz}
\end{equation}
where $F_\ell(L;\epsilon)$ admits an asymptotic expansion
in inverse powers of $L$,
\begin{equation}
F_\ell(L;\epsilon)
=\sum_{k=0}^{\infty}\frac{b_k^{(\ell)}(\epsilon)}{L^k},
    \qquad b_0^{(\ell)}(\epsilon)=1\;.
\end{equation}
with the coefficients $b_k^{(\ell)}(\epsilon)$, for $k\geq 1$,
to be determined by solving \eqref{eq:V-strong-coupling-ode}
order by order in the large-$L$ expansion.

Let us first address the overall normalization of the solution,
encoded in the prefactor $r_\alpha(\epsilon)$.
Being independent of $L$, this prefactor drops out of the
differential equation \eqref{eq:V-strong-coupling-ode} and
must therefore be determined separately.
Its dependence on $\epsilon$ is derived in
Appendix \ref{app:deformed-prefactor}, where we obtain
\begin{equation}
 r_\alpha(\epsilon)
    =
    r_\alpha(0)
    \exp\!\left[
        -2\int_0^\infty\frac{\mathrm dt}{t^2+4\pi^2}
        \log\!\left(
            1+\frac{\epsilon t^2}
                    {8[\sinh^2(t/2)+s_\alpha]}
        \right)
    \right],
    \label{eq:V-deformed-prefactor}
\end{equation}
with the undeformed prefactor given by
\begin{equation}
    r_\alpha(0)
    =-\frac{\mathcal I_0(s_\alpha;0)}{2\sqrt{s_\alpha}}
    =\frac{\pi}{\sin(\pi\alpha/M)}
      \frac{\alpha}{M}\left(1-\frac{\alpha}{M}\right).
\end{equation}
Here, $\mathcal I_0(s_\alpha;0)$ is the $n=0$ member of the
family of integrals introduced in \cite{Beccaria:2022kxy} and generalized to the deformed case
as follows,
\begin{equation}
    \mathcal I_n(s_\alpha;\epsilon)
    =\frac{1}{\pi}\int_0^\infty\mathrm dt\,
        t^{1-2n}\partial_t\log [1-s_{\alpha}\chi_\epsilon(t)],
    \label{eq:V-deformed-symbol-integrals}
\end{equation}
and evaluated at $\epsilon=0$. 

Having fixed the overall normalization of the solution,
we now turn to the determination of the coefficients
$b_k^{(\ell)}(\epsilon)$ entering the strong-coupling expansion.
To this end, we recall that the coefficient $w_{0,0}^{(\ell)}$
defined in \eqref{eq:w00-definition} admits the following
large-$L$ expansion \cite{Pini:2023lyo,DeSmet:2025mbc},
\begin{equation}
    w_{0,0}^{(\ell)}(L,s_\alpha;\epsilon)
    \sim
    \frac{L}{\pi}\mathcal I_0(s_\alpha;\epsilon)
    +(2\ell+1)
    +\sum_{j=1}^{\infty}\frac{w_j^{(\ell)}(\epsilon)}{L^j}.
    \label{eq:V-deformed-w00-expansion}
\end{equation}
Upon substituting the ansatz \eqref{eq:V-strong-coupling-ansatz}
into \eqref{eq:V-strong-coupling-ode} and making use of
\eqref{eq:V-deformed-w00-expansion}, the differential equation
for $V_\ell^{(\alpha)}$ reduces to
\begin{equation}
    F_\ell''+2F_\ell'
    +\left[
        \frac{\frac14-\ell^2}{L^2}
        +\sum_{j=1}^{\infty}
         \frac{(j+1)w_j^{(\ell)}(\epsilon)}{L^{j+2}}
    \right]F_\ell=0,
\end{equation}
where primes denote derivatives with respect to $L$ at fixed
$\epsilon$ and $s_\alpha$.
Inserting the inverse-power expansion of $F_\ell$ and matching
the coefficients of $L^{-k-1}$, we obtain the recursion relation
\begin{equation}
    \begin{aligned}
    2k\,b_k^{(\ell)}(\epsilon)
    =
    \left[k(k-1)+\frac14-\ell^2\right]
    b_{k-1}^{(\ell)}(\epsilon)
   +\sum_{j=1}^{k-1}(j+1)w_j^{(\ell)}(\epsilon)
      b_{k-1-j}^{(\ell)}(\epsilon),
    \qquad k\geq1.
    \end{aligned}
    \label{eq:V-strong-coupling-recursion}
\end{equation}
Together with the normalization condition
$b_0^{(\ell)}(\epsilon)=1$, this relation uniquely determines all
the coefficients of the strong-coupling expansion in terms
of the coefficients $w_j^{(\ell)}(\epsilon)$ appearing in \eqref{eq:V-deformed-w00-expansion}.
Although this procedure allows us to construct the
strong-coupling expansion of $V_\ell^{(\alpha)}(L;\epsilon)$
to arbitrary order, for illustrative purposes we restrict
our analysis to terms up to $L^{-3}$.
This requires only the coefficients $w_1^{(\ell)}(\epsilon)$
and $w_2^{(\ell)}(\epsilon)$, which, building on the results
of \cite{Pini:2023lyo}, are given by
\begin{subequations}
\begin{align}
    w_1^{(\ell)}(\epsilon)
    & =
    -\frac{\pi}{2}(2\ell+1)(2\ell-1)
    \mathcal I_1(s_\alpha;\epsilon), \\[0.5em]
    w_2^{(\ell)}(\epsilon)
    &=
    -\pi^2(2\ell+1)(2\ell-1)
    \mathcal I_1(s_\alpha;\epsilon)^2.
\end{align}
\end{subequations}
Substituting these expressions into
\eqref{eq:V-strong-coupling-recursion} and setting $\ell=0$,
we obtain the strong-coupling expansion in the even sector
\begin{equation}
    \begin{aligned}
    V_{0}^{(\alpha)}(L;\epsilon)
    =\frac{r_\alpha(\epsilon)\text{e}^L\sqrt L}{2\sqrt{2\pi}}
    \bigg[&
      1+\frac{1}{8L}
      +\frac{1}{L^2}
       \left(\frac{9}{128}
             +\frac{\pi}{4}\mathcal I_1(s_\alpha;\epsilon)\right)
      \\
      &+\frac{1}{L^3}
       \left(\frac{75}{1024}
             +\frac{9\pi}{32}\mathcal I_1(s_\alpha;\epsilon)
             +\frac{\pi^2}{2}\mathcal I_1(s_\alpha;\epsilon)^2\right)
      +O(L^{-4})
    \bigg].
    \end{aligned}
    \label{eq:Veven-deformed-strong-coupling}
\end{equation}
Similarly, setting $\ell=1$ yields the corresponding expansion
in the odd sector,
\begin{equation}
    \begin{aligned}
    V_{1}^{(\alpha)}(L;\epsilon)
    =\frac{r_\alpha(\epsilon)\text{e}^L\sqrt L}{2\sqrt{2\pi}}
    \bigg[&
      1-\frac{3}{8L}
      -\frac{1}{L^2}
       \left(\frac{15}{128}
             +\frac{3\pi}{4}\mathcal I_1(s_\alpha;\epsilon)\right)
      \\
      &-\frac{1}{L^3}
       \left(\frac{105}{1024}
             +\frac{15\pi}{32}\mathcal I_1(s_\alpha;\epsilon)
             +\frac{3\pi^2}{2}\mathcal I_1(s_\alpha;\epsilon)^2\right)
      +O(L^{-4})
    \bigg].
    \end{aligned}
    \label{eq:Vodd-deformed-strong-coupling}
\end{equation}
As a consistency check, we note that in the undeformed limit, i.e. 
$\epsilon=0$, the above expansions reproduce Eqs.~(4.36)
and (4.38) of \cite{DeSmet:2025mbc}, respectively.

\subsection{Strong-coupling expansions of \texorpdfstring{$\widetilde{\mathcal Q}^{(\alpha)}_\ell$}{} and \texorpdfstring{$\widetilde{ V}^{(\alpha)}_\ell$}{}}
\label{sec:Q-and-Qtilde-strong-coupling}

We are now in a position to determine the strong-coupling
expansions of $\widetilde{\mathcal Q}^{(\alpha)}_\ell$ and $\widetilde{V}^{(\alpha)}_\ell$
from the results derived in the previous subsection,
\eqref{eq:Veven-deformed-strong-coupling} and
\eqref{eq:Vodd-deformed-strong-coupling}. Combining \eqref{eq:Q-source-derivatives} with the
ansatz \eqref{eq:V-strong-coupling-ansatz}, we obtain
\begin{equation}
    \frac{\widetilde{ V}_\ell^{(\alpha)}(L)}
         {V_\ell^{(\alpha)}(L;0)}
    =
    \left.\partial_\epsilon\log V_\ell^{(\alpha)}(L;\epsilon)
    \right|_{\epsilon=0}
    \underset{L\to\infty}{\sim}
    \left.\partial_\epsilon\log r_\alpha(\epsilon)\right|_{\epsilon=0}
    +
    \left.\partial_\epsilon\log F_\ell(L;\epsilon)\right|_{\epsilon=0}.
    \label{eq:Qtilde-linear-response}
\end{equation}
The first contribution, which is common to both sectors,
is obtained by differentiating \eqref{eq:V-deformed-prefactor}
with respect to $\epsilon$ and evaluating the result at
$\epsilon=0$,
\begin{align}
 &\mathcal R_\alpha
    \equiv    \left.\partial_\epsilon\log r_\alpha(\epsilon)\right|_{\epsilon=0}
    = 
    -\frac14\int_0^\infty \mathrm dt\,
    \frac{t^2}
         {(t^2+4\pi^2)[\sinh^2(t/2)+s_\alpha]} \nonumber \\[3mm]
         &=\frac{\pi}{2\sin\!\left(2\pi\frac{\alpha}{M}\right)}\left[
\pi\cot\!\left(\pi\frac{\alpha}{M}\right)
+\frac{1}{1-\frac{\alpha}{M}}
-\frac{M}{\alpha}
-\left(1-2\frac{\alpha}{M}\right)\right].
    \label{eq:prefactor-linear-response}
\end{align}
As for the second contribution in \eqref{eq:Qtilde-linear-response},
we observe that, to the order considered here, the dependence
of $F_\ell(L;\epsilon)$ on the deformation parameter $\epsilon$
is entirely encoded in the integral
$\mathcal I_1(s_\alpha;\epsilon)$.
It therefore suffices to compute the derivative of
$\mathcal I_1(s_\alpha;\epsilon)$ with respect to $\epsilon$
at $\epsilon=0$. For later convenience, we introduce the shorthand notation
$\mathcal I_1\equiv\mathcal I_1(s_\alpha;0)$ and define
\begin{align}
    &\delta\mathcal I_1(s_\alpha)
    \equiv
    \left.\partial_\epsilon\mathcal I_1(s_\alpha;\epsilon)
    \right|_{\epsilon=0}=   
    \frac{1}{8\pi}\int_0^\infty
    \frac{\mathrm dt}{\sinh^2(t/2)+s_\alpha}  =\frac{1-2\frac{\alpha}{M}}
           {4\sin\!\left(2\pi\frac{\alpha}{M}\right)}.
    \label{eq:deltaI1}
\end{align}
We observe that for even $M$ and $\alpha=M/2$, the  expressions in \eqref{eq:prefactor-linear-response} and \eqref{eq:deltaI1} exhibit removable singularities. Taking the corresponding limits, we obtain
\begin{equation}
    \mathcal R_{M/2}=\frac{\pi^2-10}{4}\,,
    \qquad
    \delta\mathcal I_1(1)=\frac{1}{4\pi}\,.
\end{equation}
These values are relevant, in particular, for the $\mathbb{Z}_2$ quiver gauge theory considered in \cite{DeLillo:2025eqg}.

Multiplying \eqref{eq:Qtilde-linear-response} by
$V_\ell^{(\alpha)}(L;0)$ and using the strong-coupling
expansion \eqref{eq:Veven-deformed-strong-coupling}
for $\ell=0$, we obtain
\begin{equation}
\begin{aligned}
    \widetilde{V}_{0}^{(\alpha)}(L)
\underset{L \to \infty}{\sim}&\frac{r_\alpha(0)\,\mathrm e^L\sqrt L}{2\sqrt{2\pi}}
    \Bigg\{
        \mathcal R_\alpha+\frac{\mathcal R_\alpha}{8L}
   +\frac{1}{L^2}
    \left[
        \left(\frac{9}{128}+\frac{\pi}{4}\mathcal I_1\right)
        \mathcal R_\alpha
        +\frac{\pi}{4}\delta\mathcal I_1(s_\alpha)
    \right]
    \\[3mm]
    &+\frac{1}{L^3}
    \left[
        \left(\frac{75}{1024}+\frac{9\pi}{32}\mathcal I_1
              +\frac{\pi^2}{2}\mathcal I_1^2\right)\mathcal R_\alpha
        +\left(\frac{9\pi}{32}+\pi^2\mathcal I_1\right)
        \delta\mathcal I_1(s_\alpha)
    \right]
    +O(L^{-4})
    \Bigg\}.
\end{aligned}
\label{eq:Qtilde-even-strong-coupling}
\end{equation}
Similarly, setting $\ell=1$ and using
\eqref{eq:Vodd-deformed-strong-coupling}, we obtain
\begin{equation}
\begin{aligned}
    \widetilde{V}_{1}^{(\alpha)}(L)\underset{L \to \infty}{\sim}&\frac{r_\alpha(0)\,\mathrm e^L\sqrt L}{2\sqrt{2\pi}}
    \Bigg\{
        \mathcal R_\alpha-\frac{3\mathcal R_\alpha}{8L}
    -\frac{1}{L^2}
    \left[
        \left(\frac{15}{128}+\frac{3\pi}{4}\mathcal I_1\right)
        \mathcal R_\alpha
        +\frac{3\pi}{4}\delta\mathcal I_1(s_\alpha)
    \right]
    \\[3mm]
    &-\frac{1}{L^3}
    \left[
        \left(\frac{105}{1024}+\frac{15\pi}{32}\mathcal I_1
              +\frac{3\pi^2}{2}\mathcal I_1^2\right)\mathcal R_\alpha
        +\left(\frac{15\pi}{32}+3\pi^2\mathcal I_1\right)
        \delta\mathcal I_1(s_\alpha)
    \right]
    +O(L^{-4})
    \Bigg\}.
\end{aligned}
\label{eq:Qtilde-odd-strong-coupling}
\end{equation}

We now turn to $\widetilde{\mathcal{Q}}_\ell^{(\alpha)}$, whose strong-coupling
expansion can be obtained from the differential relation
\eqref{eq:Q-Qtilde-V-relation}.
Using $\lambda\partial_\lambda=(L/2)\partial_L$,
we rewrite this relation as
\begin{equation}
    \frac{\mathrm d}{\mathrm dL}\widetilde{\mathcal Q}_\ell^{(\alpha)}(L)
    =
    \frac{4}{L}\,
    V_\ell^{(\alpha)}(L;0)\,
    \widetilde{ V}_\ell^{(\alpha)}(L).
\end{equation}
Substituting the strong-coupling expansions of
$V_\ell^{(\alpha)}(L;0)$ and $\widetilde{ V}_\ell^{(\alpha)}(L)$
into the right-hand side, we obtain an expansion in inverse
powers of $L$ with an overall factor of $\mathrm{e}^{2L}$.
Integrating
we obtain the following expansion in the even sector\footnote{ It's important to observe that, although the strong-coupling expansion of the integrand 
is only asymptotic, its term-by-term integration is justified by 
the exponential growth of the functions $V_\ell^{(\alpha)}$ and $\widetilde{V}^{(\alpha)}_{\ell}$. 
Indeed, for large $L=\sqrt{\lambda}$, the integral is dominated 
by the region close to its upper endpoint, where the 
strong-coupling expansion is valid. The contribution from 
the finite-coupling region is exponentially suppressed relative 
to the leading behaviour and thus does not affect any order 
in the inverse-$L$ expansion. This procedure can be understood 
as an application of Laplace's method.}
\begin{equation}
\begin{aligned}
    \widetilde{\mathcal Q}_{0}^{(\alpha)}(L)
    \underset{L \to \infty}{\sim}&\frac{r_\alpha(0)^2\,\mathrm e^{2L}}{4\pi}
    \Bigg\{
        \mathcal R_\alpha+\frac{\mathcal R_\alpha}{4L}
    +\frac{1}{L^2}
    \left[
        \left(\frac{9}{32}+\frac{\pi}{2}\mathcal I_1\right)
        \mathcal R_\alpha
        +\frac{\pi}{4}\delta\mathcal I_1(s_\alpha)
    \right]
    \\[3mm]
    &+\frac{1}{L^3}
    \left[
        \left(\frac{57}{128}+\frac{9\pi}{8}\mathcal I_1
              +\pi^2\mathcal I_1^2\right)\mathcal R_\alpha
    \right.
    \left.
        +\left(\frac{9\pi}{16}+\pi^2\mathcal I_1\right)
        \delta\mathcal I_1(s_\alpha)
    \right]
    +O(L^{-4})
    \Bigg\}.
\end{aligned}
\label{eq:Q-even-strong-coupling}
\end{equation}
The analogous calculation in the odd sector yields
\begin{align}
\widetilde{\mathcal Q}_{1}^{(\alpha)}(L)
    \underset{L \to \infty}{\sim}&\frac{r_\alpha(0)^2\,\mathrm e^{2L}}{4\pi}
    \Bigg\{
        \mathcal R_\alpha-\frac{3\mathcal R_\alpha}{4L}
    -\frac{1}{L^2}
    \left[
        \left(\frac{15}{32}+\frac{3\pi}{2}\mathcal I_1\right)
        \mathcal R_\alpha
        +\frac{3\pi}{4}\delta\mathcal I_1(s_\alpha)
    \right] \nonumber
    \\[3mm]
    &-\frac{1}{L^3}
    \left[
        \left(\frac{75}{128}+\frac{15\pi}{8}\mathcal I_1
              +3\pi^2\mathcal I_1^2\right)\mathcal R_\alpha
    \right.\left.
        +\left(\frac{15\pi}{16}+3\pi^2\mathcal I_1\right)
        \delta\mathcal I_1(s_\alpha)
    \right]
    +O(L^{-4})
    \Bigg\}.
    \label{eq:Q-odd-strong-coupling}
\end{align}
\subsection{Strong-coupling expansions of integrated correlators}
We finally turn to the strong-coupling expansion of the
planar contributions to the integrated correlators derived
in Section~\ref{sec:Cplanar}.
We begin with the simplest case, namely
$\mathscr C_\alpha^{(2)}$, whose planar contribution is
given in \eqref{eq:I2-result}.
To determine its strong-coupling expansion, we still need
the large-$L$ expansion of two-point function of twisted Wilson loops $\mathcal Q^{(\alpha)}$
appearing in the denominator.
We recall that its leading strong-coupling behaviour was
obtained in \cite{Pini:2023lyo}, while subleading corrections
were subsequently determined in \cite{DeSmet:2025mbc}.
Here we recover these results by exploiting
\eqref{eq:C-from-V-integral}.
We emphasize that the approach developed in the present work
provides a systematic way of extending the strong-coupling
expansion of $\mathcal Q^{(\alpha)}$ to arbitrary order.

Substituting the strong-coupling expansions
\eqref{eq:Veven-deformed-strong-coupling} and
\eqref{eq:Vodd-deformed-strong-coupling} at $\epsilon=0$
into \eqref{eq:C-from-V-integral} and performing the
integration, we obtain
\begin{equation}
\begin{aligned}
        \mathcal Q^{(\alpha)}\underset{L \to \infty}{\sim}
\frac{r_\alpha(0)^2\,\mathrm e^{2L}}{4\pi}
    \bigg[
        1-\frac{1}{4L}
        &-\frac{1}{L^2}
        \left(\frac{3}{32}+\frac{\pi}{2}\mathcal I_1\right)
        \\
        &-\frac{1}{L^3}
        \left(\frac{9}{128}+\frac{3\pi}{8}\mathcal I_1
              +\pi^2\mathcal I_1^2\right)
        +O(L^{-4})
    \bigg],
\end{aligned}
\label{eq:C-alpha-strong-coupling}
\end{equation}
where, as before, $\mathcal I_1=\mathcal I_1(s_\alpha;0)$. The remaining ingredient is the strong-coupling expansion
of $\textsf M_{1,1}$, which can be obtained by following
the method developed in Appendix~B of \cite{DeLillo:2025hal}.
Combining this expansion with
\eqref{eq:Q-even-strong-coupling},
\eqref{eq:Q-odd-strong-coupling},\eqref{eq:C-alpha-strong-coupling} and the undeformed
($\epsilon=0$) expansions
\eqref{eq:Veven-deformed-strong-coupling} and
\eqref{eq:Vodd-deformed-strong-coupling},
we finally obtain from \eqref{eq:I2-result}
\begin{equation}
\begin{aligned}
    \mathscr C_\alpha^{(2)}
    \underset{L\to\infty}{\sim}
    \frac{4}{M}\Bigg\{&
        \frac{L}{2}-1
        +2\mathcal R_\alpha\cos\!\left(\frac{2\pi\alpha}{M}\right)
        +\frac{1}{16L}
    \\
    &+\frac{1}{L^2}
    \left[
        \frac{3\zeta_3}{4}-\frac{1}{16}
        +\frac{\pi}{4}\mathcal I_1
        -\frac{\pi}{2}\cos\!\left(\frac{2\pi\alpha}{M}\right)
         \delta\mathcal I_1(s_\alpha)
    \right]
    \\
    &+\frac{1}{L^3}
    \bigg[
        -\frac{13}{256}-\frac{\pi}{8}\mathcal I_1
        +\frac{3\pi^2}{4}\mathcal I_1^2
        -\cos\!\left(\frac{2\pi\alpha}{M}\right)
         \left(\frac{\pi}{2}+2\pi^2\mathcal I_1\right)
         \delta\mathcal I_1(s_\alpha)
    \bigg]
    +O(L^{-4})
    \Bigg\}.
\end{aligned}
\label{eq:C2-strong-coupling}
\end{equation}
where $\delta\mathcal I_1(s_\alpha)$ is defined in
\eqref{eq:deltaI1}. As a check we observe that,
in the particular case $M=2$ and $\alpha=1$, our expansion
reproduces the result of \cite{DeLillo:2025eqg}
and extends it to higher orders in $1/L$.

We now turn to the integrated correlator involving three
twisted Wilson loops, $\mathscr C_{\alpha,\beta}^{(3)}$,
whose planar contribution is given in \eqref{eq:I3-result}.
Proceeding along the same lines as in the previous case,
and making use of the undeformed ($\epsilon=0$) expansions
\eqref{eq:Veven-deformed-strong-coupling} and
\eqref{eq:Vodd-deformed-strong-coupling}, together with
\eqref{eq:Qtilde-even-strong-coupling} and
\eqref{eq:Qtilde-odd-strong-coupling}, we obtain
\begin{equation}
\begin{aligned}
    \mathscr C_{\alpha,\beta}^{(3)}
    \underset{L\to\infty}{\sim}
    \frac{4}{M}\Bigg\{&
        \frac{3L}{4}-\frac{11}{8}
        +\sum_{\mathrm{cyc}(\alpha,\beta,\gamma)}
          \cos\!\left(\frac{2\pi\alpha}{M}\right)\mathcal R_\alpha
        +\frac{3}{32L}
    \\
    &+\frac{1}{L^2}\bigg[
        \frac{9\zeta_3}{8}-\frac{9}{64}
        +\frac{\pi}{8}\sum_{\mathrm{cyc}(\alpha,\beta,\gamma)}
        \left(
            \mathcal I_1(s_\alpha;0)
            -2\cos\!\left(\frac{2\pi\alpha}{M}\right)
                \delta\mathcal I_1(s_\alpha)
        \right)
    \bigg]
    \\
    &+\frac{1}{L^3}\bigg[
        -\frac{33}{512}-\frac{3\zeta_3}{8}
        +\sum_{\mathrm{cyc}(\alpha,\beta,\gamma)}
        \bigg(
            -\frac{5\pi}{32}\mathcal I_1(s_\alpha;0)
            +\frac{3\pi^2}{8}\mathcal I_1(s_\alpha;0)^2
    \\
    &\hspace{26mm}
            -\cos\!\left(\frac{2\pi\alpha}{M}\right)
             \left(\frac{\pi}{8}+\pi^2\mathcal I_1(s_\alpha;0)\right)
             \delta\mathcal I_1(s_\alpha)
        \bigg)
    \bigg]
    +O(L^{-4})
    \Bigg\},
\end{aligned}
\label{eq:C3-strong-coupling}
\end{equation}
where $\gamma\equiv-\alpha-\beta\pmod M$ and the cyclic
sum is defined in \eqref{eq:cycle-sum}.

We finally observe that combining the strong-coupling expansions derived above with those of the ordinary two- and three-point functions of twisted Wilson loops, we can systematically determine the asymptotic expansions of integrated correlators involving an arbitrary number of coincident twisted Wilson lines by means of 
\eqref{eq:even-integrated-result} and
\eqref{eq:odd-integrated-result}, depending on the parity of the number of Wilson lines.
\section{Conclusions}
\label{sec:conclusions}
In this work, we have investigated integrated correlators of two moment map operators in the presence of an arbitrary number of coincident twisted half-BPS Wilson lines in four-dimensional $\mathcal{N}=2$ $\mathbb{Z}_M$ quiver gauge theories at the orbifold point. Exploiting supersymmetric localization, we have derived exact expressions for their planar contribution, valid for arbitrary values of the 't Hooft coupling. For configurations of twist charges for which the leading Wick factorization of the Wilson-loop expectation value is non-vanishing, these expressions exhibit a remarkably simple structure. Specifically, integrated correlators involving an even number of twisted Wilson lines reduce to weighted sums of two-line integrated correlators $\mathscr{C}^{(2)}_\alpha$, as shown in \eqref{eq:even-integrated-result}, whereas those involving an odd number of twisted Wilson lines require, in addition, the three-line integrated correlators $\mathscr{C}^{(3)}_{\alpha,\beta}$, as shown in \eqref{eq:odd-integrated-result}. The corresponding weights are determined by ordinary two-point functions in the even case and by both two- and three-point functions in the odd case, all of which were previously computed in \cite{Pini:2023lyo}. Thus, the only integrated correlators that need to be computed independently are those involving two and three Wilson lines.

A central result of this work is the development of a systematic analytical framework for determining the strong-coupling expansions of these fundamental building blocks. By introducing an auxiliary deformation of the $\mathsf{X}$-matrix \eqref{eq: X matrix}, we have established a set of exact differential relations that express all the twist-dependent quantities entering the two- and three-line integrated correlators in terms of the functions $V_\ell^{(\alpha)}(L;\epsilon)$ defined in \eqref{eq:V-eps}. By relating these functions to a suitably deformed version of the auxiliary function  $Q_0$ introduced in \cite{Beccaria:2023kbl}, we have derived a differential equation that, once the overall normalization is fixed, determines their asymptotic coefficients recursively. Together with the exact differential relations, this construction gives access to the strong-coupling expansions of the integrated correlators to arbitrary order in inverse powers of $\sqrt{\lambda}$, thereby extending the scope of the analytical techniques developed in the context of Fredholm determinants. As a by-product, our analysis also provides a systematic way of extending the leading-order strong-coupling results for correlators of coincident Wilson loops obtained in \cite{Pini:2023lyo}, as well as an analytical derivation of the subleading coefficients previously extracted from numerical fits in \cite{DeSmet:2025mbc}. Moreover, for $M=2$, our results for the two-line integrated correlator reproduce and extend those of \cite{DeLillo:2025eqg}, where the first few orders of the strong-coupling expansion were obtained by combining analytical and numerical methods.

Although our analysis has focused on integrated correlators involving exclusively twisted Wilson lines, it is natural to ask how the above results extend to configurations involving untwisted Wilson lines as well. The analysis of the $\mathbb{Z}_2$ quiver gauge theory in \cite{DeLillo:2025eqg} suggests that these configurations can be addressed without introducing new computational techniques. In particular, we expect the additive structure of the mixed integrated correlators observed in the $\mathbb{Z}_2$ theory to persist for arbitrary $M$. The planar integrated correlator involving a single untwisted Wilson line can be obtained directly by extending the $\mathbb{Z}_2$ result. Taking into account the $M$-dependent normalization of both the untwisted component of $\mathcal{M}_I^{(1)}$ and the Wilson loop $W_0$, one obtains an overall factor of $2/M$ relative to the $\mathbb{Z}_2$ result, namely
\begin{equation}
    \mathscr C^{(1)}_0(\lambda)
    \simeq
    \frac{2}{M}\,
    \frac{\sqrt{\lambda}}{I_1(\sqrt{\lambda})}
    \sum_{q=1}^{\infty}
    \sqrt{2q}\,\mathsf M_{0,2q}\,I_{2q}(\sqrt{\lambda}).
\end{equation}
Following \cite{DeLillo:2025eqg}, we therefore expect the planar integrated correlator involving $n_1$ untwisted Wilson lines and $n_2$ twisted Wilson lines with charges $\alpha_1,\ldots,\alpha_{n_2}$ to take the form
\begin{equation}
    \mathscr C^{(n_1+n_2)}_{
        \underbrace{\scriptstyle 0,\ldots,0}_{n_1},\,
        \alpha_1,\ldots,\alpha_{n_2-1}}(\lambda)
    \simeq
    n_1\,\mathscr C^{(1)}_0(\lambda)
    +
    \mathscr C^{(n_2)}_{\alpha_1,\ldots,\alpha_{n_2-1}}(\lambda),
\end{equation}
where $\alpha_{n_2} = -\sum_{j=1}^{n_2-1}\alpha_j$ modulo $M$. The twisted contribution on the right-hand side is given by \eqref{eq:even-integrated-result} or \eqref{eq:odd-integrated-result}, depending on the parity of $n_2$. In the purely untwisted case, the same additive structure would simply yield $n_1\mathscr{C}^{(1)}_0(\lambda)$.

From a holographic perspective, the strong-coupling expansions derived in this work provide predictions for future string-theory calculations. In $\mathcal{N}=4$ SYM, the integrated correlator in the presence of a single Wilson line has been related to the scattering of closed-string modes off a fundamental string ending on the Wilson-loop contour \cite{Pufu:2023vwo}. Following the discussion of the $\mathbb{Z}_2$ quiver in \cite{DeLillo:2025eqg}, it would be interesting to investigate an analogous interpretation for coincident Wilson lines in the $\mathbb{Z}_M$ theory, whose holographic dual is type IIB string theory on $\mathrm{AdS}_5\times S^5/\mathbb{Z}_M$. In particular, the presence of $M-1$ twisted sectors associated with the collapsed two-cycles of the orbifold enriches the spectrum of closed-string modes and their possible couplings to the string worldsheet. In this context, a particularly interesting aspect is the possible role of the coupling to the NS–NS two-form suggested in \cite{DeLillo:2025eqg}. Identifying the closed-string modes associated with the moment map insertions and determining their couplings to the string worldsheet would constitute an important step towards a holographic understanding of our results.

Another interesting direction concerns the asymptotic structure of the strong-coupling expansions themselves. The recursive construction developed in this work provides access to their coefficients to arbitrary order, thus paving the way for a systematic investigation of their large-order behaviour. In particular, a resurgence analysis along the lines of \cite{DeLillo:2026gyy,Bajnok:2024ymr} could shed light on how the perturbative strong-coupling expansions encode exponentially suppressed contributions and on the dependence of these contributions on the twist charges.

Beyond the specific integrated correlators investigated in this work, an interesting question is to what extent the analytical framework developed here can be adapted to other observables in $\mathcal{N}=2$ SCFTs whose strong-coupling expansions are not directly accessible through the available results on Fredholm determinants. A natural candidate is provided by the correlator of a twisted Wilson loop with a twisted chiral primary operator in the $\mathbb{Z}_M$ quiver theory, already identified as an interesting observable in \cite{Pini:2023lyo}. Extending the strong-coupling analysis performed for the $\mathcal{N}=2$ $\mathbf{E}$ theory in \cite{Pini:2023svd} to this more general setting would provide a further test of the versatility of our approach. 

Finally, a natural extension of our analysis would be to go beyond the planar limit. This would require both subleading corrections to the correlation functions of the $\mathcal{P}$ operators considered here and the determination of higher connected correlators. A first step in this direction is provided by the result derived in Appendix \ref{app:four-point}, where we have obtained the leading large-$N$ contribution to the connected four-point function for arbitrary twist charges. Interestingly, this contribution admits a simple decomposition into a dressed connected Gaussian four-point function and three exchange channels, each constructed from two Gaussian three-point functions. Besides playing a crucial role in the derivation of our planar results, this expression may provide a useful starting point for a systematic investigation of higher connected correlators and non-planar corrections in $\mathbb{Z}_M$ quiver gauge theories.

\vskip 1cm
\noindent {\large {\bf Acknowledgments}}
\vskip 0.2cm
We thank Marco Bill\`o, Marialuisa Frau, Francesco Galvagno,
Alberto Lerda and Paolo Vallarino for many fruitful discussions. Moreover,
we are particularly grateful to Marialuisa Frau for her careful reading of the manuscript and her comments on the draft.
This research is partially supported by the INFN project ST\&FI ``String Theory \& Fundamental Interactions''.

The authors acknowledge the use of AI-assisted tools as supplementary support
in the course of this research and in the preparation
of the manuscript. All scientific results have been
independently checked by the authors, who take full
responsibility for the content of this work.
\vskip 1cm

\appendix
\section{\texorpdfstring{The planar connected four-point function of $\mathcal{P}$ operators}{} }
\label{app:four-point}
In this appendix, we derive the connected four-point
function of $\mathcal P_{\alpha,k}$ operators in the
interacting matrix model at the planar level, for
arbitrary twist indices. We identify the two classes
of contributions that survive at leading order in
the large-$N$ expansion and resum the corresponding
interaction insertions in terms of the resolvents
$\textsf D^{(\alpha)}$, given in \eqref{eq: D}.
We then specialize this result to the case in which
one of the four operators is untwisted and has an even
mode index, namely $\mathcal P_{0,2k}$.
For this configuration, we derive the reduction formula
\eqref{eq:P-four-point-k-reduction}, which enters the
computation of the integrated correlator
$\mathscr C^{(3)}_{\alpha,\beta}$ in
Section~\ref{sec:Cplanar}.

Following \cite{Billo:2022fnb}, we begin by expressing the four-point function
in the interacting matrix model in terms of Gaussian expectation
values, namely
\begin{equation}
    \left\langle
        \prod_{i=1}^{4}\mathcal P_{\alpha_i,k_i}
    \right\rangle
    =
    \frac{
        \left\langle
            \left(\prod\limits_{i=1}^{4}\mathcal P_{\alpha_i,k_i}\right)
            \mathrm e^{-S_{0}}
        \right\rangle_0
    }{
        \left\langle \mathrm e^{-S_{0}}\right\rangle_0
    },
    \label{eq:P-four-point-interaction}
\end{equation}
where $S_{0}$ is given in \eqref{eq:S0 P basis} and is quadratic in the $\mathcal P$ operators. Upon expanding the
ratio in powers of $S_0$, the term with $n$ interaction insertions in the numerator involves
a Gaussian $(4+2n)$-point function among $\mathcal P$ operators, while the
denominator cancels all contributions in which the insertions of $S_0$   contract entirely within themselves
and are disconnected from all four external $\mathcal P$ operators. 

To identify the leading contributions in the large $N$-expansion, we decompose the
Gaussian $(4+2n)$-point function into a sum of products of connected Gaussian
correlators exploiting Wick's rule. Consider a term consisting of $v$ such correlators. Each connected correlator contains $n_a$ $\mathcal{P}$ operators, with $a=1,...,v$ and $\sum_{a=1}^v n_a= 4+2n$. Since a connected Gaussian
correlator of $n_a$ $\mathcal{P}$ operators scales as $N^{2-n_a}$ \cite{Billo:2024ftq} \footnote{We observe that, although the analysis of \cite{Billo:2024ftq}
was performed for the $\mathcal{N}=2$ $\mathbf E$ theory, the argument
carries over to the $\mathcal{N}=2 $ quiver gauge theory considered here, since
the interaction actions of both theories have the same
bilinear structure, schematically of the form
$\mathcal P X\mathcal P$.}, each term in the decomposition scales as
\begin{equation}
N^{\sum\limits_{a=1}^{v}(2-n_a)}=N^{2v-4-2n}.
    \label{eq:N}
\end{equation}
This counting applies to the full four-point function. Since
the one-point functions of the $\mathcal P$ operators vanish,
the connected four-point function is obtained by subtracting
the three products of interacting two-point functions,
\begin{align}
    \left\langle \prod_{i=1}^{4}
        \mathcal P_{\alpha_i,k_i}\right\rangle_c
    ={}
    \left\langle \prod_{i=1}^{4}
        \mathcal P_{\alpha_i,k_i}\right\rangle&
   -
    \left\langle \mathcal P_{\alpha_1,k_1}
                 \mathcal P_{\alpha_2,k_2}\right\rangle
    \left\langle \mathcal P_{\alpha_3,k_3}
                 \mathcal P_{\alpha_4,k_4}\right\rangle
 -
    \left\langle \mathcal P_{\alpha_1,k_1}
                 \mathcal P_{\alpha_3,k_3}\right\rangle
    \left\langle \mathcal P_{\alpha_2,k_2}
                 \mathcal P_{\alpha_4,k_4}\right\rangle
    \nonumber\\[3mm]
    &-
    \left\langle \mathcal P_{\alpha_1,k_1}
                 \mathcal P_{\alpha_4,k_4}\right\rangle
    \left\langle \mathcal P_{\alpha_2,k_2}
                 \mathcal P_{\alpha_3,k_3}\right\rangle,
    \label{eq:P-four-point-connected-subtraction}
\end{align}
where the two-point functions on the right-hand side must be also
expanded in powers of $S_0$ as in \eqref{eq:P-four-point-interaction}.

We now determine which products of Gaussian correlators survive this subtraction and contribute at the leading order in $N$. To this end, consider a term in the decomposition of the
Gaussian $(4+2n)$-point function consisting of a product
of $v$ connected Gaussian correlators. Since each insertion
of $S_0$ contains two $\mathcal P$ operators, it connects two such correlators whenever
the two operators belong to different correlators. These connections can also be indirect: for example,
if one insertion connects the first Gaussian correlator
to the second and another connects the second to the
third, all three correlators belong to the same connected
group.
The denominator in \eqref{eq:P-four-point-interaction}
cancels all groups containing no external operators,
while the subtractions in
\eqref{eq:P-four-point-connected-subtraction} remove the
contributions in which the four external operators are
distributed between two disconnected groups, each containing
two external operators. Since the interacting one-point
functions vanish, the surviving contributions are those
in which all $v$ Gaussian correlators form a single
connected group containing the four external operators
$\mathcal P_{\alpha_i,k_i}$. This connectivity requirement imposes an upper bound on
$v$ at a given order $n$ in $S_0$. Starting from $v$
separate Gaussian correlators, each interaction insertion
can merge at most two previously disconnected groups,
reducing their number by at most one. At least $v-1$
insertions are therefore needed to form a single connected
group. Since at order $n$ there are precisely $n$ interaction
insertions, we must have
\begin{equation}
    n\geq v-1
    \qquad\Longleftrightarrow\qquad
    v\leq n+1.
\end{equation}
At fixed $n$, the exponent in \eqref{eq:N} increases with
$v$ and therefore reaches its maximum for $v=n+1$.
The corresponding contributions scale as
\begin{equation}
    N^{2(n+1)-4-2n}=N^{-2},
\end{equation}
and thus determine the leading connected four-point
function in the large-$N$ expansion.

To classify these contributions, we recall that each
Gaussian correlator contains $n_a\geq 2$ operators,
since the Gaussian one-point functions vanish.
For $v=n+1$, the condition on the total number of
$\mathcal P$ operators gives
\begin{equation}
    \sum_{a=1}^{n+1}(n_a-2)
    =4+2n-2(n+1)=2.
\end{equation}
Since all terms in this sum are non-negative integers,
there are only two possibilities: either one $n_a$ is
equal to four and all the others are equal to two, or
two $n_a$'s are equal to three and all the others are
equal to two. The first case thus involves one connected
Gaussian four-point function and $n$ Gaussian two-point
functions, while the second involves two connected
Gaussian three-point functions and $n-1$ Gaussian
two-point functions, and first appears at $n=1$.
In the following, we examine these two cases separately
and resum the corresponding interaction insertions.

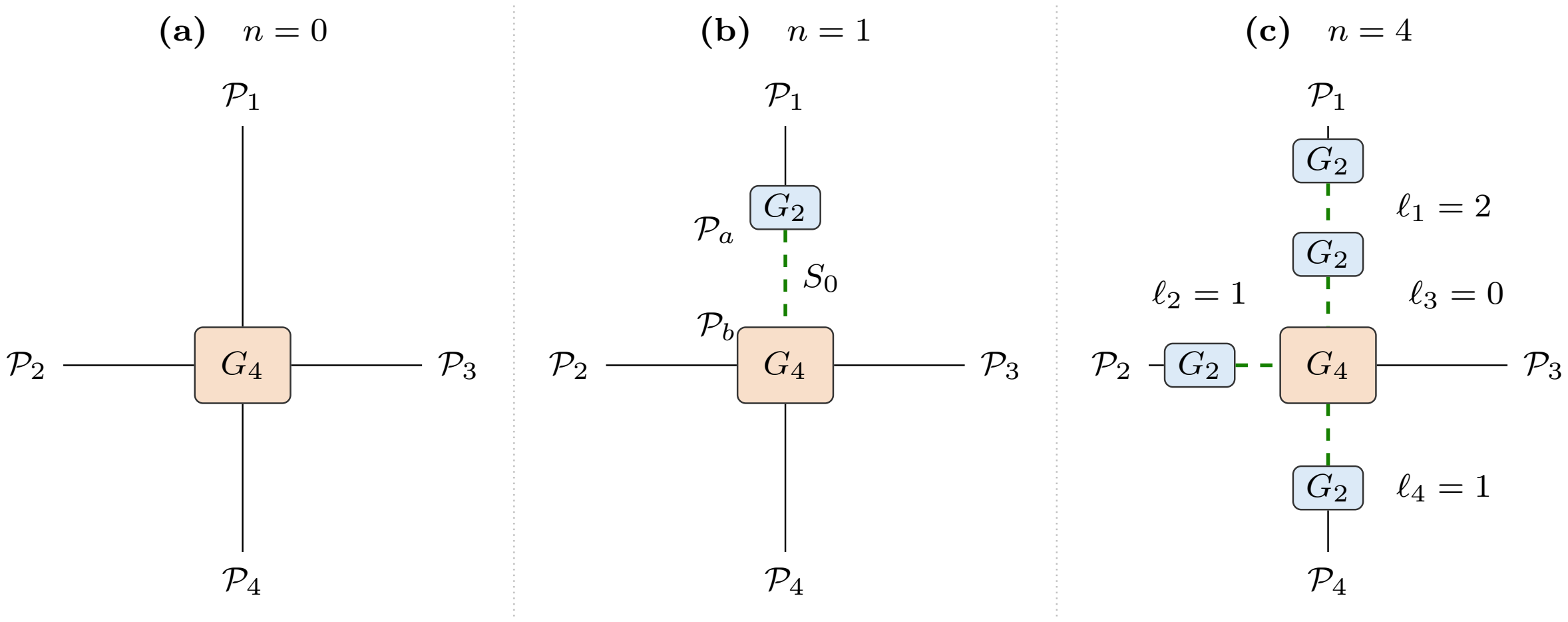
\begin{figure}[t]
    \centering
    \resizebox{\textwidth}{!}{%
        \begingroup
\definecolor{GtwoPastel}{HTML}{DCEAF7}
\definecolor{GfourPastel}{HTML}{F8DFCA}
\definecolor{InteractionGreen}{HTML}{168000}
\begin{tikzpicture}[
    gaussian/.style={draw=black!80,fill=GtwoPastel,rounded corners=2pt,minimum width=0.60cm,minimum height=0.36cm,inner sep=2pt},fourpoint/.style={gaussian,fill=GfourPastel,minimum width=0.82cm,minimum height=0.65cm},interaction/.style={draw=InteractionGreen,dashed,line width=0.9pt},external/.style={thin},every node/.style={font=\scriptsize}]
\begin{scope}[shift={(0,0)}]
\node at (0,2.85) {\textbf{(a)}\quad $n=0$};
\node[fourpoint] (A) at (0,0) {$G_4$};
\node (A1) at (0,2.30) {$\mathcal P_1$};
\node (A2) at (-1.85,0) {$\mathcal P_2$};
\node (A3) at (1.85,0) {$\mathcal P_3$};
\node (A4) at (0,-1.85) {$\mathcal P_4$};
\draw[external] (A1) -- (A.north);
\draw[external] (A2) -- (A.west);
\draw[external] (A3) -- (A.east);
\draw[external] (A4) -- (A.south);
\end{scope}
\begin{scope}[shift={(4.65,0)}]
\node at (0,2.85) {\textbf{(b)}\quad $n=1$};
\node[fourpoint] (B) at (0,0) {$G_4$};
\node[gaussian] (B11) at (0,1.35) {$G_2$};
\node (B1) at (0,2.30) {$\mathcal P_1$};
\node (B2) at (-1.85,0) {$\mathcal P_2$};
\node (B3) at (1.85,0) {$\mathcal P_3$};
\node (B4) at (0,-1.85) {$\mathcal P_4$};
\draw[external] (B1) -- (B11.north);
\draw[interaction] (B11.south) -- node[midway,right] {$S_0$} (B.north);
\node[left=8pt] at (B11.south) {$\mathcal P_a$};
\node[left=8pt] at (B.north) {$\mathcal P_b$};
\draw[external] (B2) -- (B.west);
\draw[external] (B3) -- (B.east);
\draw[external] (B4) -- (B.south);
\end{scope}
\begin{scope}[shift={(9.30,0)}]
\node at (0,2.85) {\textbf{(c)}\quad $n=4$};
\node[fourpoint] (C) at (0,0) {$G_4$};
\node (C1) at (0,2.30) {$\mathcal P_1$};
\node (C2) at (-1.85,0) {$\mathcal P_2$};
\node (C3) at (1.85,0) {$\mathcal P_3$};
\node (C4) at (0,-1.85) {$\mathcal P_4$};
\node[gaussian] (C11) at (0,0.95) {$G_2$};
\node[gaussian] (C12) at (0,1.75) {$G_2$};
\draw[external] (C1) -- (C12.north);
\draw[interaction] (C12.south) -- (C11.north);
\draw[interaction] (C11.south) -- (C.north);
\node[right] at (0.45,1.35) {$\ell_1=2$};
\node[gaussian] (C21) at (-1.10,0) {$G_2$};
\draw[external] (C2) -- (C21.west);
\draw[interaction] (C21.east) -- (C.west);
\node[above] at (-1.10,0.35) {$\ell_2=1$};
\draw[external] (C3) -- (C.east);
\node[above] at (1.10,0.35) {$\ell_3=0$};
\node[gaussian] (C41) at (0,-1.05) {$G_2$};
\draw[external] (C4) -- (C41.south);
\draw[interaction] (C41.north) -- (C.south);
\node[right] at (0.45,-1.05) {$\ell_4=1$};
\end{scope}
\draw[gray!50,densely dotted] (2.325,-2.15) -- (2.325,3.10);
\draw[gray!50,densely dotted] (6.975,-2.15) -- (6.975,3.10);
\end{tikzpicture}
\endgroup%
    }
    \caption{
         Diagrammatic representation of the contributions
        involving one connected Gaussian four-point function
        and $n$ Gaussian two-point functions.
        Blue and orange boxes denote Gaussian two- and
        four-point functions, respectively.
        Green dashed lines represent insertions of $S_0$,
        while black solid lines connect external operators
        to the Gaussian correlators.
        Twist and mode indices are suppressed for simplicity.
        Panels (a) and (b) illustrate contributions at zeroth
        and first order in $S_0$, respectively.
        In panel (b), $\mathcal P_a$ and $\mathcal P_b$ denote
        the two operators belonging to the same insertion
        of $S_0$, which connects the two Gaussian correlators.
        Panel (c) shows a representative higher-order
        contribution with four external chains of lengths
        $(\ell_1,\ell_2,\ell_3,\ell_4)=(2,1,0,1)$.
    }
    \label{fig:four-point-external-chains}
\end{figure}

\paragraph{First contribution}
Let us first consider the terms in the decomposition of the
Gaussian $(4+2n)$-point function that consist of one connected
Gaussian four-point function and $n$ Gaussian two-point
functions. For these terms to contribute to the connected
four-point function in the interacting theory, all $n+1$
Gaussian correlators must be linked through the $n$ insertions
of $S_0$.

The structure of these contributions is illustrated in
Fig.~\ref{fig:four-point-external-chains}.
At zeroth order in $S_0$, the four external operators enter
the connected Gaussian four-point function directly, as
shown in panel (a).
To understand how the interaction modifies this configuration,
consider a single insertion of $S_0$.
In the decomposition of the resulting Gaussian six-point
function, one of the two $\mathcal P$ operators from $S_0$
can enter a Gaussian two-point function together with one
of the external operators, while the other enters the
connected Gaussian four-point function together with the
remaining three external operators.
The insertion of $S_0$ thus connects the two Gaussian
correlators, as shown in panel (b). With further interaction insertions, additional Gaussian
two-point functions can be placed between the external
operators and the Gaussian four-point function.
Since each Gaussian two-point function contains only two
$\mathcal P$ operators, it can connect at most two
interaction insertions.
Moreover, all $n$ insertions of $S_0$ are needed to connect
the $n+1$ Gaussian correlators, so that no insertion can
connect two correlators that are already linked through
other insertions. Consequently, each of the four operators in the connected
Gaussian four-point function is either an external operator
itself or is connected to one through a sequence of
alternating Gaussian two-point functions and interaction
insertions.
The resulting configuration therefore consists of four
external chains, each connecting an external operator
$\mathcal P_{\alpha_i,k_i}$ to an operator
$\mathcal P_{\alpha_i,m_i}$ in the connected Gaussian
four-point function.
A representative configuration is shown in panel (c)
of Fig.~\ref{fig:four-point-external-chains}.

Let us denote by $\ell_i$ the number of insertions of $S_0$
along the $i$-th chain and determine its contribution.
In the absence of interaction insertions ($\ell_i=0$),
the external operator enters the Gaussian four-point
function directly, giving $\delta_{k_i,m_i}$.
With one insertion ($\ell_i=1$), the chain contributes
$s_{\alpha_i}\textsf X_{k_i,m_i}$, while with two insertions
($\ell_i=2$), the Gaussian two-point function connecting
them identifies their intermediate mode indices, yielding
\begin{equation}
    s_{\alpha_i}^{\,2}\sum_{p\geq2}
    \textsf X_{k_i,p}\textsf X_{p,m_i}
    =\bigl[(s_{\alpha_i}\textsf X)^2\bigr]_{k_i,m_i}.
\end{equation}
More generally, a chain with $\ell_i$ interaction insertions
contributes the matrix element
$\bigl[(s_{\alpha_i}\textsf X)^{\ell_i}\bigr]_{k_i,m_i}$.

At a fixed order $n$ in $S_0$, the interaction insertions
can be distributed among the four chains in all possible
ways, subject to the constraint
$\ell_1+\ell_2+\ell_3+\ell_4=n$.
Since all these contributions scale as $N^{-2}$,
irrespective of $n$, the leading large-$N$ result
requires summing over all orders in $S_0$.
This removes the constraint on the total chain length,
as each configuration $(\ell_1,\ldots,\ell_4)$ is
included precisely at order $n=\ell_1+\cdots+\ell_4$.
We can thus reorganize the sums as
\begin{equation}
    \sum_{n=0}^{\infty}
    \sum_{\substack{\ell_1,\ldots,\ell_4\geq 0\\
                    \ell_1+\cdots+\ell_4=n}}
    =
    \prod_{i=1}^{4}\sum_{\ell_i=0}^{\infty}.
\end{equation}
The four chains can therefore be resummed independently,
each yielding the matrix geometric series
\begin{equation}
    \sum_{\ell_i=0}^{\infty}
    \bigl[(s_{\alpha_i}\textsf X)^{\ell_i}\bigr]_{k_i,m_i}
    =\textsf D^{(\alpha_i)}_{k_i,m_i},
\end{equation}
Thus, resumming the interaction insertions to all orders
amounts to dressing each of the four legs of the connected
Gaussian four-point function with the resolvent
$\textsf D^{(\alpha_i)}$ given in \eqref{eq: D}.
Summing over the mode indices $m_i$ at the endpoints of
the four chains, we obtain
\begin{equation}
    \sum_{m_1,\ldots,m_4\geq 2}
    \left[\prod_{i=1}^{4}
        \textsf D^{(\alpha_i)}_{k_i,m_i}\right]
    \left\langle
        \mathcal P_{\alpha_1,m_1}
        \mathcal P_{\alpha_2,m_2}
        \mathcal P_{\alpha_3,m_3}
        \mathcal P_{\alpha_4,m_4}
    \right\rangle_{0,c},
    \label{eq:P-four-point-dressed-gaussian}
\end{equation}
where the connected four-point function in the Gaussian
quiver model can be obtained from the single-node result
of Appendix C of \cite{DeLillo:2025eqg} and reads
\begin{align}
    \left\langle\prod_{i=1}^{4}\mathcal P_{\alpha_i,m_i}
    \right\rangle_{0,c}
    ={}&
    \frac{1}{4MN^2}\left(\prod\limits_{i=1}^{4}\sqrt{m_i}\right)\,
    \delta_{\operatorname{Mod}(\sum_{i=1}^{4}\alpha_i,M),0}\,
    \delta_{\operatorname{Mod}(\sum_{i=1}^{4}m_i,2),0}
    \nonumber\\
    &\times
    \left[
        \sum_{i=1}^{4}(m_i^2-1)
        -6\,\delta_{\sum_{i=1}^{4}\operatorname{Mod}(m_i,2),2}
    \right]
    +O(N^{-4}).
    \label{eq:P-four-point-gaussian}
\end{align}

\begin{figure}[t]
    \centering
    \resizebox{\textwidth}{!}{%
        \begin{tikzpicture}[
    font=\scriptsize,
    gtwo/.style={draw,rounded corners=1pt,fill=GtwoPastel,
        minimum width=0.48cm,minimum height=0.40cm,inner sep=1pt},
    gthree/.style={draw,rounded corners=1pt,fill=GthreePastel,
        minimum width=0.65cm,minimum height=0.60cm,inner sep=1pt},
    interaction/.style={draw=InteractionGreen,dashed,line width=0.9pt},
    external/.style={draw=black,line width=0.5pt}
]
\definecolor{GtwoPastel}{HTML}{DCEAF7}
\definecolor{GthreePastel}{HTML}{F4B6B6}
\definecolor{InteractionGreen}{HTML}{168000}

\node[gthree] (GL) at (-2,0) {$G_3$};
\node[gthree] (GR) at ( 2,0) {$G_3$};

\foreach \i/\side/\height in {1/-1/1.3,2/-1/-1.3,3/1/1.3,4/1/-1.3}{
    \node (P\i) at ({\side*6.2},\height) {$\mathcal P_{\i}$};
    \node[gtwo] (A\i) at ({\side*5.2},\height) {$G_2$};
    \node (dots\i) at ({\side*4.3},\height) {$\cdots$};
    \node[gtwo] (B\i) at ({\side*3.4},\height) {$G_2$};
    \draw[external] (P\i) -- (A\i);
    \draw[interaction] (A\i) -- (dots\i);
    \draw[interaction] (dots\i) -- (B\i);
    \node at ({\side*4.3},{\height*1.45}) {$\ell_{\i}$};
}
\draw[interaction] (B1) -- (GL.north west);
\draw[interaction] (B2) -- (GL.south west);
\draw[interaction] (B3) -- (GR.north east);
\draw[interaction] (B4) -- (GR.south east);

\node[gtwo] (I1) at (-0.9,0) {$G_2$};
\node (Idots) at (0,0) {$\cdots$};
\node[gtwo] (I2) at (0.9,0) {$G_2$};
\draw[interaction] (GL.east) -- (I1.west);
\draw[interaction] (I1.east) -- (Idots.west);
\draw[interaction] (Idots.east) -- (I2.west);
\draw[interaction] (I2.east) -- (GR.west);
\node at (0,0.65) {$\ell$};
\node[below=4pt] at (GL.south east) {$\mathcal P_{\eta,p}$};
\node[below=4pt] at (GR.south west) {$\mathcal P_{-\eta,q}$};
\end{tikzpicture}%
    }
    \caption{
        Diagrammatic representation of the second contribution
        for the partition $(1,2)\,|\,(3,4)$.
        Blue and red boxes denote connected Gaussian two-
        and three-point functions, respectively.
        Green dashed lines represent insertions of $S_0$,
        while black solid lines connect external operators
        to the Gaussian correlators.
        The four external chains have lengths $\ell_i\geq 0$,
        while the internal chain connecting the two Gaussian
        three-point functions has length $\ell\geq 1$
        and endpoints $\mathcal P_{\eta,p}$ and
        $\mathcal P_{-\eta,q}$.
    }
    \label{fig:four-point-internal-chain}
\end{figure}
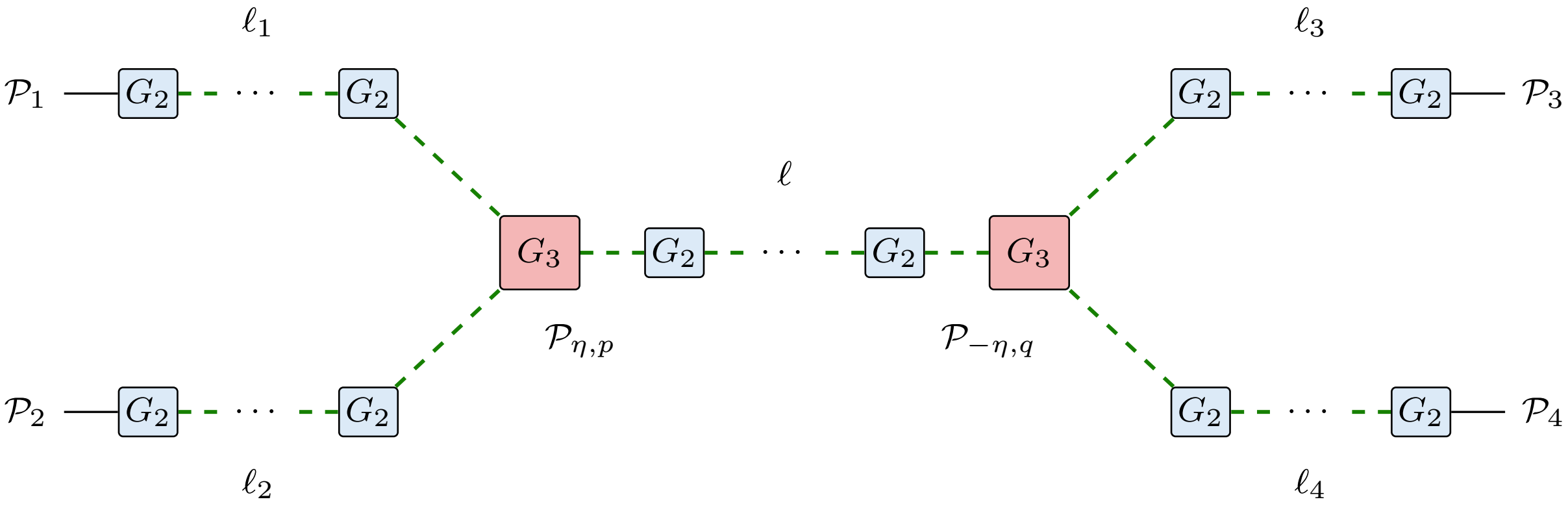

\paragraph{Second contribution}
Let us now consider the terms involving two connected
Gaussian three-point functions and $n-1$ Gaussian
two-point functions.
The interaction insertions are arranged into four external
chains, two attached to each three-point function, and
an internal chain connecting the two three-point functions. We observe that since each Gaussian three-point function is connected to
two external operators, the four external operators must
be partitioned into two pairs.
Up to the interchange of the two three-point functions,
there are three inequivalent partitions:
\begin{equation}
    (1,2)\,|\,(3,4),\qquad
    (1,3)\,|\,(2,4),\qquad
    (1,4)\,|\,(2,3),
\end{equation}
where the numbers label the external operators. Without loss of generality, we focus on the partition
$(1,2)\,|\,(3,4)$, since the other two can be obtained
by permuting the external labels. The corresponding configuration is illustrated in
Fig.~\ref{fig:four-point-internal-chain}.
Denoting by $\ell_i$ and $\ell$ the lengths of the external
and internal chains, respectively, at order $n$ in $S_0$
we have
\begin{equation}
    \ell_1+\ell_2+\ell_3+\ell_4+\ell=n,
    \qquad \ell_i\geq 0,\quad \ell\geq 1,
\end{equation}
where the condition $\ell \geq 1$ is due to the fact that the internal chain requires
at least one interaction insertion to connect the two
Gaussian three-point functions. Moreover, we denote the operators at the endpoints of the internal
chain by $\mathcal P_{\eta,p}$ and $\mathcal P_{-\eta,q}$,
with $\eta = -\alpha_1-\alpha_2\pmod M$ fixed by twist
conservation in the first three-point function. As in the first contribution discussed above, summing over all orders
in $S_0$ allows us to resum the chains independently.
For the internal chain, however, the sum starts at
$\ell=1$, yielding
\begin{equation}
    \sum_{\ell=1}^{\infty}
    \bigl[(s_\eta\textsf X)^\ell\bigr]_{p,q}
    =\bigl(\textsf D^{(\eta)}-\mathbf 1\bigr)_{p,q}.
\end{equation}
Dressing the four external legs with the corresponding
resolvents and summing over the endpoint mode indices,
we obtain
\begin{equation}
\begin{aligned}
    \sum_{\substack{m_1,\ldots,m_4\geq 2\\p,q\geq 2}}
    &\left[\prod_{i=1}^{4}
        \textsf D^{(\alpha_i)}_{k_i,m_i}\right]
    \left\langle
        \mathcal P_{\alpha_1,m_1}
        \mathcal P_{\alpha_2,m_2}
        \mathcal P_{\eta,p}
    \right\rangle_{0,c}
    \bigl(\textsf D^{(\eta)}-\mathbf 1\bigr)_{p,q}
    \\
    &\times
    \left\langle
        \mathcal P_{-\eta,q}
        \mathcal P_{\alpha_3,m_3}
        \mathcal P_{\alpha_4,m_4}
    \right\rangle_{0,c},
\end{aligned}
\label{eq:P-four-point-two-gaussian-triples}
\end{equation}
where the connected Gaussian three-point functions
are given by \cite{Billo:2022fnb}
\begin{equation}
    \left\langle
        \mathcal P_{\alpha_1,m_1}
        \mathcal P_{\alpha_2,m_2}
        \mathcal P_{\alpha_3,m_3}
    \right\rangle_{0,c}
    \simeq
    \frac{\sqrt{m_1m_2m_3}}{\sqrt M\,N}\,
    \delta_{\operatorname{Mod}(\alpha_1+\alpha_2+\alpha_3,M),0}\,
    \delta_{\operatorname{Mod}(m_1+m_2+m_3,2),0}.
    \label{eq:P-three-point-gaussian}
\end{equation}
The parity constraints in the two Gaussian three-point
functions require $m_1+m_2+p$ and $m_3+m_4+q$ to be even.
Since the internal chain preserves parity, $p$ and $q$
have the same parity, implying that the contribution
vanishes unless $\sum_{i=1}^{4}m_i$ is even. The contributions associated with the other two partitions,
$(1,3)\,|\,(2,4)$ and $(1,4)\,|\,(2,3)$, follow from
\eqref{eq:P-four-point-two-gaussian-triples} by permuting
the external labels.
Summing over the three partitions and adding
\eqref{eq:P-four-point-dressed-gaussian}, we finally obtain the
planar term of the connected four-point function for arbitrary
twist indices.
\paragraph{Specialization to an untwisted operator}
Having obtained the leading connected four-point function
for arbitrary twist indices, we now specialize to the
configuration relevant to the computation of the integrated correlator
$\mathscr C^{(3)}_{\alpha,\beta}$ performed in Section \ref{sec:Cplanar}.
To this end, we set $\alpha_4=0$ and $k_4=2k$, with
$k\geq1$, so that the fourth operator is
$\mathcal P_{0,2k}$.
Since $s_0=0$, the corresponding resolvent reduces to
the identity,
\begin{equation}
    \textsf D^{(0)}_{2k,m_4}=\delta_{2k,m_4}.
\end{equation}
The sum over $m_4$ therefore fixes $m_4=2k$ in both
\eqref{eq:P-four-point-dressed-gaussian} and the three
contributions associated with
\eqref{eq:P-four-point-two-gaussian-triples}.
Twist conservation requires
$\alpha_1+\alpha_2+\alpha_3\equiv0\pmod M$,
while, since the resolvents preserve parity and $2k$
is even, the correlator vanishes unless
$k_1+k_2+k_3$ is even.

The explicit expressions of the Gaussian three- and
four-point functions suggest a convenient way of
organizing the dependence on $k$.
Indeed, both classes of contributions contain an overall
factor $\sqrt{2k}$, while their parity constraints are
insensitive to the value of $k$.
It is therefore convenient to express the correlator
with $\mathcal P_{0,2k}$ in terms of the one with
$\mathcal P_{0,2}$, thereby avoiding the need to evaluate
separately all the sums over the mode indices for each
value of $k$. Let us denote by $C_{\mathrm I}(k)$ and $C_{\mathrm{II}}(k)$
the first and second classes of contributions,
respectively, so that
\begin{equation}
    \left\langle
        \mathcal P_{\alpha_1,k_1}
        \mathcal P_{\alpha_2,k_2}
        \mathcal P_{\alpha_3,k_3}
        \mathcal P_{0,2k}
    \right\rangle_c
    \simeq C_{\mathrm I}(k)+C_{\mathrm{II}}(k).
    \label{eq:four-point-two-contributions}
\end{equation}
We examine their dependence on $k$ separately, assuming
throughout that the twist conservation condition
$\alpha_1+\alpha_2+\alpha_3\equiv0\pmod M$ is satisfied.

Let us first consider the second class of contributions.
For simplicity let's focus on the partition $(1,2)\,|\,(3,4)$, the dependence on $k$
in \eqref{eq:P-four-point-two-gaussian-triples} is entirely
contained in the Gaussian three-point function involving
the fourth operator.
Using \eqref{eq:P-three-point-gaussian}, it's easy to see that
\begin{align}
    &\left\langle
        \mathcal P_{-\eta,q}
        \mathcal P_{\alpha_3,m_3}
        \mathcal P_{0,2k}
    \right\rangle_{0,c}
    \nonumber\\
    &\qquad\simeq
    \frac{\sqrt{2k\,q\,m_3}}{\sqrt M\,N}
    \delta_{\operatorname{Mod}(-\eta+\alpha_3,M),0}
    \delta_{\operatorname{Mod}(q+m_3,2),0}
    \nonumber\\
    &\qquad\simeq
    \sqrt{k}
    \left\langle
        \mathcal P_{-\eta,q}
        \mathcal P_{\alpha_3,m_3}
        \mathcal P_{0,2}
    \right\rangle_{0,c},
    \label{eq:three-point-k-reduction}
\end{align}
where we have used the fact that both $2k$ and $2$ are
even and therefore lead to the same parity constraint.
Since all the remaining factors in
\eqref{eq:P-four-point-two-gaussian-triples} are independent
of $k$, the contribution associated with this partition
is simply $\sqrt{k}$ times its value at $k=1$.
The same reasoning applies to the other two partitions,
and hence
\begin{equation}
    C_{\mathrm{II}}(k)
    \simeq \sqrt{k}\,C_{\mathrm{II}}(1).
    \label{eq:second-contribution-k-reduction}
\end{equation}
Thus, the second class of contributions is entirely
accounted for by its value at $k=1$, multiplied by
$\sqrt{k}$, and does not generate any additional term.

Let us now turn to the first class of contributions.
Setting $m_4=2k$ in \eqref{eq:P-four-point-gaussian}
and using twist conservation, we obtain
\begin{align}
    &\left\langle
        \mathcal P_{\alpha_1,m_1}
        \mathcal P_{\alpha_2,m_2}
        \mathcal P_{\alpha_3,m_3}
        \mathcal P_{0,2k}
    \right\rangle_{0,c}
    \nonumber\\
    &\qquad\simeq
    \frac{\sqrt{2k\,m_1m_2m_3}}{4MN^2}
    \delta_{\operatorname{Mod}(m_1+m_2+m_3,2),0}
    \nonumber\\
    &\qquad\quad\times
    \left[
        \sum_{i=1}^{3}(m_i^2-1)
        +(4k^2-1)
        -6\delta_{\sum_{i=1}^{3}
            \operatorname{Mod}(m_i,2),2}
    \right].
    \label{eq:gaussian-four-point-specialized}
\end{align}
Unlike the Gaussian three-point function, the Gaussian
four-point function exhibits an additional dependence
on $k$ through the term quadratic in the fourth mode
index.
By writing
\begin{equation}
    4k^2-1=(2^2-1)+4(k^2-1),
\end{equation}
we recognize in \eqref{eq:gaussian-four-point-specialized}
the Gaussian four-point function with $\mathcal P_{0,2}$,
multiplied by $\sqrt{k}$, together with an additional
term originating from $4(k^2-1)$.
More explicitly, we have
\begin{align}
    &\left\langle
        \mathcal P_{\alpha_1,m_1}
        \mathcal P_{\alpha_2,m_2}
        \mathcal P_{\alpha_3,m_3}
        \mathcal P_{0,2k}
    \right\rangle_{0,c}
    \nonumber\\
    &\qquad\simeq
    \sqrt{k}
    \left\langle
        \mathcal P_{\alpha_1,m_1}
        \mathcal P_{\alpha_2,m_2}
        \mathcal P_{\alpha_3,m_3}
        \mathcal P_{0,2}
    \right\rangle_{0,c}
    \nonumber\\
    &\qquad\quad+
    \delta_{\operatorname{Mod}(m_1+m_2+m_3,2),0}
    \frac{\sqrt{2k}(k^2-1)}{MN^2}
    \prod_{i=1}^{3}\sqrt{m_i}.
    \label{eq:gaussian-four-point-k-reduction}
\end{align}
Substituting this relation into
\eqref{eq:P-four-point-dressed-gaussian} we obtain
\begin{align}
    C_{\mathrm I}(k)
    \simeq{}
    \sqrt{k}\,C_{\mathrm I}(1)
    +
    \frac{\sqrt{2k}(k^2-1)}{MN^2}
    \sum_{m_1,m_2,m_3\geq2}
    \delta_{\operatorname{Mod}(m_1+m_2+m_3,2),0}
    \prod_{i=1}^{3}
    \left[
        \textsf D^{(\alpha_i)}_{k_i,m_i}\sqrt{m_i}
    \right].
\end{align}
Since the resolvents preserve parity, each $m_i$ has
the same parity as the corresponding $k_i$ whenever
the matrix element
$\textsf D^{(\alpha_i)}_{k_i,m_i}$ is non-vanishing.
The parity constraint can therefore be expressed in
terms of the external mode indices and taken outside
the sums, which then factorize as
\begin{equation}
    \prod_{i=1}^{3}
    \left[
        \sum_{m_i\geq2}
        \textsf D^{(\alpha_i)}_{k_i,m_i}\sqrt{m_i}
    \right]
    =
    \prod_{i=1}^{3}\textsf d_{k_i}^{(\alpha_i)}.
\end{equation}
We thus obtain
\begin{equation}
    C_{\mathrm I}(k)
    \simeq
    \sqrt{k}\,C_{\mathrm I}(1)
    +
    \delta_{\operatorname{Mod}(k_1+k_2+k_3,2),0}
    \frac{\sqrt{2k}(k^2-1)}{MN^2}
    \prod_{i=1}^{3}\textsf d_{k_i}^{(\alpha_i)}.
    \label{eq:first-contribution-k-reduction}
\end{equation}

Combining \eqref{eq:second-contribution-k-reduction}
and \eqref{eq:first-contribution-k-reduction}, we see
that the terms proportional to $\sqrt{k}$ reconstruct
the sum $C_{\mathrm I}(1)+C_{\mathrm{II}}(1)$, namely
the leading connected four-point function with
$\mathcal P_{0,2}$. Therefore,
using \eqref{eq:four-point-two-contributions}, we finally
obtain
\begin{align}
    &\left\langle
        \mathcal P_{\alpha_1,k_1}
        \mathcal P_{\alpha_2,k_2}
        \mathcal P_{\alpha_3,k_3}
        \mathcal P_{0,2k}
    \right\rangle_c
    \simeq
    \sqrt{k}\left\langle
        \mathcal P_{\alpha_1,k_1}
        \mathcal P_{\alpha_2,k_2}
        \mathcal P_{\alpha_3,k_3}
        \mathcal P_{0,2}
    \right\rangle_c
    \nonumber\\
    &\hspace{2cm}
    +\delta_{\operatorname{Mod}(k_1+k_2+k_3,2),0}\,
    \frac{\sqrt{2k}(k^2-1)}{MN^2}\,
    \textsf d_{k_1}^{(\alpha_1)}
    \textsf d_{k_2}^{(\alpha_2)}
    \textsf d_{k_3}^{(\alpha_3)},
\end{align}
which reproduces \eqref{eq:P-four-point-k-reduction}
in the allowed parity sector.

\section{\texorpdfstring{Analytic determination of the strong-coupling prefactor $r_\alpha(\epsilon)$}
{}}
\label{app:deformed-prefactor}
In this appendix, we derive the explicit expression
\eqref{eq:V-deformed-prefactor} for the prefactor
$r_\alpha(\epsilon)$ entering the strong-coupling ansatz
\eqref{eq:V-strong-coupling-ansatz}.
Our strategy is as follows: we first determine the dependence
of $r_\alpha(\epsilon)$ on the deformation parameter $\epsilon$
by exploiting the leading strong-coupling behaviour of
the auxiliary function $q(z,g)$ introduced in
\cite{Bajnok:2024ymr}.
We then fix the overall normalization by matching to the
known result in the undeformed limit, i.e. $\epsilon=0$, by using the results of \cite{DeSmet:2025mbc}.

Let us first establish the connection between the function
$q(z,g)$ defined in Eq.~(4.17) of \cite{Bajnok:2024ymr}
and the function $Q_{0,\epsilon}^{(\ell)}$ introduced in
\eqref{eq:Q0-deformed-definition}.
Comparing their definitions, we observe that the two
functions coincide upon identifying the symbol $\chi$
of \cite{Bajnok:2024ymr} with $s_\alpha\chi_\epsilon$, where $\chi_\epsilon$ is the deformed symbol defined in
\eqref{eq:V-deformed-symbol},
and relating the variables $(z,g)$ to our variables
$(u,L)$ through
\begin{equation}
    z=\frac{\sqrt u}{2g}
      =\frac{2\pi\sqrt u}{L},
    \qquad
    g=\frac{L}{4\pi}.
\end{equation}
According to \eqref{eq:V-deformed-Q0},
$V_\ell^{(\alpha)}(L;\epsilon)$ is related to
$Q_{0,\epsilon}^{(\ell)}$ evaluated at $u=-L^2$.
Choosing $\sqrt u=\ii L$, this corresponds to evaluating
$q(z,g)$ at the fixed imaginary value $z=2\pi\ii$.
We thus obtain the relation
\begin{equation}
    V_\ell^{(\alpha)}(L;\epsilon)
    =\frac{L}{2\ii^{\ell+1}}\,
    q\left(2\pi\ii,\frac{L}{4\pi}\right).
    \label{eq:app-V-q-relation}
\end{equation}
This relation allows us to exploit the results of
\cite{Bajnok:2024ymr} for the large-$g$ behaviour of
$q(z,g)$ to determine the prefactor $r_\alpha(\epsilon)$.

The large-$g$ representation of $q(z,g)$ given in
Eq.~(4.23) of \cite{Bajnok:2024ymr} involves two
contributions proportional to $\exp(\pm 2\ii gz)$.
At $z=2\pi\ii$, the corresponding exponential factors
become
\begin{equation}
    \mathrm e^{2\ii gz}=\mathrm e^{-L},
    \qquad
    \mathrm e^{-2\ii gz}=\mathrm e^L.
\end{equation}
The first contribution is therefore exponentially
suppressed with respect to the second in the
strong-coupling limit.
Since we are interested in the prefactor of the leading
exponential behaviour of $V_\ell^{(\alpha)}(L;\epsilon)$,
it suffices to retain the contribution proportional to
$\exp(-2\ii gz)$. Using the leading large-$g$ behaviour of the function
$h_-(z,g)$ given in Eqs.~(4.24) and (4.29) of
\cite{Bajnok:2024ymr}, we find that, for fixed $z$ in
the upper half-plane, the dominant contribution to
$q(z,g)$ takes the form
\begin{equation}
    q(z,g)
    \sim
    \frac{\ii^{\ell+1}\,(-\ii z)^{-\beta-\frac12}}
         {\sqrt{4\pi g\,b}\,\Phi_\epsilon(z)}
    \,\mathrm e^{-2\ii gz}
    \left[1+O(g^{-1})\right].
    \label{eq:q-expansion}
\end{equation}
Here, following the conventions of \cite{Bajnok:2024ymr},
$b$ and $\beta$ are the parameters characterizing the
leading small-$t$ behaviour of the symbol, namely
\begin{equation}
    1-\chi(t)\underset{t\to0^+}{\sim}b\,t^{2\beta},
    \label{eq:app-symbol-small-t}
\end{equation}
while $\Phi_\epsilon(z)$ denotes the function defined in
Eq.~(2.11) of \cite{Bajnok:2024ymr}, associated with the symbol $s_\alpha\chi_\epsilon$. Evaluating \eqref{eq:q-expansion} at $z=2\pi\ii$ and setting
$g=L/(4\pi)$, we obtain
\begin{equation}
    q\left(2\pi\ii,\frac{L}{4\pi}\right)
    \sim
    \frac{\ii^{\ell+1}\,\mathrm e^L}
         {\sqrt{2\pi L}}\,
    \frac{1}{\sqrt b\,(2\pi)^\beta
             \Phi_\epsilon(2\pi\ii)}.
\end{equation}
Substituting this result into \eqref{eq:app-V-q-relation}
yields
\begin{equation}
    V_\ell^{(\alpha)}(L;\epsilon)
    \sim
    \frac{\mathrm e^L\sqrt L}{2\sqrt{2\pi}}\,
    \frac{1}{\sqrt b\,(2\pi)^\beta
             \Phi_\epsilon(2\pi\ii)}.
\end{equation}
Comparing this expression with the strong-coupling ansatz
\eqref{eq:V-strong-coupling-ansatz}, and recalling that
$F_\ell(L;\epsilon)\to 1$ as $L\to\infty$, we identify
the prefactor as
\begin{equation}
    r_\alpha(\epsilon)
    =
    \frac{1}{\sqrt b\,(2\pi)^\beta
             \Phi_\epsilon(2\pi\ii)}.
    \label{eq:app-prefactor-phi}
\end{equation}

To determine the dependence of $r_\alpha(\epsilon)$ on
the deformation parameter, we first need to identify
the values of $b$ and $\beta$ for our symbol.
Recalling the identification $\chi=s_\alpha\chi_\epsilon$,
we introduce
\begin{equation}
    S_\epsilon(t)
    \equiv 1-s_\alpha\chi_\epsilon(t)
    =
    1+\frac{s_\alpha+\epsilon t^2/8}{\sinh^2(t/2)}.
\end{equation}
Expanding around $t=0$, we obtain
\begin{equation}
    S_\epsilon(t)
    =
    \frac{4s_\alpha}{t^2}
    +1-\frac{s_\alpha}{3}
    +\frac{\epsilon}{2}
    +O(t^2).
\end{equation}
Comparing the leading term of this expansion with
the general parametrization \eqref{eq:app-symbol-small-t},
we identify
\begin{equation}
    b=4s_\alpha,
    \qquad \beta=-1.
\end{equation}
Notice that the $\epsilon$-deformation modifies only the subleading
terms in the small-$t$ expansion, leaving both $b$ and
$\beta$ unchanged.
Consequently, the entire dependence of $r_\alpha(\epsilon)$
on $\epsilon$ is encoded in the function $\Phi_\epsilon$,
and it is therefore convenient to consider the ratio
\begin{equation}
    \frac{r_\alpha(\epsilon)}{r_\alpha(0)}
    =
    \frac{\Phi_0(2\pi\ii)}{\Phi_\epsilon(2\pi\ii)}.
    \label{eq:app-prefactor-phi-ratio}
\end{equation}
To evaluate this ratio, we start from the Wiener--Hopf
factorization of the symbol, given in Eq.~(2.10) of
\cite{Bajnok:2024ymr}, which in our notation reads
\begin{equation}
    S_\epsilon(t)
    =
    b\,t^{2\beta}\Phi_\epsilon(t)\Phi_\epsilon(-t).
    \label{eq:app-symbol-factorization}
\end{equation}
Since $b$ and $\beta$ are independent of the deformation,
we can construct the Wiener--Hopf factor of the deformed
symbol from its undeformed counterpart by factorizing
the ratio $S_\epsilon(t)/S_0(t)$. To this end, we introduce
\begin{equation}
    f_\epsilon(t)
    \equiv
    \log\frac{S_\epsilon(t)}{S_0(t)}
    =
    \log\left(
        1+\frac{\epsilon t^2}
        {8[\sinh^2(t/2)+s_\alpha]}
    \right).
    \label{eq:app-log-symbol-ratio}
\end{equation}
For $s_\alpha>0$ and $\epsilon\geq0$, this function is
real, smooth and even. For fixed $\epsilon$, its
behaviour near the origin and at infinity is
$O(t^2)$ and $O(t^2\mathrm e^{-|t|})$, respectively,
so that $f_\epsilon\in L^1(\mathbb R)$.
Its Cauchy transform
\begin{equation}
    \mathcal G_\epsilon(z)
    \equiv
    \frac{1}{2\pi\ii}
    \int_{-\infty}^{\infty}\mathrm dt\,
    \frac{f_\epsilon(t)}{t-z},
    \qquad \operatorname{Im}z>0,
    \label{eq:app-cauchy-transform}
\end{equation}
is therefore well defined and analytic in the upper
half-plane. Consequently, the function
\begin{equation}
    \mathcal R_\epsilon(z)
    \equiv
    \exp[\mathcal G_\epsilon(z)]
    \label{eq:app-canonical-factor}
\end{equation}
is analytic and nonvanishing in the same domain. To establish its factorization property, we use the
Sokhotski--Plemelj formula,
\begin{equation}
    \mathcal G_\epsilon(t+\ii0)
    =
    \frac{1}{2}f_\epsilon(t)
    +
    \frac{1}{2\pi\ii}\operatorname{PV}
    \int_{-\infty}^{\infty}\mathrm du\,
    \frac{f_\epsilon(u)}{u-t}.
    \label{eq:app-plemelj}
\end{equation}
where the prescription $+\ii0$ denotes the boundary
value approached from the upper half-plane, i.e.\
$\mathcal G_\epsilon(t+\ii0)
=\lim_{\eta\to0^+}\mathcal G_\epsilon(t+\ii\eta)$.
Since $f_\epsilon$ is even, the principal-value
contribution is odd in $t$, as follows from the
change of integration variable $u\to-u$. Adding the boundary values at $t$ and $-t$, both
taken from the upper half-plane, we thus obtain
\begin{equation}
    \mathcal G_\epsilon(t+\ii0)
    +
    \mathcal G_\epsilon(-t+\ii0)
    =
    f_\epsilon(t).
    \label{eq:app-additive-factorization}
\end{equation}
Exponentiating this relation, we obtain
\begin{equation}
    \mathcal R_\epsilon(t+\ii0)
    \mathcal R_\epsilon(-t+\ii0)
    =
    \frac{S_\epsilon(t)}{S_0(t)}.
    \label{eq:app-canonical-factorization}
\end{equation}
The two factors correspond to the functions
$\mathcal R_\epsilon(z)$ and $\mathcal R_\epsilon(-z)$,
analytic in the upper and lower half-planes,
respectively. Combining
\eqref{eq:app-canonical-factorization} with the
undeformed factorization, we conclude that the product
$\Phi_0(z)\mathcal R_\epsilon(z)$ factorizes the
deformed symbol.

To identify the Wiener--Hopf factor of the deformed
symbol, we require that the deformation preserve both
the normalization at the origin and the leading
asymptotic behaviour of the undeformed factor
$\Phi_0(z)$. The former is consistent with the fact
that the coefficients $b$ and $\beta$ are unaffected
by the deformation, while the latter fixes the
multiplicative freedom left by the factorization
condition.\footnote{Multiplying
$\mathcal R_\epsilon(z)$ by an analytic, nonvanishing
function $h(z)$ satisfying $h(t)h(-t)=1$ leaves the
factorization unchanged. For instance,
$h(z)=\mathrm e^{\ii cz}$, with $c\in\mathbb R$,
also preserves the normalization at the origin but,
for $c\neq0$, modifies the asymptotic behaviour of
the factor.} The normalization at the origin follows directly from
\eqref{eq:app-plemelj}: since $f_\epsilon(0)=0$ and
$f_\epsilon(t)/t$ is odd and absolutely integrable,
we have $\mathcal G_\epsilon(0)=0$ and therefore
$\mathcal{R}_\epsilon(0)=1$. To determine the behaviour at infinity, we introduce
the Fourier transform
$\widehat f_\epsilon(k)=
\int_{\mathbb R}\mathrm dt\,
f_\epsilon(t)\mathrm e^{-\ii kt}$
and rewrite \eqref{eq:app-cauchy-transform} as
\begin{align}
    \mathcal G_\epsilon(z)
    &=
    \frac{1}{2\pi}
    \int_0^\infty\mathrm dk\,
    \widehat f_\epsilon(k)\mathrm e^{\ii kz}
    =
    -\frac{1}{2\pi\ii z}
    \left(
        \widehat f_\epsilon(0)
        +
        \int_0^\infty\mathrm dk\,
        \widehat f_\epsilon'(k)\mathrm e^{\ii kz}
    \right),
\end{align}
where the second equality follows by integration by
parts. Since $t f_\epsilon(t)$ and its first two
derivatives are absolutely integrable,
$\widehat f_\epsilon'(k)$ is also absolutely integrable.
Together with $|\mathrm e^{\ii kz}|\leq1$ for $k\geq0$
and $\operatorname{Im}z>0$, this implies
$\mathcal G_\epsilon(z)=O(|z|^{-1})$ and hence
\begin{equation}
    \mathcal R_\epsilon(z)
    =
    1+O(|z|^{-1}),
    \qquad |z|\to\infty,
    \label{eq:app-canonical-factor-infinity}
\end{equation}
uniformly in the upper half-plane. Since both normalization conditions are satisfied,
it is natural to identify the Wiener--Hopf factor
of the deformed symbol as
\begin{equation}
    \Phi_\epsilon(z)
    =
    \Phi_0(z)\mathcal R_\epsilon(z),
    \qquad \operatorname{Im}z>0.
    \label{eq:app-deformed-factor-identification}
\end{equation}
By construction, we then have
\begin{equation}
    \log\frac{\Phi_\epsilon(z)}{\Phi_0(z)}
    =
    \frac{1}{2\pi\ii}
    \int_{-\infty}^{\infty}\mathrm dt\,
    \frac{\log[S_\epsilon(t)/S_0(t)]}{t-z}.
    \label{eq:app-phi-ratio-cauchy}
\end{equation}
Evaluating this expression at $z=2\pi\ii$ and using
the evenness of $f_\epsilon$, we find
\begin{equation}
    \log\frac{\Phi_\epsilon(2\pi\ii)}
             {\Phi_0(2\pi\ii)}
    =
    2\int_0^\infty
    \frac{\mathrm dt}{t^2+4\pi^2}\,
    f_\epsilon(t).
    \label{eq:app-phi-ratio-evaluated}
\end{equation}
Substituting into \eqref{eq:app-prefactor-phi-ratio},
we finally obtain
\begin{equation}
    \frac{r_\alpha(\epsilon)}{r_\alpha(0)}
    =
    \exp\left[
        -2\int_0^\infty
        \frac{\mathrm dt}{t^2+4\pi^2}\,
        \log\left(
            1+\frac{\epsilon t^2}
            {8[\sinh^2(t/2)+s_\alpha]}
        \right)
    \right],
    \label{eq:app-prefactor-ratio-final}
\end{equation}
which determines the full dependence of the prefactor
on the deformation parameter.

It remains to fix the undeformed normalization
$r_\alpha(0)$ using the strong-coupling results of
\cite{DeSmet:2025mbc}. The quantities
$S_{\mathrm{even}}^\alpha$ and
$S_{\mathrm{odd}}^\alpha$ introduced there are related
to our undeformed functions by
\begin{subequations}
\label{eq:app-desmet-dictionary}
\begin{align}
    \frac{V_{0}^{(\alpha)}(L;0)}{I_1(L)}
    &=
    S_{\mathrm{even}}^\alpha+\frac{L}{2},
    \\
    \frac{V_{1}^{(\alpha)}(L;0)}{I_1(L)}
    &=
    S_{\mathrm{odd}}^\alpha
    +\frac{L}{2}\frac{I_2(L)}{I_1(L)}.
\end{align}
\end{subequations}
According to Eqs.~(4.36a) and (4.38a) of
\cite{DeSmet:2025mbc}, both quantities have the same
leading strong-coupling behaviour,
\begin{equation}
    S_{\mathrm{even}}^\alpha,\,
    S_{\mathrm{odd}}^\alpha
    =
    -\frac{L}{2}
    \left[
        1+\frac{\mathcal I_0(s_\alpha;0)}
        {2\sqrt{s_\alpha}}
    \right]
    +o(L).
\end{equation}
Using the large-$L$ asymptotics of the modified Bessel
functions, $I_n(L)\sim\mathrm e^L/\sqrt{2\pi L}$,
we find that the terms proportional to $L/2$ cancel
at leading order in both relations
\eqref{eq:app-desmet-dictionary}, yielding
\begin{equation}
    V_\ell^{(\alpha)}(L;0)
    \sim
    -\frac{\mathrm e^L\sqrt L}{2\sqrt{2\pi}}\,
    \frac{\mathcal I_0(s_\alpha;0)}
         {2\sqrt{s_\alpha}}.
\end{equation}
Matching this expression to
\eqref{eq:V-strong-coupling-ansatz} at $\epsilon=0$,
we obtain
\begin{equation}
    r_\alpha(0)
    =
    -\frac{\mathcal I_0(s_\alpha;0)}
          {2\sqrt{s_\alpha}}
    =
    \frac{\pi}{\sin(\pi\alpha/M)}
    \frac{\alpha}{M}
    \left(1-\frac{\alpha}{M}\right).
    \label{eq:app-undeformed-prefactor}
\end{equation}
As an independent check, we have verified that the
same result follows from \eqref{eq:app-prefactor-phi}
using the explicit expression for the undeformed
Wiener--Hopf factor $\Phi_0(z)$.

Combining \eqref{eq:app-prefactor-ratio-final} with
\eqref{eq:app-undeformed-prefactor}, we finally obtain
\begin{equation}
\begin{aligned}
    r_\alpha(\epsilon)
    &=
    \frac{\pi}{\sin(\pi\alpha/M)}
    \frac{\alpha}{M}
    \left(1-\frac{\alpha}{M}\right)
    \\
    &\quad\times
    \exp\left[
        -2\int_0^\infty
        \frac{\mathrm dt}{t^2+4\pi^2}\,
        \log\left(
            1+\frac{\epsilon t^2}
            {8[\sinh^2(t/2)+s_\alpha]}
        \right)
    \right],
\end{aligned}
\label{eq:app-deformed-prefactor-final}
\end{equation}
in agreement with \eqref{eq:V-deformed-prefactor}.

\newpage
\printbibliography

@article{Pestun:2007rz,
    author = "Pestun, Vasily",
    title = "{Localization of gauge theory on a four-sphere and supersymmetric Wilson loops}",
    eprint = "0712.2824",
    archivePrefix = "arXiv",
    primaryClass = "hep-th",
    reportNumber = "ITEP-TH-41-07, PUTP-2248",
    doi = "10.1007/s00220-012-1485-0",
    journal = "Commun. Math. Phys.",
    volume = "313",
    pages = "71--129",
    year = "2012"
}

@article{Galvagno:2020cgq,
    author = "Galvagno, Francesco and Preti, Michelangelo",
    title = "{Chiral correlators in $ \mathcal{N} $ = 2 superconformal quivers}",
    eprint = "2012.15792",
    archivePrefix = "arXiv",
    primaryClass = "hep-th",
    reportNumber = "NORDITA 2020-080",
    doi = "10.1007/JHEP05(2021)201",
    journal = "JHEP",
    volume = "05",
    pages = "201",
    year = "2021"
}

@article{Pini:2017ouj,
    author = "Pini, Alessandro and Rodriguez-Gomez, Diego and Russo, Jorge G.",
    title = "{Large $N$ correlation functions $ \mathcal{N}=$ 2 superconformal quivers}",
    eprint = "1701.02315",
    archivePrefix = "arXiv",
    primaryClass = "hep-th",
    doi = "10.1007/JHEP08(2017)066",
    journal = "JHEP",
    volume = "08",
    pages = "066",
    year = "2017"
}

@article{Billo:2017glv,
    author = "Billo, M. and Fucito, F. and Lerda, A. and Morales, J. F. and Stanev, Ya. S. and Wen, Congkao",
    title = "{Two-point correlators in $N =2$ gauge theories}",
    eprint = "1705.02909",
    archivePrefix = "arXiv",
    primaryClass = "hep-th",
    doi = "10.1016/j.nuclphysb.2017.11.003",
    journal = "Nucl. Phys. B",
    volume = "926",
    pages = "427--466",
    year = "2018"
}

@article{Pini:2023lyo,
    author = "Pini, Alessandro and Vallarino, Paolo",
    title = "{Wilson loop correlators at strong coupling in $ \mathcal{N} $ = 2 quiver gauge theories}",
    eprint = "2308.03848",
    archivePrefix = "arXiv",
    primaryClass = "hep-th",
    doi = "10.1007/JHEP11(2023)003",
    journal = "JHEP",
    volume = "11",
    pages = "003",
    year = "2023"
}

@article{Billo:2021rdb,
    author = "Billo, M. and Frau, M. and Galvagno, F. and Lerda, A. and Pini, A.",
    title = "{Strong-coupling results for $ \mathcal{N} $ = 2 superconformal quivers and holography}",
    eprint = "2109.00559",
    archivePrefix = "arXiv",
    primaryClass = "hep-th",
    doi = "10.1007/JHEP10(2021)161",
    journal = "JHEP",
    volume = "10",
    pages = "161",
    year = "2021"
}

@article{DeLillo:2025eqg,
    author = "De Lillo, Lorenzo and Pini, Alessandro",
    title = "{Integrated correlators of coincident Wilson lines in SU(N) gauge theories at strong coupling}",
    eprint = "2506.16905",
    archivePrefix = "arXiv",
    primaryClass = "hep-th",
    reportNumber = "HU-EP-25/23",
    doi = "10.1007/JHEP10(2025)089",
    journal = "JHEP",
    volume = "10",
    pages = "089",
    year = "2025"
}

@article{Beccaria:2022kxy,
    author = "Beccaria, M. and Korchemsky, G. P. and Tseytlin, A. A.",
    title = "{Exact strong coupling results in $ \mathcal{N} $ = 2 Sp(2N) superconformal gauge theory from localization}",
    eprint = "2210.13871",
    archivePrefix = "arXiv",
    primaryClass = "hep-th",
    doi = "10.1007/JHEP01(2023)037",
    journal = "JHEP",
    volume = "01",
    pages = "037",
    year = "2023"
}

@article{DeSmet:2025mbc,
    author = "De Smet, Pieter-Jan and Pini, Alessandro and Vallarino, Paolo",
    title = "{Analytical and numerical routes to strong coupling in $ \mathcal{N} $ = 2 SCFTs}",
    eprint = "2505.02525",
    archivePrefix = "arXiv",
    primaryClass = "hep-th",
    reportNumber = "HU-EP-25/15",
    doi = "10.1007/JHEP07(2025)011",
    journal = "JHEP",
    volume = "07",
    pages = "011",
    year = "2025"
}

@article{Bajnok:2024ymr,
    author = "Bajnok, Zoltan and Boldis, Bercel and Korchemsky, Gregory P.",
    title = "{Solving four-dimensional superconformal Yang-Mills theories with Tracy-Widom distribution}",
    eprint = "2409.17227",
    archivePrefix = "arXiv",
    primaryClass = "hep-th",
    reportNumber = "IPhT-T24/016",
    doi = "10.1007/JHEP04(2025)005",
    journal = "JHEP",
    volume = "04",
    pages = "005",
    year = "2025"
}

@article{Billo:2022fnb,
    author = "Billo, M. and Frau, M. and Lerda, A. and Pini, A. and Vallarino, P.",
    title = "{Localization vs holography in 4d$ \mathcal{N} $ = 2 quiver theories}",
    eprint = "2207.08846",
    archivePrefix = "arXiv",
    primaryClass = "hep-th",
    doi = "10.1007/JHEP10(2022)020",
    journal = "JHEP",
    volume = "10",
    pages = "020",
    year = "2022"
}

@article{Maldacena:1997re,
    author = "Maldacena, Juan Martin",
    title = "{The Large $N$ Limit of Superconformal Field
             Theories and Supergravity}",
    eprint = "hep-th/9711200",
    archivePrefix = "arXiv",
    doi = "10.4310/ATMP.1998.v2.n2.a1",
    journal = "Adv. Theor. Math. Phys.",
    volume = "2",
    pages = "231--252",
    year = "1998"
}

@article{Beisert:2010jr,
    author = "Beisert, Niklas and others",
    title = "{Review of AdS/CFT Integrability:
             An Overview}",
    eprint = "1012.3982",
    archivePrefix = "arXiv",
    primaryClass = "hep-th",
    doi = "10.1007/s11005-011-0529-2",
    journal = "Lett. Math. Phys.",
    volume = "99",
    pages = "3--32",
    year = "2012"
}

@article{Binder:2019jwn,
    author = "Binder, Damon J. and Chester, Shai M. 
              and Pufu, Silviu S. and Wang, Yifan",
    title = "{$\mathcal{N}=4$ Super-Yang-Mills Correlators 
              at Strong Coupling from String Theory 
              and Localization}",
    eprint = "1902.06263",
    archivePrefix = "arXiv",
    primaryClass = "hep-th",
    doi = "10.1007/JHEP12(2019)119",
    journal = "JHEP",
    volume = "12",
    pages = "119",
    year = "2019"
}

@article{Pini:2024zwi,
    author = "Pini, Alessandro",
    title = "{Integrated correlators with a Wilson line in a $ \mathcal{N} $ = 2 quiver gauge theory at strong coupling}",
    eprint = "2410.17342",
    archivePrefix = "arXiv",
    primaryClass = "hep-th",
    reportNumber = "HU-EP-24/31",
    doi = "10.1007/JHEP01(2025)195",
    journal = "JHEP",
    volume = "01",
    pages = "195",
    year = "2025"
}

@article{Pufu:2023vwo,
    author = "Pufu, Silviu S. and Rodriguez, Victor A. and Wang, Yifan",
    title = "{Scattering from (p, q)-strings in AdS$_{5}$ {\texttimes} S$^{5}$}",
    eprint = "2305.08297",
    archivePrefix = "arXiv",
    primaryClass = "hep-th",
    reportNumber = "PUPT-2641",
    doi = "10.1007/JHEP03(2025)181",
    journal = "JHEP",
    volume = "03",
    pages = "181",
    year = "2025"
}

@article{Pini:2023svd,
    author = "Pini, Alessandro and Vallarino, Paolo",
    title = "{Defect correlators in a $ \mathcal{N} $ = 2 SCFT at strong coupling}",
    eprint = "2303.08210",
    archivePrefix = "arXiv",
    primaryClass = "hep-th",
    doi = "10.1007/JHEP06(2023)050",
    journal = "JHEP",
    volume = "06",
    pages = "050",
    year = "2023"
}

@article{Chester:2021aun,
    author = "Chester, Shai M. and Dempsey, Ross and Pufu, Silviu S.",
    title = "{Bootstrapping $ \mathcal{N} $ = 4 super-Yang-Mills on the conformal manifold}",
    eprint = "2111.07989",
    archivePrefix = "arXiv",
    primaryClass = "hep-th",
    reportNumber = "PUPT-2627",
    doi = "10.1007/JHEP01(2023)038",
    journal = "JHEP",
    volume = "01",
    pages = "038",
    year = "2023"
}

@article{Caron-Huot:2024tzr,
    author = "Caron-Huot, Simon and Coronado, Frank and Zahraee, Zahra",
    title = "{Bootstrapping $ \mathcal{N} $ = 4 sYM correlators using integrability and localization}",
    eprint = "2412.00249",
    archivePrefix = "arXiv",
    primaryClass = "hep-th",
    doi = "10.1007/JHEP05(2025)220",
    journal = "JHEP",
    volume = "05",
    pages = "220",
    year = "2025"
}

@article{Chester:2020dja,
    author = "Chester, Shai M. and Pufu, Silviu S.",
    title = "{Far beyond the planar limit in strongly-coupled $ \mathcal{N} $ = 4 SYM}",
    eprint = "2003.08412",
    archivePrefix = "arXiv",
    primaryClass = "hep-th",
    reportNumber = "PUPT-2616",
    doi = "10.1007/JHEP01(2021)103",
    journal = "JHEP",
    volume = "01",
    pages = "103",
    year = "2021"
}

@article{Alday:2021vfb,
    author = "Alday, Luis F. and Chester, Shai M. and Hansen, Tobias",
    title = "{Modular invariant holographic correlators for $ \mathcal{N} $ = 4 SYM with general gauge group}",
    eprint = "2110.13106",
    archivePrefix = "arXiv",
    primaryClass = "hep-th",
    doi = "10.1007/JHEP12(2021)159",
    journal = "JHEP",
    volume = "12",
    pages = "159",
    year = "2021"
}

@article{Chester:2019jas,
    author = "Chester, Shai M. and Green, Michael B. and Pufu, Silviu S. and Wang, Yifan and Wen, Congkao",
    title = "{Modular invariance in superstring theory from $ \mathcal{N} $ = 4 super-Yang-Mills}",
    eprint = "1912.13365",
    archivePrefix = "arXiv",
    primaryClass = "hep-th",
    reportNumber = "PUPT-2607, QMUL-PH-19-37",
    doi = "10.1007/JHEP11(2020)016",
    journal = "JHEP",
    volume = "11",
    pages = "016",
    year = "2020"
}

@article{Dorigoni:2021bvj,
    author = "Dorigoni, Daniele and Green, Michael B. and Wen, Congkao",
    title = "{Novel Representation of an Integrated Correlator in $\mathcal N$ = 4 Supersymmetric Yang-Mills Theory}",
    eprint = "2102.08305",
    archivePrefix = "arXiv",
    primaryClass = "hep-th",
    reportNumber = "QMUL-PH-21-06, DCPT-21/05",
    doi = "10.1103/PhysRevLett.126.161601",
    journal = "Phys. Rev. Lett.",
    volume = "126",
    number = "16",
    pages = "161601",
    year = "2021"
}

@article{Dorigoni:2021guq,
    author = "Dorigoni, Daniele and Green, Michael B. and Wen, Congkao",
    title = "{Exact properties of an integrated correlator in $ \mathcal{N} $ = 4 SU(N) SYM}",
    eprint = "2102.09537",
    archivePrefix = "arXiv",
    primaryClass = "hep-th",
    reportNumber = "QMUL-PH-21-09, DCPT-21/03",
    doi = "10.1007/JHEP05(2021)089",
    journal = "JHEP",
    volume = "05",
    pages = "089",
    year = "2021"
}

@article{Dorigoni:2022zcr,
    author = "Dorigoni, Daniele and Green, Michael B. and Wen, Congkao",
    title = "{Exact results for duality-covariant integrated correlators in $\mathcal{N}=4$ SYM with general classical gauge groups}",
    eprint = "2202.05784",
    archivePrefix = "arXiv",
    primaryClass = "hep-th",
    reportNumber = "QMUL-PH-22-04",
    doi = "10.21468/SciPostPhys.13.4.092",
    journal = "SciPost Phys.",
    volume = "13",
    number = "4",
    pages = "092",
    year = "2022"
}

@article{Paul:2022piq,
    author = "Paul, Hynek and Perlmutter, Eric and Raj, Himanshu",
    title = "{Integrated correlators in $ \mathcal{N} $ = 4 SYM via SL(2, {\ensuremath{\mathbb{Z}}}) spectral theory}",
    eprint = "2209.06639",
    archivePrefix = "arXiv",
    primaryClass = "hep-th",
    doi = "10.1007/JHEP01(2023)149",
    journal = "JHEP",
    volume = "01",
    pages = "149",
    year = "2023"
}

@article{Billo:2023kak,
    author = "Billo, M. and Frau, M. and Lerda, A. and Pini, A.",
    title = "{A matrix-model approach to integrated correlators in a $ \mathcal{N} $ = 2 SYM theory}",
    eprint = "2311.17178",
    archivePrefix = "arXiv",
    primaryClass = "hep-th",
    reportNumber = "HU-EP-23/62",
    doi = "10.1007/JHEP01(2024)154",
    journal = "JHEP",
    volume = "01",
    pages = "154",
    year = "2024"
}

@article{Pini:2024uia,
    author = "Pini, Alessandro and Vallarino, Paolo",
    title = "{Integrated correlators at strong coupling in an orbifold of $ \mathcal{N} $ = 4 SYM}",
    eprint = "2404.03466",
    archivePrefix = "arXiv",
    primaryClass = "hep-th",
    reportNumber = "HU-EP-24/11",
    doi = "10.1007/JHEP06(2024)170",
    journal = "JHEP",
    volume = "06",
    pages = "170",
    year = "2024"
}

@article{Billo:2024ftq,
    author = "Billo, M. and Frau, M. and Lerda, A. and Pini, A. and Vallarino, P.",
    title = "{Integrated correlators in a $ \mathcal{N} $ = 2 SYM theory with fundamental flavors: a matrix-model perspective}",
    eprint = "2407.03509",
    archivePrefix = "arXiv",
    primaryClass = "hep-th",
    reportNumber = "HU-EP-24/21",
    doi = "10.1007/JHEP11(2024)172",
    journal = "JHEP",
    volume = "11",
    pages = "172",
    year = "2024"
}

@article{Behan:2023fqq,
    author = "Behan, Connor and Chester, Shai M. and Ferrero, Pietro",
    title = "{Gluon scattering in AdS at finite string coupling from localization}",
    eprint = "2305.01016",
    archivePrefix = "arXiv",
    primaryClass = "hep-th",
    doi = "10.1007/JHEP02(2024)042",
    journal = "JHEP",
    volume = "02",
    pages = "042",
    year = "2024"
}

@article{Billo:2023ncz,
    author = "Billo', M. and Galvagno, F. and Frau, M. and Lerda, A.",
    title = "{Integrated correlators with a Wilson line in $ \mathcal{N} $ = 4 SYM}",
    eprint = "2308.16575",
    archivePrefix = "arXiv",
    primaryClass = "hep-th",
    doi = "10.1007/JHEP12(2023)047",
    journal = "JHEP",
    volume = "12",
    pages = "047",
    year = "2023"
}

@article{Billo:2024kri,
    author = "Bill{\`o}, M. and Frau, M. and Galvagno, F. and Lerda, A.",
    title = "{A note on integrated correlators with a Wilson line in $\mathcal{N}=4$ SYM}",
    eprint = "2405.10862",
    archivePrefix = "arXiv",
    primaryClass = "hep-th",
    month = "5",
    year = "2024"
}

@article{Barrat:2022psm,
    author = "Barrat, Julien and Gimenez-Grau, Aleix and Liendo, Pedro",
    title = "{A dispersion relation for defect CFT}",
    eprint = "2205.09765",
    archivePrefix = "arXiv",
    primaryClass = "hep-th",
    reportNumber = "HU-EP-22/18-RTG",
    doi = "10.1007/JHEP02(2023)255",
    journal = "JHEP",
    volume = "02",
    pages = "255",
    year = "2023"
}

@article{Dempsey:2024vkf,
    author = "Dempsey, Ross and Offertaler, Bendeguz and Pufu, Silviu S. and Wang, Yifan",
    title = "{Global symmetry and integral constraint on superconformal lines in four dimensions}",
    eprint = "2405.10914",
    archivePrefix = "arXiv",
    primaryClass = "hep-th",
    reportNumber = "PUPT-2652",
    doi = "10.1007/JHEP06(2026)180",
    journal = "JHEP",
    volume = "06",
    pages = "180",
    year = "2026"
}

@article{DeLillo:2025hal,
    author = "De Lillo, Lorenzo and Frau, Marialuisa and Pini, Alessandro",
    title = "{Integrated line-defect correlators in Sp(N) SCFTs at strong coupling}",
    eprint = "2503.04902",
    archivePrefix = "arXiv",
    primaryClass = "hep-th",
    reportNumber = "HU-EP-25/08",
    doi = "10.1007/JHEP06(2025)078",
    journal = "JHEP",
    volume = "06",
    pages = "078",
    year = "2025"
}

@article{Dorigoni:2024csx,
    author = "Dorigoni, Daniele",
    title = "{Note on {\textquoteright}t Hooft-line defect integrated correlators in N=4 supersymmetric Yang-Mills theory}",
    eprint = "2410.02377",
    archivePrefix = "arXiv",
    primaryClass = "hep-th",
    doi = "10.1103/PhysRevD.110.L121702",
    journal = "Phys. Rev. D",
    volume = "110",
    number = "12",
    pages = "L121702",
    year = "2024"
}

@article{Dorigoni:2024vrb,
    author = "Dorigoni, Daniele and Duan, Zhihao and Pavarini, Daniele R. and Wen, Congkao and Xie, Haitian",
    title = "{Electromagnetic duality for line defect correlators in $ \mathcal{N} $ = 4 super Yang-Mills theory}",
    eprint = "2409.12786",
    archivePrefix = "arXiv",
    primaryClass = "hep-th",
    reportNumber = "QMUL-PH-24-20",
    doi = "10.1007/JHEP11(2024)084",
    journal = "JHEP",
    volume = "11",
    pages = "084",
    year = "2024"
}

@article{DeLillo:2026gyy,
    author = "De Lillo, Lorenzo and Pini, Alessandro",
    title = "{Non-perturbative corrections to line defect integrated correlators in Sp(N) SCFTs}",
    eprint = "2602.06727",
    archivePrefix = "arXiv",
    primaryClass = "hep-th",
    reportNumber = "HU-EP-26/08",
    doi = "10.1007/JHEP06(2026)159",
    journal = "JHEP",
    volume = "06",
    pages = "159",
    year = "2026"
}

@article{Kachru:1998ys,
    author = "Kachru, Shamit and Silverstein, Eva",
    title = "{4-D conformal theories and strings on orbifolds}",
    eprint = "hep-th/9802183",
    archivePrefix = "arXiv",
    reportNumber = "SLAC-PUB-7756, LBL-41440, LBNL-41440, UCB-PTH-98-12",
    doi = "10.1103/PhysRevLett.80.4855",
    journal = "Phys. Rev. Lett.",
    volume = "80",
    pages = "4855--4858",
    year = "1998"
}

@article{Gukov:1998kk,
    author = "Gukov, Sergei",
    title = "{Comments on N=2 AdS orbifolds}",
    eprint = "hep-th/9806180",
    archivePrefix = "arXiv",
    reportNumber = "PUPT-1800, ITEP-TH-33-98, LANDAU-98-TMP-2",
    doi = "10.1016/S0370-2693(98)01005-3",
    journal = "Phys. Lett. B",
    volume = "439",
    pages = "23--28",
    year = "1998"
}

@article{Beccaria:2020hgy,
    author = "Beccaria, M. and Bill{\`o}, M. and Galvagno, F. and Hasan, A. and Lerda, A.",
    title = "{$ \mathcal{N} $ = 2 Conformal SYM theories at large $ \mathcal{N} $}",
    eprint = "2007.02840",
    archivePrefix = "arXiv",
    primaryClass = "hep-th",
    doi = "10.1007/JHEP09(2020)116",
    journal = "JHEP",
    volume = "09",
    pages = "116",
    year = "2020"
}

@article{Galvagno:2021bbj,
    author = "Galvagno, Francesco and Preti, Michelangelo",
    title = "{Wilson loop correlators in $ \mathcal{N} $ = 2 superconformal quivers}",
    eprint = "2105.00257",
    archivePrefix = "arXiv",
    primaryClass = "hep-th",
    doi = "10.1007/JHEP11(2021)023",
    journal = "JHEP",
    volume = "11",
    pages = "023",
    year = "2021"
}

@article{Belitsky:2020qir,
    author = "Belitsky, A. V. and Korchemsky, G. P.",
    title = "{Crossing bridges with strong Szeg{\H{o}} limit theorem}",
    eprint = "2006.01831",
    archivePrefix = "arXiv",
    primaryClass = "hep-th",
    doi = "10.1007/JHEP04(2021)257",
    journal = "JHEP",
    volume = "04",
    pages = "257",
    year = "2021"
}

@article{Beccaria:2022ypy,
    author = "Beccaria, M. and Korchemsky, G. P. and Tseytlin, A. A.",
    title = "{Strong coupling expansion in {\ensuremath{\mathscr{N}}} = 2 superconformal theories and the Bessel kernel}",
    eprint = "2207.11475",
    archivePrefix = "arXiv",
    primaryClass = "hep-th",
    reportNumber = "IPhT--T22/040, Imperial-TP-AT-2022-04",
    doi = "10.1007/JHEP09(2022)226",
    journal = "JHEP",
    volume = "09",
    pages = "226",
    year = "2022"
}

@article{Billo:2022lrv,
    author = "Billo, M. and Frau, M. and Lerda, A. and Pini, A. and Vallarino, P.",
    title = "{Strong coupling expansions in $ \mathcal{N} $ = 2 quiver gauge theories}",
    eprint = "2211.11795",
    archivePrefix = "arXiv",
    primaryClass = "hep-th",
    doi = "10.1007/JHEP01(2023)119",
    journal = "JHEP",
    volume = "01",
    pages = "119",
    year = "2023"
}

@article{Korchemsky:2025eyc,
    author = "Korchemsky, Gregory P. and Testa, Alessandro",
    title = "{Correlation functions in four-dimensional superconformal long circular quivers}",
    eprint = "2501.17223",
    archivePrefix = "arXiv",
    primaryClass = "hep-th",
    doi = "10.1007/JHEP07(2025)223",
    journal = "JHEP",
    volume = "07",
    pages = "223",
    year = "2025"
}

@article{Dolan:2000ut,
    author = "Dolan, F. A. and Osborn, H.",
    title = "{Conformal four point functions and the operator product expansion}",
    eprint = "hep-th/0011040",
    archivePrefix = "arXiv",
    reportNumber = "DAMTP-2000-125",
    doi = "10.1016/S0550-3213(01)00013-X",
    journal = "Nucl. Phys. B",
    volume = "599",
    pages = "459--496",
    year = "2001"
}

@article{Wen:2022oky,
    author = "Wen, Congkao and Zhang, Shun-Qing",
    title = "{Integrated correlators in $ \mathcal{N} $ = 4 super Yang-Mills and periods}",
    eprint = "2203.01890",
    archivePrefix = "arXiv",
    primaryClass = "hep-th",
    reportNumber = "QMUL-PH-22-09",
    doi = "10.1007/JHEP05(2022)126",
    journal = "JHEP",
    volume = "05",
    pages = "126",
    year = "2022"
}

@article{Chester:2022sqb,
    author = "Chester, Shai M.",
    title = "{Bootstrapping 4d $ \mathcal{N} $ = 2 gauge theories: the case of SQCD}",
    eprint = "2205.12978",
    archivePrefix = "arXiv",
    primaryClass = "hep-th",
    doi = "10.1007/JHEP01(2023)107",
    journal = "JHEP",
    volume = "01",
    pages = "107",
    year = "2023"
}

@article{Fiol:2023cml,
    author = "Fiol, Bartomeu and Kong, Ziwen",
    title = "{The planar limit of integrated 4-point functions}",
    eprint = "2303.09572",
    archivePrefix = "arXiv",
    primaryClass = "hep-th",
    doi = "10.1007/JHEP07(2023)100",
    journal = "JHEP",
    volume = "07",
    pages = "100",
    year = "2023"
}

@article{DeLillo:2025stg,
    author = "De Lillo, L. and Duan, Z. and Frau, M. and Galvagno, F. and Lerda, A. and Vallarino, P. and Wen, C.",
    title = "{$ \mathcal{N}=2 $ universality at strong coupling}",
    eprint = "2510.27594",
    archivePrefix = "arXiv",
    primaryClass = "hep-th",
    reportNumber = "QMUL-PH-25-32",
    doi = "10.1007/JHEP02(2026)019",
    journal = "JHEP",
    volume = "02",
    pages = "019",
    year = "2026"
}

@article{Billo:2026zwz,
    author = "Billo, M. and De Lillo, L. and Frau, M. and Galvagno, F. and Lerda, A. and Vallarino, P.",
    title = "{$\mathcal{N}=2$ Instantons at Large $N$}",
    eprint = "2612.02647",
    archivePrefix = "arXiv",
    primaryClass = "hep-th",
    month = "12",
    year = "2026"
}

@article{Alday:2023pet,
    author = "Alday, Luis F. and Chester, Shai M. and Dorigoni, Daniele and Green, Michael B. and Wen, Congkao",
    title = "{Relations between integrated correlators in $ \mathcal{N} $ = 4 supersymmetric Yang-Mills theory}",
    eprint = "2310.12322",
    archivePrefix = "arXiv",
    primaryClass = "hep-th",
    reportNumber = "QMUL-PH-23-20",
    doi = "10.1007/JHEP05(2024)044",
    journal = "JHEP",
    volume = "05",
    pages = "044",
    year = "2024"
}

@article{Billo:2022gmq,
    author = "Bill{\`o}, Marco and Frau, Marialuisa and Lerda, Alberto and Pini, Alessandro and Vallarino, Paolo",
    title = "{Structure Constants in N=2 Superconformal Quiver Theories at Strong Coupling and Holography}",
    eprint = "2206.13582",
    archivePrefix = "arXiv",
    primaryClass = "hep-th",
    doi = "10.1103/PhysRevLett.129.031602",
    journal = "Phys. Rev. Lett.",
    volume = "129",
    number = "3",
    pages = "031602",
    year = "2022"
}

@article{Beccaria:2023kbl,
    author = "Beccaria, M. and Korchemsky, G. P. and Tseytlin, A. A.",
    title = "{Non-planar corrections in orbifold/orientifold $ \mathcal{N} $ = 2 superconformal theories from localization}",
    eprint = "2303.16305",
    archivePrefix = "arXiv",
    primaryClass = "hep-th",
    reportNumber = "IPhT-T23/015, Imperial-TP-AT-2023-01",
    doi = "10.1007/JHEP05(2023)165",
    journal = "JHEP",
    volume = "05",
    pages = "165",
    year = "2023"
}

@article{Beccaria:2023qnu,
    author = "Beccaria, M. and Korchemsky, G. P.",
    title = "{Four-dimensional $\mathcal{N}$ = 2 superconformal long circular quivers}",
    eprint = "2312.03836",
    archivePrefix = "arXiv",
    primaryClass = "hep-th",
    reportNumber = "IPhT-T23/113",
    doi = "10.1007/JHEP04(2024)054",
    journal = "JHEP",
    volume = "04",
    pages = "054",
    year = "2024"
}

@article{Bajnok:2024epf,
    author = "Bajnok, Zoltan and Boldis, Bercel and Korchemsky, Gregory P.",
    title = "{Tracy-Widom Distribution in Four-Dimensional Supersymmetric Yang-Mills Theories}",
    eprint = "2403.13050",
    archivePrefix = "arXiv",
    primaryClass = "hep-th",
    reportNumber = "IPhT-T24/008",
    doi = "10.1103/PhysRevLett.133.031601",
    journal = "Phys. Rev. Lett.",
    volume = "133",
    number = "3",
    pages = "031601",
    year = "2024"
}

@article{Bajnok:2024bqr,
    author = "Bajnok, Zoltan and Boldis, Bercel and Korchemsky, Gregory P.",
    title = "{Exploring superconformal Yang-Mills theories through matrix Bessel kernels}",
    eprint = "2412.08732",
    archivePrefix = "arXiv",
    primaryClass = "hep-th",
    doi = "10.21468/SciPostPhys.19.1.004",
    journal = "SciPost Phys.",
    volume = "19",
    number = "1",
    pages = "004",
    year = "2025"
}

@article{Ferrando:2025qkr,
    author = {Ferrando, Gwena{\"e}l and Komatsu, Shota and Lefundes, Gabriel and Serban, Didina},
    title = "{Exact three-point functions in $ \mathcal{N} $ = 2 superconformal field theories: integrability vs. localization}",
    eprint = "2503.07295",
    archivePrefix = "arXiv",
    primaryClass = "hep-th",
    reportNumber = "BONN-TH-2025-09",
    doi = "10.1007/JHEP05(2026)289",
    journal = "JHEP",
    volume = "05",
    pages = "289",
    year = "2026"
}

@article{Martinez:2025jjq,
    author = "Mart{\'\i}nez, Carlos Barredo and Skrzypek, Torben",
    title = "{Exploring the twisted sector of {\ensuremath{\mathbb{Z}}}$_{L}$ orbifolds: matching {\ensuremath{\alpha}}'-corrections to localisation}",
    eprint = "2512.16984",
    archivePrefix = "arXiv",
    primaryClass = "hep-th",
    reportNumber = "Imperial-TP-2025-CBM-01, DESY-25-190",
    doi = "10.1007/JHEP05(2026)157",
    journal = "JHEP",
    volume = "05",
    pages = "157",
    year = "2026"
}

@article{lePlat:2025eod,
    author = "le Plat, Dennis and Skrzypek, Torben",
    title = "{Three-point functions from integrability in $\mathcal{N}=2$ orbifold theories}",
    eprint = "2506.21323",
    archivePrefix = "arXiv",
    primaryClass = "hep-th",
    reportNumber = "DESY-25-088",
    doi = "10.1007/JHEP12(2025)172",
    journal = "JHEP",
    volume = "12",
    pages = "172",
    year = "2025"
}

@article{Skrzypek:2023fkr,
    author = "Skrzypek, Torben and Tseytlin, Arkady A.",
    title = "{On AdS/CFT duality in the twisted sector of string theory on AdS$_{5}${\texttimes} S$^{5}$/{\ensuremath{\mathbb{Z}}}$_{2}$ orbifold background}",
    eprint = "2312.13850",
    archivePrefix = "arXiv",
    primaryClass = "hep-th",
    reportNumber = "Imperial-TP-AT-2023-07",
    doi = "10.1007/JHEP03(2024)045",
    journal = "JHEP",
    volume = "03",
    pages = "045",
    year = "2024"
}

@article{BarredoMartinez:2026wzn,
    author = "Barredo Mart{\'\i}nez, Carlos",
    title = "{On quantum corrections to semiclassical strings on AdS$_{5}$ {\texttimes} S$^{5}$/{\ensuremath{\mathbb{Z}}}$_{L}$ orbifold backgrounds}",
    eprint = "2607.27327",
    archivePrefix = "arXiv",
    primaryClass = "hep-th",
    reportNumber = "Imperial-TP-2026-CBM-01",
    doi = "10.1007/JHEP09(2026)237",
    journal = "JHEP",
    volume = "09",
    pages = "237",
    year = "2026"
}

@article{BarredoMartinez:2026ksr,
    author = "Barredo Mart{\'\i}nez, Carlos",
    title = "{Worldsheet instantons in type IIB theory on $\mathrm{AdS}_5\times S^5/\mathbb{Z}_L$ and twisted correlators in $\mathcal{N}=2$ circular quiver gauge theories}",
    eprint = "2612.31486",
    archivePrefix = "arXiv",
    primaryClass = "hep-th",
    reportNumber = "Imperial-TP-2026-CBM-02",
    month = "12",
    year = "2026"
}

@article{Bianchi:2022ppi,
    author = "Bianchi, Lorenzo and Bonomi, Davide",
    title = "{Conformal dispersion relations for defects and boundaries}",
    eprint = "2205.09775",
    archivePrefix = "arXiv",
    primaryClass = "hep-th",
    doi = "10.21468/SciPostPhys.15.2.055",
    journal = "SciPost Phys.",
    volume = "15",
    number = "2",
    pages = "055",
    year = "2023"
}
\end{document}